\documentclass[11pt,a4paper]{article}
\usepackage[T1]{fontenc}
\usepackage{lmodern}
\usepackage{graphicx}
\usepackage{amsmath,amssymb,bm}
\usepackage{booktabs}
\usepackage{multirow}
\usepackage{algorithm}
\usepackage{algorithmic}
\usepackage{subcaption}
\usepackage{comment}
\usepackage{ragged2e}

\usepackage[margin=1in]{geometry}
\usepackage{amsthm,float,xcolor,microtype}
\usepackage[round,authoryear]{natbib}
\definecolor{forestgreen}{rgb}{0,0,0}
\providecommand{\forestgreen}[1]{#1}
\DeclareUnicodeCharacter{025B}{$\varepsilon$}
\DeclareUnicodeCharacter{0190}{$\varepsilon$}
\DeclareUnicodeCharacter{2260}{$\neq$}
\newtheorem{theorem}{Theorem}
\newtheorem{corollary}{Corollary}
\newtheorem{lemma}{Lemma}
\newtheorem{proposition}{Proposition}
\newtheorem{informaltheorem}[theorem]{Theorem}
\theoremstyle{remark}
\newtheorem{remark}{Remark}
\newenvironment{keywords}{\par\medskip\noindent\textbf{Keywords: }\ignorespaces}{\par\medskip}

\usepackage[colorlinks,linkcolor=blue,citecolor=blue,urlcolor=blue,bookmarks=true,bookmarksnumbered=true,bookmarksopen=true,bookmarksdepth=2]{hyperref}
\graphicspath{{./reproduce/esipp/fig/}{../experiment/fig/}{./}}

\def\bSig\mathbf{\Sigma}

\newcommand{\vx}{\bm{x}}
\newcommand{\vy}{\bm{y}}
\newcommand{\vz}{\bm{z}}
\newcommand{\ve}{\bm{e}}
\newcommand{\vm}{\bm{m}}
\newcommand{\vmu}{\bm{\mu}}
\newcommand{\vtheta}{\bm{\theta}}
\newcommand{\vu}{\bm{u}}
\newcommand{\mI}{\bm{I}}

\newcommand{\rx}{\textnormal{x}}
\newcommand{\ry}{\textnormal{y}}

\newcommand{\rvg}{\mathbf{g}}
\newcommand{\rvx}{\mathbf{x}}
\newcommand{\rvy}{\mathbf{y}}
\newcommand{\rvz}{\mathbf{z}}

\makeatletter
\newcommand{\maincontentsoff}{\let\savedaddcontentsline\addcontentsline
  \renewcommand{\addcontentsline}[3]{\def\tempa{##1}\def\tempb{toc}%
  \ifx\tempa\tempb\else\savedaddcontentsline{##1}{##2}{##3}\fi}}
\newcommand{\maincontentson}{\let\addcontentsline\savedaddcontentsline}
\makeatother

\title{Robust Bayesian Inference for ODE Models using Energy Score Informed Power Posteriors}
\author{
{\normalsize\bfseries Jiamin Xu$^{1,2,5}$,
TrungTin Nguyen$^{1,2,5}$,
David T. Frazier$^{3}$,} \\
{\normalsize\bfseries Jennifer A. Flegg$^{1,4}$,
and Christopher Drovandi$^{1,2,5,*}$}\\[0.4em]
{\small $^{1}$ ARC Centre of Excellence for the Mathematical Analysis}\\[-0.35em]
{\small of Cellular Systems}\\[-0.35em]
{\small $^{2}$ School of Mathematical Sciences, Queensland University of Technology,}\\[-0.35em]
{\small Brisbane, Australia}\\[-0.35em]
{\small $^{3}$ Department of Econometrics and Business Statistics,}\\[-0.35em]
{\small Monash University, Clayton, Australia}\\[-0.35em]
{\small $^{4}$ School of Mathematics and Statistics, Faculty of Science,}\\[-0.35em]
{\small University of Melbourne, Melbourne, Australia}\\[-0.35em]
{\small $^{5}$ The QUT Centre for Data Science, Queensland University of Technology,}\\[-0.35em]
{\small Brisbane, Australia}\\[0.2em]
{\small $^{*}$ Corresponding author: Christopher Drovandi, School of Mathematical Sciences,}\\[-0.35em]
{\small Queensland University of Technology, Brisbane, Australia.}\\[-0.35em]
{\small\texttt{c.drovandi@qut.edu.au}}
}
\date{}
\begin{document}
\maketitle
\maincontentsoff
\label{firstpage}

\begin{abstract}
Deterministic models based on ordinary differential equations (ODEs) describe population dynamics, neuronal excitability and disease transmission, and their predictions inform scientific and public health decisions. Such models are often misspecified, omitting stochasticity, time-varying inputs or heterogeneity, and standard Bayesian inference can then give predictive distributions that are too narrow. We propose a robust Bayesian method for ODE models using energy score (ES) informed power posteriors. It selects the power-posterior temperature that minimizes the ES between the posterior predictive distribution and the observed data, thereby targeting predictive performance directly. A sequential Monte Carlo sampler produces all the tempered posteriors in one run. For a Gaussian location model with a flat prior, fitted with an error variance below that of the true Gaussian measurement error, we prove that, for every data set above an explicit size, lowering the temperature from one lowers the expected ES on new data until the predictive variance equals the true error variance. Tempering can thus correct the understated variance without estimating it. In simulation studies with misspecified Lotka--Volterra and FitzHugh--Nagumo models, with the noise scale fixed at its true value, the proposed method widens the predictive intervals, which then cover more observations than under standard Bayesian inference. For a malaria transmission model, it yields better forward predictions.
\end{abstract}

%




\section{Introduction}
\label{s:intro}

Mechanistic models based on ordinary differential equations (ODEs) describe biological dynamics through interacting state variables and interpretable parameters, for example population interactions \citep{volterra_fluctuations_1926}, neuronal activity \citep{nagumo_active_1962}, within-host virus dynamics \citep{tuncerStructuralPracticalIdentifiability2025} and infectious disease transmission \citep{smith_agent-based_2018, alahmadiComparisonApproximateExact2020b}; similar models are used across applied fields \citep{gaoNeuralODEbasedFrequency2025, salgadoNumericalSolutionsOrdinary2024}. Their predictions inform decisions. A malaria transmission model fitted to monthly case counts, for instance, forecasts incidence over the coming season, and a predictive interval that is too narrow understates the range of case numbers that health services should prepare for, so uncertainty quantification is part of the scientific output. Parameter inference is also important since the parameters carry biological meaning \citep{valderrama-bahamondezMCMCTechniquesParameter2019, giampiccoloRobustParameterEstimation2024}. Least squares and related numerical methods can estimate the parameters, but they do not by themselves quantify posterior uncertainty or give full predictive distributions.

Bayesian inference quantifies uncertainty in parameters and predictions through the posterior distribution and is a natural framework for ODE models. Existing approaches include solver-based posterior inference \citep{alahmadiComparisonApproximateExact2020b, calderheadAcceleratingBayesianInference2008}, methods that avoid repeated numerical solution of the ODE through nonparametric regression or gradient matching \citep{huangBayesianApproachEstimate2020}, and Gaussian process gradient matching and Bayesian smoothing \citep{girolamiBayesianInferenceDifferential2008, barberGaussianProcessesBayesian2014, dondelingerODEParameterInference}. We solve the ODE numerically inside the likelihood; the proposed method could also be combined with these approximations.

Mechanistic models are simplified representations of biological systems. Deterministic population models omit stochastic environmental fluctuations, neuronal models with a constant input omit time-varying stimuli, and transmission models simplify seasonality, immunity and heterogeneity. Standard Bayesian inference is not automatically robust to such misspecification, whether it enters through the mechanistic model or through the observation model \citep{kleijnBernsteinvonmisesTheoremMisspecification2012, grunwaldSafeBayesianLearning2012a, walkerBayesianInferenceMisspecified2013, liuBayesianInferenceMixedeffects2019}. The posterior then concentrates around a pseudo-true value rather than the data-generating parameter \citep{kleijnMisspecificationInfinitedimensionalBayesian2006}, and assuming homoscedastic errors when the truth is heteroscedastic, for example, can move the pseudo-true value far from the truth \citep{grunwaldInconsistencyBayesianInference2017, frazierModelMisspecificationApproximate2020}. Credible intervals may then miss the truth, and posterior predictive bands may be too narrow, especially when the working likelihood is too informative.

A natural remedy is to estimate the variance of the observation noise together with the mechanistic parameters. For a deterministic model, however, the residual error mixes measurement noise with variation that the model cannot represent, and an estimated noise scale absorbs the structural misfit. In our simulation studies the estimated scale settles well above the true measurement noise, and in the malaria application it makes the predictive intervals implausibly wide (Section~\ref{sec:experiments}). \citet{salimiBayesianInferenceOrdinary2026} show that wrongly assuming homoscedastic measurement error leads to biased inference and misleading uncertainty quantification, and they model a time-varying error structure with heteroscedastic Gaussian processes, assuming that the mechanistic model is correct. When the mechanistic model is itself misspecified, a flexible noise model may absorb the structural discrepancy rather than correct the inference.

Power posteriors raise the likelihood to a power $\tau\in(0,1]$, the temperature, and so reduce its influence. \citet{mclatchiePredictivePerformancePower2025} showed that this can reduce sensitivity to model--data conflict and improve predictive coverage in small samples. The idea is closely related to generalized or loss-based Bayesian updating \citep{bissiriGeneralFrameworkUpdating2016, bhattacharyaBayesianFractionalPosteriors2016, lyddonGeneralBayesianUpdating2018}, fractional posteriors \citep{syringCalibratingGeneralPosterior2019} and calibrated generalized Bayes \citep{frazierCalibratedGeneralizedBayesian2024}. The temperature has to be calibrated. SafeBayes \citep{grunwaldSafeBayesianLearning2012a} chooses the value that minimizes a cumulative prediction loss, which requires sequential posterior updating for each candidate value, and \citet{holmesAssigningValuePower2017} match Fisher information. Other work targets prediction directly. The prediction-centric framework of \citet{shenPredictioncentricUncertaintyQuantification2025} constructs a distribution over the parameters of a misspecified deterministic model to improve predictive uncertainty, and the predictively oriented (PrO) posterior of \citet{mclatchiePredictivelyOrientedPosteriors2026} builds the posterior from a predictive loss with a proper scoring rule. Both change the posterior construction itself.

This paper proposes an energy score-informed power posterior (ESIPP) approach for robust Bayesian inference of ODE models under misspecification. It keeps the familiar power posterior and selects its temperature to minimize the energy score (ES) between the observed data and the power posterior predictive distribution, and a sequential Monte Carlo (SMC) sampler visits a ladder of temperatures in a single run.  Our approach provides a computationally convenient way to calibrate the temperature in the power posterior. For a Gaussian location model with a flat prior, fitted with an error variance below that of the true Gaussian measurement error, we prove that lowering the temperature from one lowers the expected ES on new data, for every data set above an explicit size, until the predictive variance equals the true error variance (Section~\ref{sec:theory}). Tempering can thus correct an understated variance without estimating it. Section~\ref{sec:theory} extends this result, under stated conditions, to ODE models and to the objective that ESIPP minimizes, highlighting the importance of an appropriate choice of temperature. In simulation studies and a malaria application, ESIPP widens predictive intervals that standard Bayesian inference leaves too narrow and improves predictive coverage.

\section{Background}

In the standard Bayesian framework, inference is based on the posterior distribution
\begin{equation}
\pi(\vtheta\mid \vy)
\propto
\pi(\vtheta)\, p(\vy\mid\vtheta),
\label{eq:posterior}
\end{equation}
where $\vy$ represents the observed data, $\vtheta \in \Theta$ denotes the unknown parameter vector, $p(\vy\mid\vtheta)$ denotes the likelihood function and $\pi(\vtheta)$ is the prior distribution. When the model is misspecified, the likelihood, which dominates the posterior, may lead to overly concentrated or biased parameter estimates and a poor predictive distribution \citep{shenPredictioncentricUncertaintyQuantification2025}.

\subsection{Power posterior}
\label{sec:power-posterior}

To improve robustness, we consider the power posterior
\begin{equation}
\pi_\tau(\vtheta \mid \vy) \propto p(\vy\mid\vtheta)^\tau \, \pi(\vtheta),
\label{eq:power-posterior}
\end{equation}
where the temperature $\tau\in(0,1]$ controls the influence of the likelihood relative to the prior; $\tau = 1$ gives the standard posterior. Under model misspecification, it is well known that the standard Bayesian posterior concentrates around the pseudo-true value that minimizes the Kullback--Leibler divergence between the true distribution and the model \citep{zhangEentropyKLentropyAnalysis2006}. For any fixed $\tau \in (0,1)$, the power posterior concentrates around the same pseudo-true value \citep{bhattacharyaBayesianFractionalPosteriors2016}: tempering multiplies the whole log-likelihood by $\tau$, the same factor for every observation, which flattens it without moving its maximizer and so widens the posterior. This reduces the influence of the likelihood on the posterior and can therefore provide robustness to forms of model misspecification that make the likelihood too concentrated, for example when the assumed observation model understates the variability of the data around the fitted model. \citet{grunwaldInconsistencyBayesianInference2017} demonstrate how likelihood tempering can improve robustness under model misspecification.

\subsection{Sequential Monte Carlo}
\label{sec:smc}

Posterior distributions of ODE models are typically intractable and are approximated by Monte Carlo methods, such as Markov chain Monte Carlo (MCMC) \citep{brooksHandbookMarkovChain2011}, Hamiltonian Monte Carlo \citep{nealMCMCUsingHamiltonian2011}, the No-U-Turn sampler \citep{hoffman_no-u-turn_2014} and SMC \citep{liuSequentialMonteCarlo1998}. SMC suits our problem because it approximates a whole sequence of power posteriors in one run. It targets
\begin{equation}
\pi_{\tau_t}(\vtheta\mid \vy)
\;\propto\;
p(\vy \mid \vtheta)^{\tau_t}
 \, \pi(\vtheta),
\qquad
0 = \tau_0 < \tau_1 < \cdots < \tau_T = 1,
\label{eq:smc-targets}
\end{equation}
with a population of $J$ weighted particles $\{(\vtheta_t^{(j)}, w_t^{(j)})\}_{j=1}^J$, which it moves from one target to the next by reweighting, resampling and mutation. Moving from $\tau_{t-1}$ to $\tau_t$ multiplies the weight of particle $j$ by $p(\vy \mid \vtheta_{t-1}^{(j)})^{\tau_t - \tau_{t-1}}$. The next temperature is chosen adaptively through the effective sample size $\mathrm{ESS}=1/\sum_{j=1}^J (w_t^{(j)})^2$ of the normalized weights, viewed as a function $\mathrm{ESS}(\tau_t)$ of the next temperature. If $\mathrm{ESS}(1) > E$ for a chosen threshold $E$, then $\tau_t=1$; otherwise $\tau_t$ solves $\mathrm{ESS}(\tau_t) = E$ over $(\tau_{t-1}, 1]$ by bisection \citep{jasraInferenceLevydrivenStochastic2011}. The algorithm thus takes the largest step in temperature that keeps the ESS from dropping below $E$, and we choose $E = J/2$ to mitigate particle degeneracy. Resampling with replacement according to the weights then removes particles with negligible weights and resets the weights to be equal. To restore particle diversity, the mutation step moves each particle with a random walk Metropolis--Hastings kernel invariant for $\pi_{\tau_t}$, whose Gaussian proposal has the empirical covariance of the particles. The number of Metropolis--Hastings iterations is chosen adaptively from the acceptance rate, so that a sufficient proportion of particles move at least once \citep{drovandiEstimationParametersMacroparasite2011}; Appendix~A gives the rule, and \citet{delmoralSequentialMonteCarlo2006} give more details on SMC.

\subsection{Energy score}
\label{sec:es}

The temperature changes the power posterior and hence its posterior predictive distribution, so we need a way to assess probabilistic predictions. The ES \citep{gneitingStrictlyProperScoring2007} is a strictly proper scoring rule that measures the discrepancy between a predictive distribution and observed data, and it is widely used to evaluate multivariate probabilistic forecasts \citep{pinsonDiscriminationAbilityEnergy2013, shahroudiEvaluationTrajectoryDistribution2024}. It is defined as
\begin{equation}
\mathrm{ES}(Q, \vy)
= \mathbb{E}_{\rvz \sim Q}\|\rvz - \vy\|
- \tfrac{1}{2}\,\mathbb{E}_{\rvz, \rvz' \sim Q}\|\rvz - \rvz'\|,
\label{eq:es}
\end{equation}
where $Q$ is the predictive distribution, $\vy$ is the observation vector, $\rvz,\rvz' \sim Q$ are independent random vectors, and $\|\cdot\|$ denotes the Euclidean norm. The first term is the expected distance between a predictive draw and the observation. The second term is half the expected distance between two independent predictive draws; without it, the score would be minimized by a point mass rather than by the true distribution. In practice $Q$ is not available in closed form, and with draws $\{\tilde{\vy}^{(m)}\}_{m=1}^M$ from $Q$ the ES is estimated by
\begin{equation}
\widehat{\mathrm{ES}}(Q, \vy)
= \frac{1}{M} \sum_{m=1}^M \|\tilde{\vy}^{(m)} - \vy\|
- \frac{1}{2M(M-1)} \sum_{m \ne \ell} \|\tilde{\vy}^{(m)} - \tilde{\vy}^{(\ell)}\|.
\label{eq:es-estimator}
\end{equation}
For independent draws from $Q$ with a finite first moment, this estimator is unbiased. Our implementation averages the pairwise distances over all $M^2$ pairs instead, including $m=\ell$, with coefficient $1/(2M^2)$, which changes the estimate by $O(1/M)$; both versions converge almost surely to the ES as $M\to\infty$ (Appendix~B).

\section{Methodology}
\subsection{Problem setup}

Consider a dynamical system described by an ODE
\begin{equation}
\frac{d\vx(t)}{dt} = f\{\vx(t), \vtheta\},
\qquad \vx(0) = \vx_0,
\end{equation}
where $\vx(t) \in \mathbb{R}^{D_x}$ denotes the state vector at time $t$, $\vtheta \in \Theta \subset \mathbb{R}^P$ is a vector of unknown parameters, and $f$ specifies the system dynamics. We observe noisy measurements of the system at discrete time points $t_1,\ldots,t_n$,
\begin{equation}
y_i = h\{\vx(t_i;\vtheta)\} + \varepsilon_i,
\qquad i = 1,\ldots,n,
\end{equation}
where $y_i \in \mathbb{R}^m$, $h$ is an observation function and $\varepsilon_i$ represents noise. The ODE model and the observation model define a likelihood $p(\vy\mid\vtheta)$ for $\vy = (y_1,\ldots,y_n)$. Because this likelihood may be misspecified, we use the power posterior~\eqref{eq:power-posterior} rather than the posterior~\eqref{eq:posterior}. Different values of $\tau$ lead to different posterior predictive distributions, so the choice of $\tau$ directly affects predictive performance. Our primary goal is to obtain accurate and robust predictive distributions for the system states at future time points, rather than focusing only on parameter estimation.

\subsection{Method}
\label{sec:method}

As mentioned in Section~\ref{sec:power-posterior}, a power posterior can provide robustness to certain forms of misspecification, but its temperature has to be chosen, and in small samples the choice can affect predictive performance \citep{mclatchiePredictivePerformancePower2025}. At $\tau=1$ a misspecified likelihood can leave the posterior predictive distribution too concentrated, while as $\tau$ decreases towards zero the power posterior approaches the prior and the data are progressively ignored. Where the best temperature lies between these depends on the data and on the form of misspecification, and it is not known in advance. We propose to select the $\tau$ whose posterior predictive distribution has the smallest ES on the training set of observed data. Section~\ref{sec:theory} explains why, once the sample is large enough, tempering helps when the variance of a Gaussian measurement error is understated, and Section~\ref{sec:simstudy} shows how the ES varies with the temperature in two simulation studies.

We run SMC under the sequence of tempered likelihoods~\eqref{eq:smc-targets}. At each temperature $\tau$ on the ladder, the weighted particles $\{(\vtheta^{(j)}_\tau,w^{(j)}_\tau)\}_{j=1}^J$ approximate the power posterior, and we draw posterior predictive samples $\tilde{\vy}^{(j)}_\tau \sim p(\vy \mid \vtheta^{(j)}_\tau)$, $j=1,\ldots,J$, which approximate the posterior predictive distribution $Q_\tau$. We compute the ES~\eqref{eq:es-estimator} of these samples against the observed data and select
\begin{equation}
\widehat\tau^\ast
=
\operatorname*{arg\,min}_{\tau\in\mathcal T} \widehat{\mathrm{ES}}(Q_\tau, \vy),
\label{eq:tau-hat}
\end{equation}
where $\mathcal T=\{\tau_t\}\subset(0,1]$ is the ladder of temperatures visited by the sampler. Algorithm~\ref{alg:smc_es} gives the steps. The implementation also stores the prior predictive at $\tau=0$ as a diagnostic baseline for the ES curve, but excludes it from~\eqref{eq:tau-hat}, so the selected temperature always lies on the tempered ladder in $(0,1]$. Because the ES evaluates predictive performance directly, this procedure targets predictive performance; it does not by itself guarantee calibrated predictive intervals.

\begin{algorithm}[!t]
\caption{SMC with temperature selection based on ES for ODE models}
\label{alg:smc_es}
\begin{enumerate}
    \item \textbf{Input:} number of particles $J$, ESS threshold $E$, prior $\pi(\vtheta)$, likelihood $p(\vy\mid \vtheta)$, observed data $\vy$, and the ODE model used to generate posterior predictive samples.
    \item Draw $\vtheta_0^{(j)} \sim \pi(\cdot)$ and set $w_0^{(j)} = 1/J$ for $j=1,\ldots,J$. Set $\tau_0 = 0$ and $t = 1$.
    \item \textbf{While} $\tau_{t-1} < 1$ \textbf{do}:
    \begin{enumerate}
        \item \textbf{If} $\mathrm{ESS}(1) > E$ \textbf{then} set $\tau_t = 1$; \textbf{otherwise} solve $\mathrm{ESS}(\tau_t) = E$ over $(\tau_{t-1},1]$ by bisection.
        \item Reweight, $\tilde{w}_t^{(j)} = w_{t-1}^{(j)} p(\vy\mid \vtheta_{t-1}^{(j)})^{\tau_t-\tau_{t-1}}$, and normalize, $w_t^{(j)} = \tilde{w}_t^{(j)}/\sum_{\ell=1}^J \tilde{w}_t^{(\ell)}$, for $j=1,\ldots,J$.
        \item Resample the particles according to $\{w_t^{(j)}\}_{j=1}^J$ and set $w_t^{(j)} = 1/J$ for all $j$.
        \item For each particle, apply a number of Metropolis--Hastings updates targeting the power posterior at $\tau_t$ to obtain $\vtheta_t^{(j)}$.
        \item Solve the ODE model at each $\vtheta_t^{(j)}$, draw posterior predictive samples $\{\tilde{\vy}^{(j)}_{\tau_t}\}_{j=1}^J$, and compute and store $\widehat{\mathrm{ES}}(Q_{\tau_t}, \vy)$. Set $t=t+1$.
    \end{enumerate}
    \item Select $\widehat\tau^\ast = \operatorname*{arg\,min}_{\tau\in\mathcal T} \widehat{\mathrm{ES}}(Q_\tau, \vy)$ over the tempered ladder $\mathcal T=\{\tau_t\}\subset(0,1]$.
    \item \textbf{Output}: selected temperature $\widehat\tau^\ast$, power posterior $\pi_{\widehat\tau^\ast}(\vtheta \mid \vy)$ and predictive distribution $Q_{\widehat\tau^\ast}$.
\end{enumerate}
\end{algorithm}

Appendix~C states and proves guarantees for Algorithm~\ref{alg:smc_es}, each with its conditions: almost sure convergence of the selected temperature as the number of particles grows, on a fixed ladder and on the limiting ladder of the adaptive schedule.

\subsection{Theoretical insight: tempering can correct an understated error variance}
\label{sec:theory}

We assess a tempered predictive by its expected ES on a new observation. Let the new observation $\rvy$ have true law $P_0$, its conditional law given the observed data $\vy$ when it depends on them, and let $Q_\tau$ be the tempered posterior predictive distribution of $\rvy$ given the observed data, which are held fixed. The population risk is
\begin{equation}
R(\tau)=\mathbb{E}_{\rvy\sim P_0}\,\mathrm{ES}(Q_\tau,\rvy),\qquad \tau\in(0,1].
\label{eq:risk}
\end{equation}
It is conditional on the data and involves no limit in the sample size. When $Q_\tau$ and $P_0$ have finite first moments, $R(\tau)$ equals a constant free of $\tau$ plus half the energy distance between $Q_\tau$ and $P_0$ \citep{szekelyEnergyStatisticsClass2013}. The ES is strictly proper relative to the class of distributions with finite first moments \citep{gneitingStrictlyProperScoring2007}, so this distance is nonnegative and vanishes only when $Q_\tau=P_0$. A smaller risk therefore means a tempered predictive closer to $P_0$ in energy distance, and the question we answer in this section is when $R(\tau)<R(1)$ for some $\tau<1$.

For a deterministic ODE model, the error around the fitted trajectory includes measurement noise and the variation that the model cannot represent, from stochastic dynamics, an omitted time-varying input or unmodeled heterogeneity. With the noise variance fixed at the measurement-error level, as in our simulation studies, the working model understates the variance of this error. An estimated noise scale instead absorbs the misfit as well as the measurement error, as Section~\ref{sec:experiments} illustrates. The simplest model shows that tempering can correct an understated variance without learning it.

\begin{theorem}[Informal version of Corollary~D.2 in Appendix~D]\label{thm:simple}
Fit the Gaussian model $\ry_n\sim N(\mu,\sigma_w^2)$, $n=1,\ldots,N$, with the error variance $\sigma_w^2$ held fixed and a flat prior on $\mu$. The tempered predictive of a new observation is then $Q_\tau=N[\bar y,\sigma_w^2\{1+1/(N\tau)\}]$, where $\bar y$ is the sample mean. Let the new observation be $\ry=\rx+e$, where the error $e\sim N(0,\sigma_e^2)$ is independent of a signal $\rx$ whose law is arbitrary, with $\mathbb{E}|\rx|<\infty$. Suppose that the error variance is understated, $\sigma_w^2<\sigma_e^2$, and that $N>\sigma_w^2/(\sigma_e^2-\sigma_w^2)$, so that
\[
\tau^\ast=\frac{\sigma_w^2}{N(\sigma_e^2-\sigma_w^2)}<1 .
\]
Then, for every data set, $R(\tau)$ is strictly increasing on $[\tau^\ast,1]$, so every temperature in $[\tau^\ast,1)$ has a strictly smaller risk than standard Bayes, and at $\tau=\tau^\ast$ the predictive variance equals the true error variance $\sigma_e^2$.
\end{theorem}

The proof is in Appendix~D. In words, once $N>\sigma_w^2/(\sigma_e^2-\sigma_w^2)$, a working model that understates the error variance has a standard Bayesian predictive that is too narrow, and lowering the temperature widens it. Each step down from $\tau=1$ lowers the risk until the predictive variance reaches the true error variance at $\tau^\ast$, which is of order $1/N$. Theorem~\ref{thm:simple} holds for every value of the sample mean, whatever generated the observed data, and for any law of the signal $\rx$ with a finite mean, as process noise allows. Appendix~E compares fixing and estimating the noise scale in the Lotka--Volterra experiment of Section~\ref{sec:simstudy}. The condition on the variance matters: for a signal equal to the sample mean, $\tau^\ast$ minimizes the risk, whereas for such a signal with $\sigma_w^2(1+1/N)\ge\sigma_e^2$, every temperature below one has a strictly larger risk than standard Bayes (Corollary~D.2(iii) and~(iv)). The direction of the effect depends on the unknown truth, so Algorithm~\ref{alg:smc_es} selects the temperature from the data.

Under stated conditions, Theorem~\ref{thm:simple} extends to many settings (Appendix~F).

\emph{(a) Multivariate predictives} (Appendix~D). If the tempered predictive of a new observation vector is $N(\vm,\sigma_w^2\mI+\bm\Delta_N/\tau)$, with $\vm$ fixed and $\bm\Delta_N\neq\bm 0$ the contribution of parameter uncertainty, and the vector is a signal with a finite mean plus an independent Gaussian measurement error with covariance $(\sigma_w^2+\kappa)\mI$, the risk is strictly increasing on $[\|\bm\Delta_N\|/\kappa,1]$ whenever $\kappa>\|\bm\Delta_N\|$, the spectral norm. An independent Gaussian component of the signal with covariance $s^2\mI$ adds $s^2$ to $\kappa$, covering $\kappa=0$ (Corollary~D.2(i) and~(ii)).

\emph{(b) Correctly stated noise in ODE models} (Appendix~G). The form in (a) is Laplace-type: under a flat prior, tempering multiplies the curvature of the log-likelihood by $\tau$, so the Laplace approximation \citep{tierney_accurate_1986,kassValidityPosteriorExpansions1990} gives a posterior covariance $1/\tau$ times that at $\tau=1$, which linearizing the ODE solution in the parameters carries into $\bm\Delta_N/\tau$. It is exact if, under the Gaussian working likelihood, the observed ODE solution is affine in the parameters, the prior is flat on all of $\mathbb{R}^P$ and the posterior is proper, and at most approximate for nonlinear models. Under this form, when $\kappa=0$ and the model leaves variation unexplained, every temperature in a fixed interval $[\tau_{\min},1)$ lowers the risk for all large $N$, by an amount of exact order $1/N$, under the conditions of Corollary~G.1, and also, under further conditions, on average over training samples (Remark~G.2).

\emph{(c) Nonlinear ODE models} (Appendix~G). Without the Laplace-type form, under regularity conditions, with $\kappa\ge0$ and variation left unexplained, the conclusion of Corollary~G.1 holds when this variation is symmetric about the best fit; in general the drift of the tempered mean can reverse the sign of the effect (Theorem~G.1 and Corollary~G.2).

\emph{(d) The in-sample objective of Algorithm~\ref{alg:smc_es}} (Appendix~H). For one densely observed trajectory, under the conditions there, including a sign condition, the minimizing temperature is almost surely $O(1/N)$, where the power posterior approaches the coarsened posterior of \citet{millerRobustBayesianInference2019}, with a positive limiting in-sample gain over standard Bayes, for instance for a model affine in its parameters whose best fit has a reduced chi-square above one. The gain carries over to new data on the same design that reproduce the misfit.

The simulations of Section~\ref{sec:simstudy} fix the noise scale at the true measurement-noise level, $\kappa=0$, as in (b) and (c), while the model leaves variation unexplained. With $N$ the number of scalar observations, $N\widehat\tau^\ast$ lies between about $0.1$ and $5.6$ in the eight fixed-noise Lotka--Volterra runs of Appendix~E and is about $0.74$ in the FitzHugh--Nagumo run, consistent with the order $1/N$ in Theorem~\ref{thm:simple} and (d). These comparisons are qualitative: the experiments have ODE solutions nonlinear in the parameters and unexplained variation that is not an independent Gaussian component as in Corollary~D.2(ii).

\section{Experiments}
\label{sec:experiments}

We first use the Lotka--Volterra model from population ecology \citep{volterra_fluctuations_1926} and the FitzHugh--Nagumo model \citep{nagumo_active_1962} of neuronal excitability as simulation studies, and then a malaria transmission model \citep{alahmadiComparisonApproximateExact2020b} as a real-data application. All experiments were performed on a laptop with an i9 processor and 16 GB RAM.

\subsection{Simulation study}\label{sec:simstudy}

\subsubsection{Lotka--Volterra model}
We first consider the Lotka--Volterra predator--prey system, in which $N(t)$ and $P(t)$ denote the prey and predator populations, $\alpha$ is the prey growth rate in the absence of predators, $\beta$ controls predation, $\delta$ governs predator growth through prey consumption, and $\gamma$ is the predator mortality. In practice the true system often exhibits stochastic dynamics, while deterministic models are commonly used for computational convenience, which is a form of model misspecification. We adopt the experimental setup of \citet{shenPredictioncentricUncertaintyQuantification2025}: the data are generated from the stochastic differential equation
\begin{align}
dN(t) &= \{\alpha N(t)-\beta N(t)P(t)\}\,dt + \sigma_N\,dW_1(t),\nonumber\\
dP(t) &= \{\delta N(t)P(t)-\gamma P(t)\}\,dt + \sigma_P\,dW_2(t),
\label{eq:lv}
\end{align}
where $W_1(t)$ and $W_2(t)$ denote standard Wiener processes, and the deterministic Lotka--Volterra model, the case $\sigma_N=\sigma_P=0$, is fitted. The parameters are set to $\alpha=\mathrm{logit}^{-1}(-2)$, $\beta=\mathrm{logit}^{-1}(-4)$, $\delta=0.02$ and $\gamma=0.4$, with initial state $(N(0),P(0))=(10,10)$. The system is simulated over $[0,60]$, and both populations are observed at integer times with independent Gaussian observation noise of standard deviation $\sigma=1$. For both standard Bayesian inference and ESIPP, we assign independent uniform priors $\alpha \sim \mathrm{Uniform}(0,1)$ and $\beta \sim \mathrm{Uniform}(0,1)$ and, when $\sigma$ is estimated, $\sigma \sim \mathrm{Uniform}(0.05,5)$; $\delta$ and $\gamma$ are fixed at their true values.

\begin{figure}[!htbp]
    \centering
    \captionsetup[subfigure]{labelformat=parens}
    \renewcommand{\thesubfigure}{\Alph{subfigure}}

    \begin{subfigure}[t]{0.48\textwidth}
        \centering
        \includegraphics[width=\linewidth]{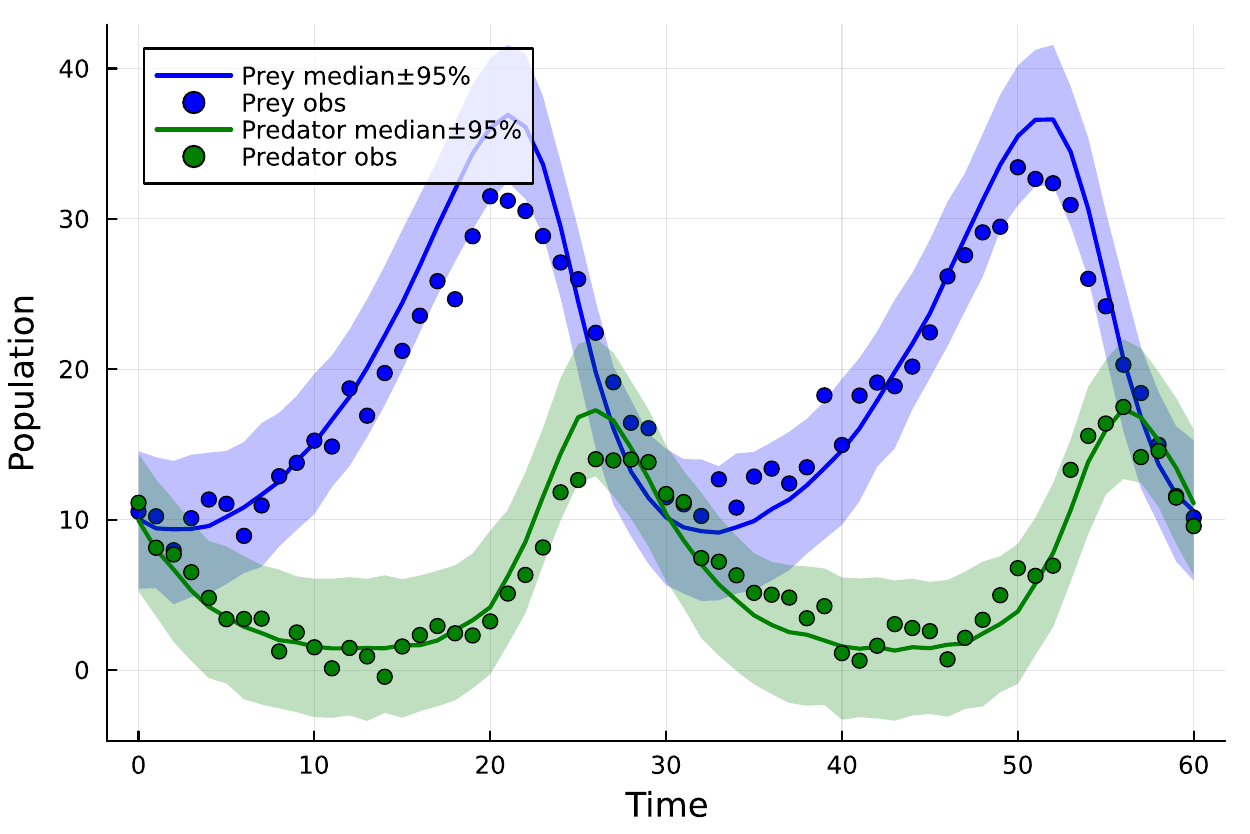}
        \caption{Standard Bayes, estimated $\sigma$}
        \label{fig:lv-est-sigma-pred}
    \end{subfigure}
    \hfill
    \begin{subfigure}[t]{0.48\textwidth}
        \centering
        \includegraphics[width=\linewidth]{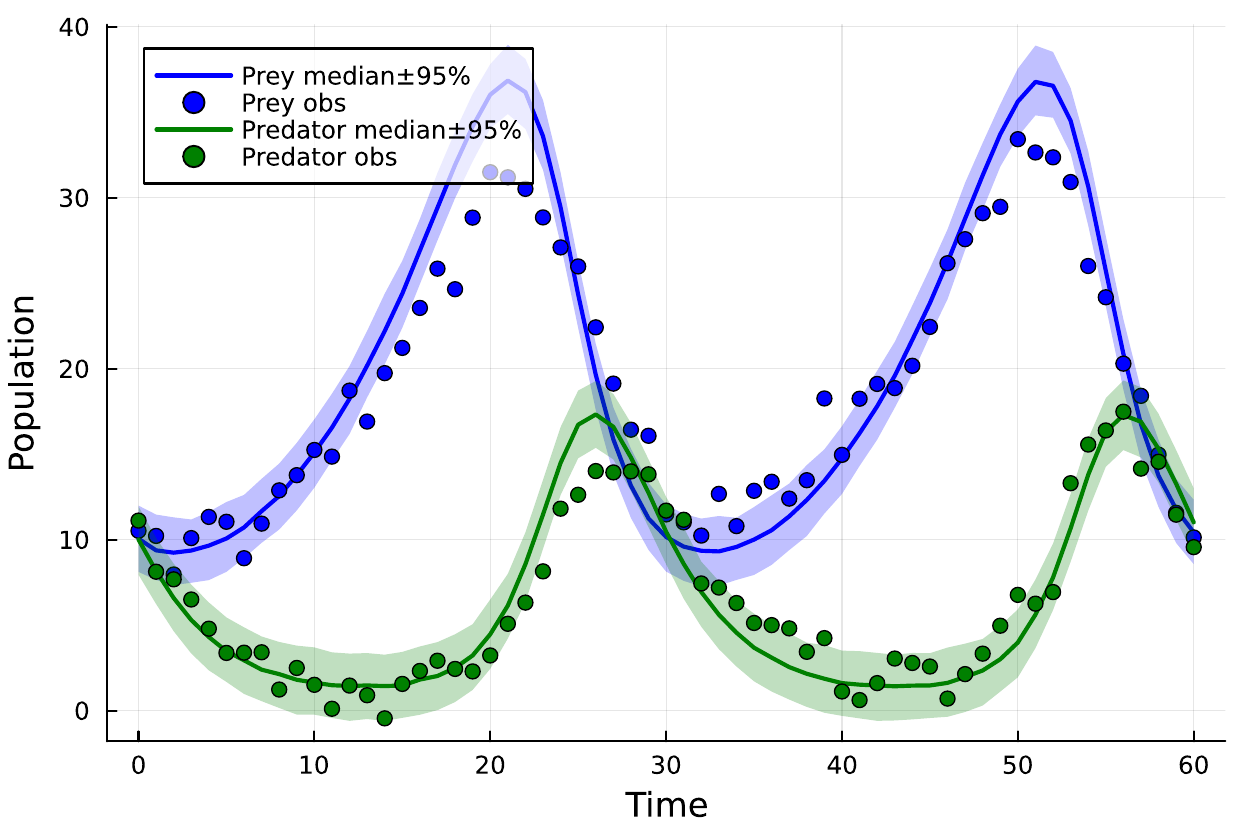}
        \caption{Standard Bayes, fixed $\sigma$}
        \label{fig:lv-fixed-standard}
    \end{subfigure}

    \par\medskip

    \begin{subfigure}[t]{0.48\textwidth}
        \centering
        \includegraphics[width=\linewidth]{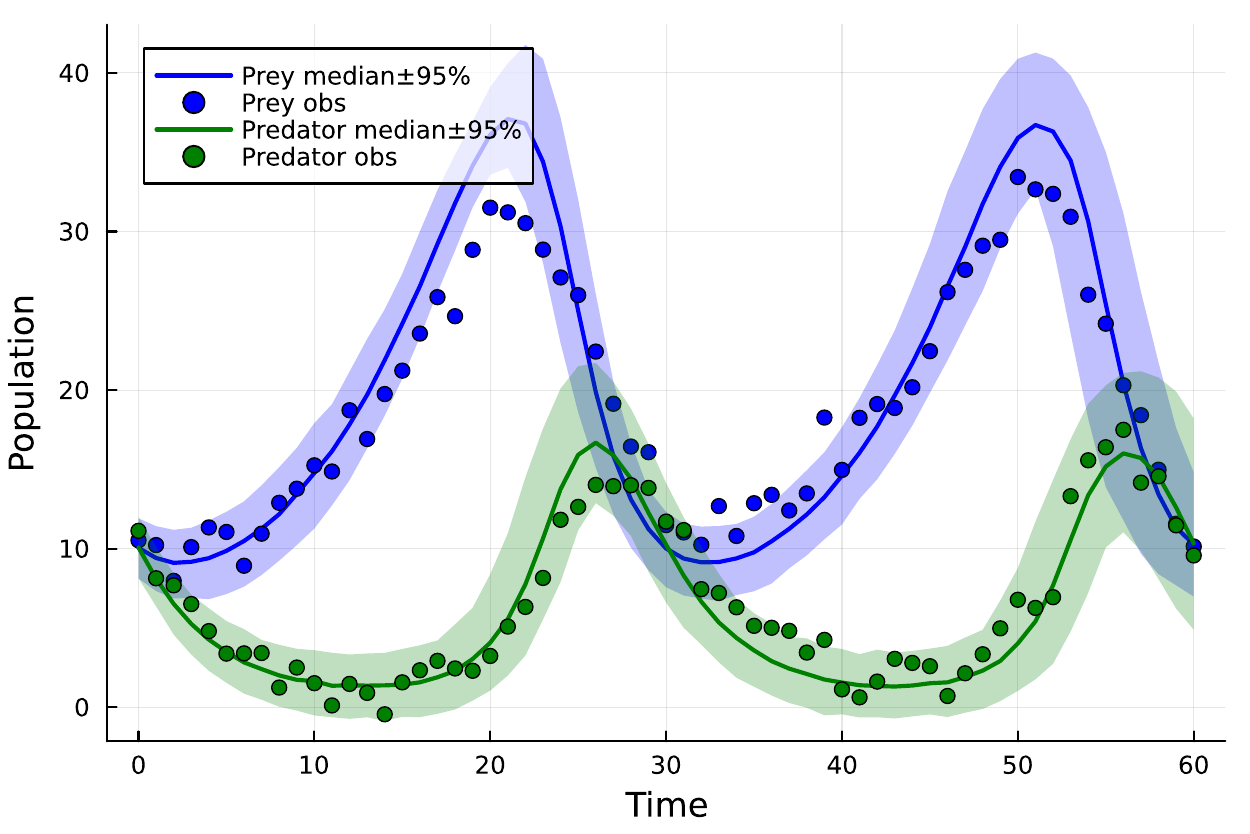}
        \caption{ESIPP, fixed $\sigma$}
        \label{fig:lv-fixed-esipp}
    \end{subfigure}

    \caption{Posterior predictive distributions for the
    Lotka--Volterra model under (A) standard Bayes with $\sigma$
    estimated jointly with the mechanistic parameters,
    (B) standard Bayes with $\sigma$ fixed, and
    (C) ESIPP with $\sigma$ fixed.
    Points denote the observed prey and predator populations,
    solid lines denote posterior predictive medians, and shaded
    regions denote 95\% predictive intervals.}
    \label{fig:lv-pred}
    \par\medskip
    {\small\justifying\noindent Alt text: Three panels plot population size against time from 0 to 60, with the observed prey and predator counts as points, posterior predictive medians as lines and 95\% predictive intervals as shaded bands. In panel A, standard Bayes with $\sigma$ estimated, the bands are wide and cover most points. In panel B, standard Bayes with $\sigma$ fixed, the bands are narrow and many points fall outside them. In panel C, ESIPP with $\sigma$ fixed, the bands are wider than in panel B and cover more of the points.\par}
\end{figure}

We first estimate $\sigma$ jointly with $\alpha$ and $\beta$, to examine whether a more flexible observation model can accommodate the discrepancy between the stochastic system and the deterministic model. The posterior of $\sigma$ is centered substantially above its true value $\sigma=1$, while the posteriors of $\alpha$ and $\beta$ remain overconcentrated and biased away from their true values (Supplementary Figure~S1). Part of the variability from the omitted stochastic process is absorbed into the estimated observation noise, and the uncertainty in the parameters is substantially underestimated. The posterior predictive distribution captures the main oscillations of the observations, but its intervals are much wider and potentially overdispersed (Figure~\ref{fig:lv-pred}\subref{fig:lv-est-sigma-pred}). Estimating the observation noise alone therefore does not resolve the structural misspecification.

\begin{figure}[!htbp]
    \centering
    \includegraphics[width=0.7\linewidth]{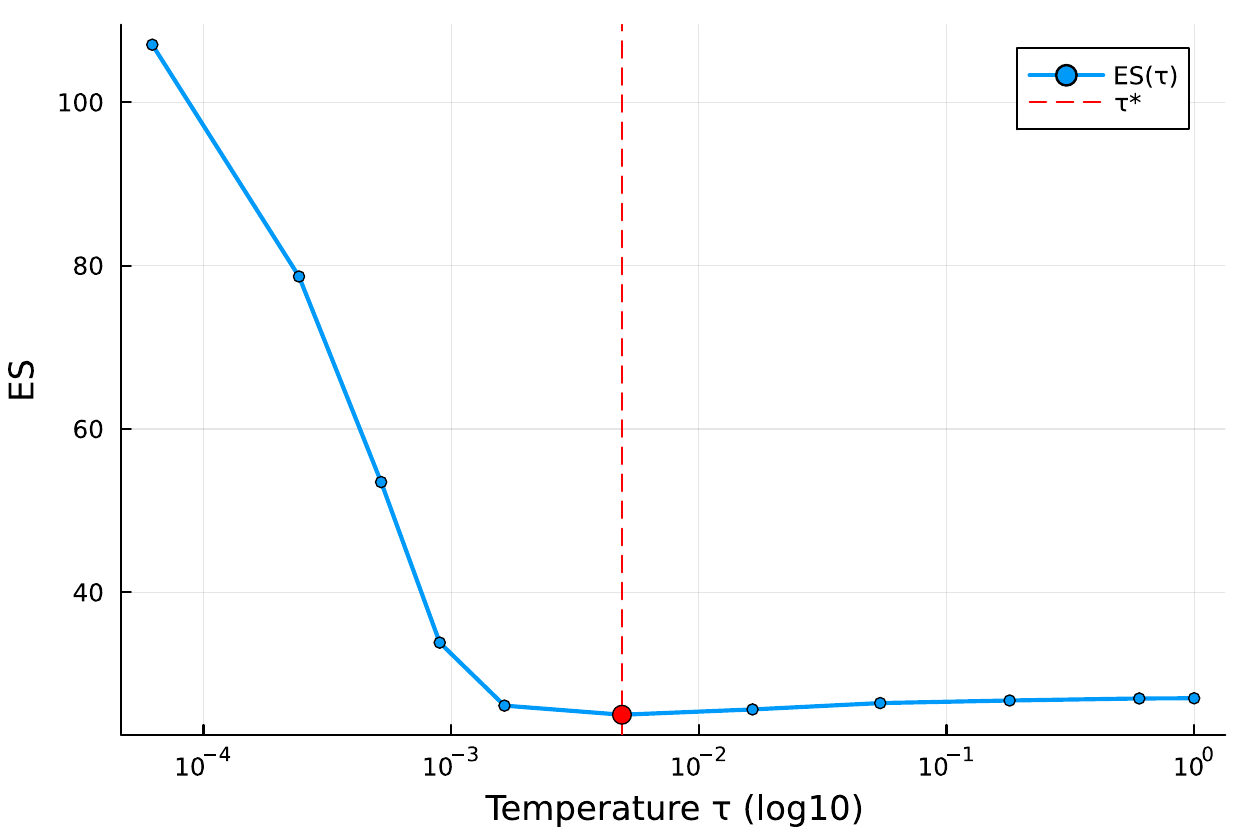}
    \caption{ES against the temperature $\tau$ for the Lotka--Volterra model, with $\sigma$ fixed at its true value.}
    \label{fig:lv-es}
    \par\medskip
    {\small\justifying\noindent Alt text: A line plot of the energy score against the temperature on a logarithmic axis from $10^{-4}$ to 1. The score is about 100 at the smallest temperatures, falls steeply to its minimum at a temperature between $10^{-3}$ and $10^{-2}$, marked by a vertical dashed line, and rises slightly for larger temperatures up to one.\par}
\end{figure}

We therefore treat $\sigma=1$ as known, which isolates the effect of likelihood tempering, and compare standard Bayesian inference ($\tau=1$) with ESIPP. The ES varies smoothly with $\tau$ and attains its minimum at a value smaller than one (Figure~\ref{fig:lv-es}), so the standard posterior is suboptimal in this setup. The power posterior is noticeably more dispersed than the standard posterior, and its mass also shifts (Supplementary Figure~S1), which suggests that tempering alleviates the overconfidence caused by misspecification. The difference is clearer in the predictive distributions: the standard Bayesian predictive is overly concentrated and does not capture the variability of the observed trajectories (Figure~\ref{fig:lv-pred}\subref{fig:lv-fixed-standard}), whereas ESIPP produces wider predictive bands that better follow the data (Figure~\ref{fig:lv-pred}\subref{fig:lv-fixed-esipp}). Over 100 independent runs with different random seeds (Table~\ref{tab:lv-summary}), the tempered approach achieves much higher empirical coverage, a lower root mean squared error (RMSE) and a smaller ES, with wider predictive intervals.

\begin{table}[htbp]
\centering
\caption{Average performance over 100 simulation replicates for
the Lotka--Volterra model, with the observation noise standard
deviation fixed at $\sigma=1$ for both methods.}
\label{tab:lv-summary}
\begin{tabular}{lcc}
\toprule
Metric & Standard Bayes & ESIPP \\
\midrule
Energy score & 40.926 & 36.789 \\
95\% predictive interval coverage (Prey) & 0.547 & 0.812 \\
95\% predictive interval coverage (Predator) & 0.690 & 0.915 \\
RMSE (Prey) & 3.843 & 3.696 \\
RMSE (Predator) & 2.419 & 2.330 \\
Mean 95\% predictive interval width (Prey) & 3.936 & 10.577 \\
Mean 95\% predictive interval width (Predator) & 3.932 & 7.984 \\
\bottomrule
\end{tabular}
\end{table}

\subsubsection{FitzHugh--Nagumo model}

We now consider the FitzHugh--Nagumo model, a two-dimensional system commonly used to describe excitation and recovery in neuronal dynamics, with a fast membrane potential $v$ and a slower recovery variable $w$:
\begin{equation}
\frac{dv(t)}{dt}=v(t)-\frac{v(t)^3}{3}-w(t)+I_{\mathrm{ext}},
\qquad
\frac{dw(t)}{dt}=\frac{v(t)+a-bw(t)}{\tau}.
\label{eq:fhn}
\end{equation}
Here $a$ and $b$ control the recovery dynamics, $\tau$ determines the time scale of the recovery variable, and $I_{\mathrm{ext}}$ denotes an external input current. Periodic external stimulation of FitzHugh--Nagumo systems has been studied with periodic pulse trains \citep{yoshino_synthetic_1999} and with a sinusoidal current in a coupled system \citep{bosco_influence_2024}. Motivated by these studies, we generate the data with the time-varying input $I_{\mathrm{ext}}(t)=I_0+\delta\sin(2\pi t/T)$ in place of the constant $I_{\mathrm{ext}}$ in~\eqref{eq:fhn}, and perform inference with the standard model, in which $I_{\mathrm{ext}}$ is constant. The fitted model is therefore structurally misspecified: it must approximate the forced dynamics with a single value of $I_{\mathrm{ext}}$, while the other mechanistic parameters may adjust to compensate. The parameters are set to $a=0.7$, $b=0.8$, $\tau=12.5$, $I_0=0.5$, $\delta=0.12$ and $T=32$, with initial condition $(v(0),w(0))=(-1,1)$. The system is simulated over $[0,32]$, and both variables are observed every $0.3$ time units with independent Gaussian noise of standard deviation $\sigma=0.03$. For both standard Bayesian inference and ESIPP, we assign independent uniform priors $a \sim \mathrm{Uniform}(0.4,1.0)$, $b \sim \mathrm{Uniform}(0.4,1.0)$, $\tau \sim \mathrm{Uniform}(8,18)$ and $I_{\mathrm{ext}} \sim \mathrm{Uniform}(0.2,0.9)$.

\begin{figure}[!htbp]
    \centering
    \captionsetup[subfigure]{labelformat=parens}
    \renewcommand{\thesubfigure}{\Alph{subfigure}}

    \begin{subfigure}[t]{0.48\textwidth}
        \centering
        \includegraphics[width=\linewidth]{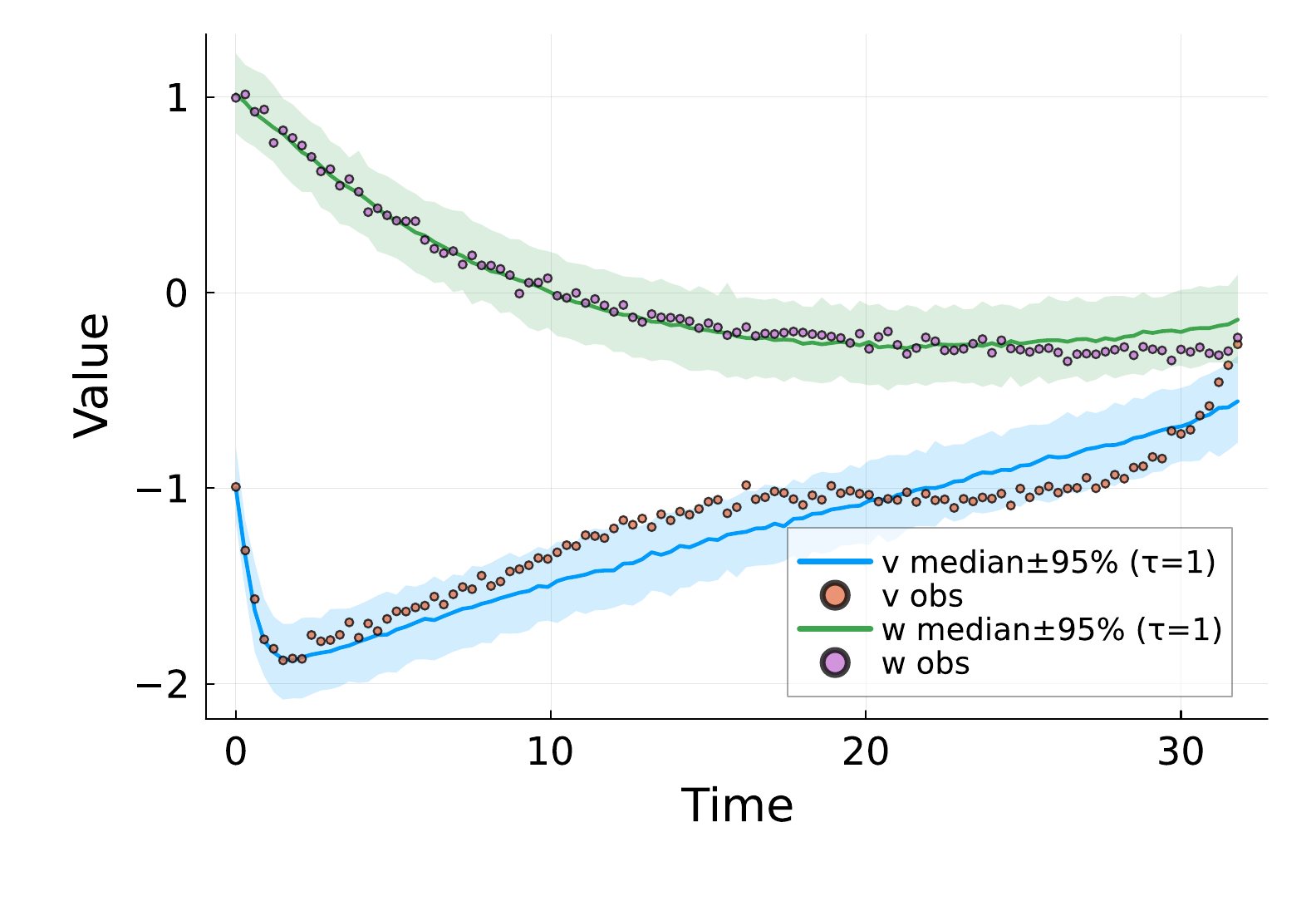}
        \caption{Standard Bayes, estimated $\sigma$}
        \label{fig:fhn_estSigma_pred}
    \end{subfigure}
    \hfill
    \begin{subfigure}[t]{0.48\textwidth}
        \centering
        \includegraphics[width=\linewidth]{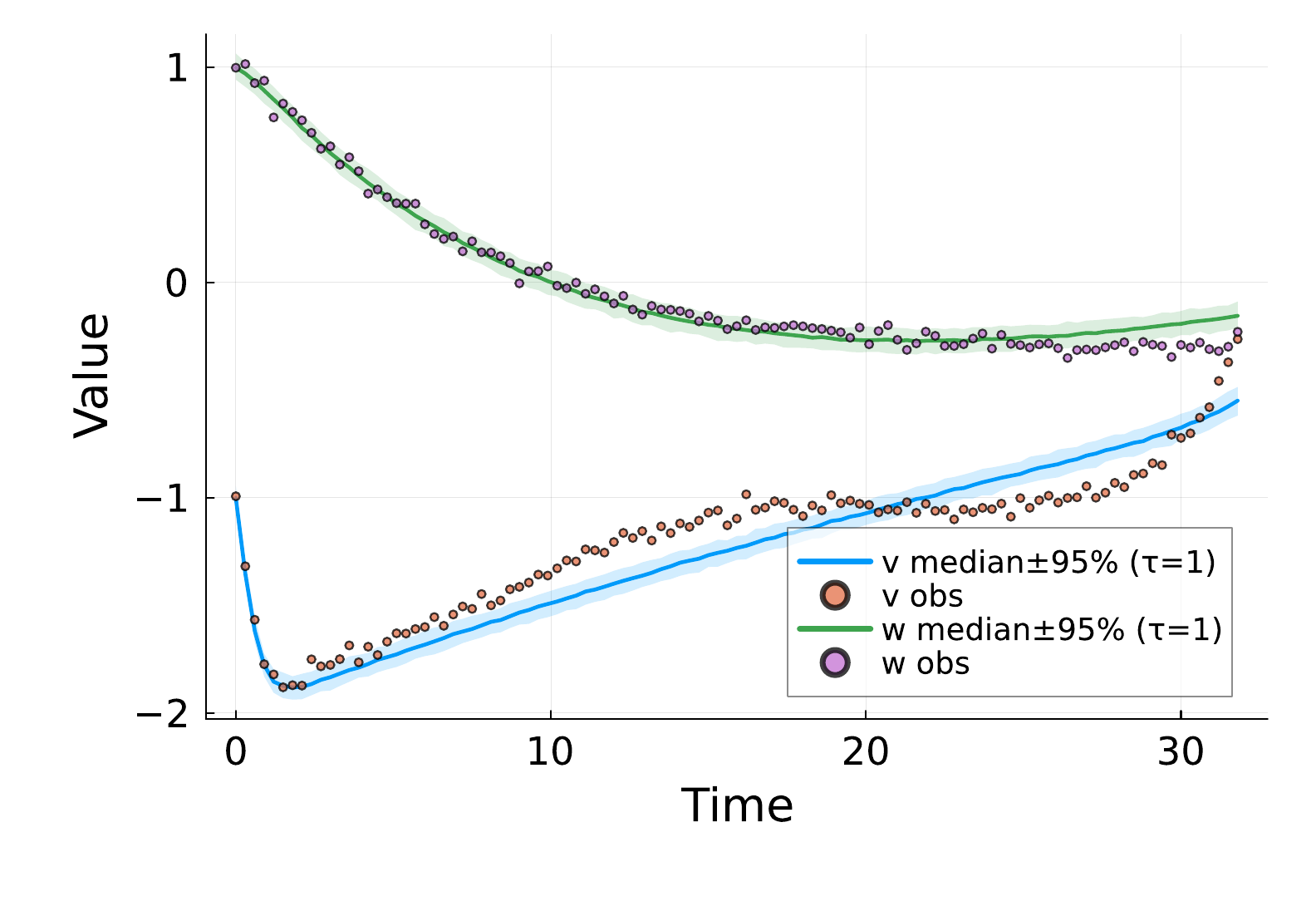}
        \caption{Standard Bayes, fixed $\sigma$}
        \label{fig:fhn_fixed_standard}
    \end{subfigure}

    \par\medskip

    \begin{subfigure}[t]{0.48\textwidth}
        \centering
        \includegraphics[width=\linewidth]{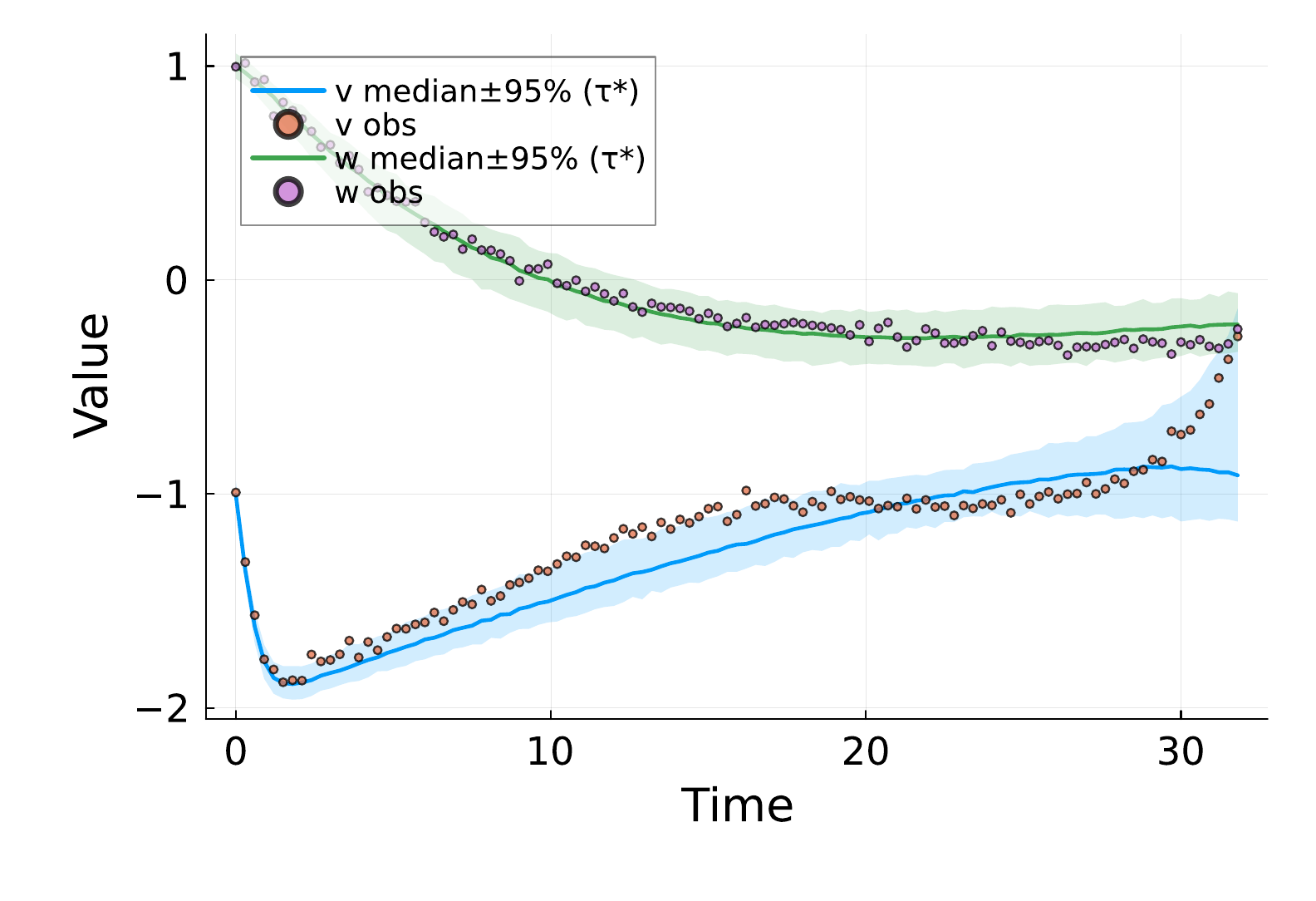}
        \caption{ESIPP, fixed $\sigma$}
        \label{fig:fhn_fixed_esipp}
    \end{subfigure}

    \caption{Posterior predictive distributions for the
    FitzHugh--Nagumo model under (A) standard Bayes with $\sigma$
    estimated jointly with the mechanistic parameters,
    (B) standard Bayes with $\sigma$ fixed, and
    (C) ESIPP with $\sigma$ fixed.
    Solid lines denote posterior predictive medians, shaded regions
    denote 95\% predictive intervals, and points denote observations
    of the membrane potential $v$ and recovery variable $w$.}
    \label{fig:fhn}
    \par\medskip
    {\small\justifying\noindent Alt text: Three panels plot the membrane potential $v$ and the recovery variable $w$ against time from 0 to 32, with the observations as points, posterior predictive medians as lines and 95\% predictive intervals as shaded bands. In panel A, standard Bayes with $\sigma$ estimated, the bands are relatively wide. In panel B, standard Bayes with $\sigma$ fixed, the bands are narrow and many observations of $v$ lie outside them. In panel C, ESIPP with $\sigma$ fixed, the bands are wider and cover more of the observations, particularly where they depart from the fitted trajectory.\par}
\end{figure}

We first estimate $\sigma$ jointly with $a$, $b$, $\tau$ and $I_{\mathrm{ext}}$, with $\sigma \sim \mathrm{Uniform}(0.005,0.20)$ independently of the model parameters. The marginal posteriors of $a$, $b$, $\tau$ and $I_{\mathrm{ext}}$ then concentrate away from their true values, and their 95\% credible intervals do not contain the corresponding baseline values (Supplementary Figure~S2). The posterior of $\sigma$ concentrates around $0.10$, well above its true value $0.03$: part of the discrepancy from the time-varying input is absorbed into the estimated observation variance, and estimating the noise does not remove the bias in the mechanistic parameters. The predictive intervals are then relatively wide (Figure~\ref{fig:fhn}\subref{fig:fhn_estSigma_pred}), because much of the additional uncertainty is represented through the estimated observation variance.

We next fix the observation noise at its true value, $\sigma=0.03$. This prevents the structural discrepancy from being absorbed through a larger observation variance and shows whether tempering can instead represent it through uncertainty in the mechanistic parameters. The ES decreases as the temperature is reduced from one and reaches its minimum at approximately $\tau^*=0.00347$ (Supplementary Figure~S3), so the standard posterior with $\tau=1$ does not give the best predictive performance. The standard posterior is highly concentrated, with the posteriors of $b$, $\tau$ and $I_{\mathrm{ext}}$ away from the true values, whereas the posteriors under ESIPP are substantially more dispersed (Supplementary Figure~S2). Under standard Bayes the predictive distribution is concentrated around the trajectory of the fitted constant-input model, which cannot reproduce the dynamics generated by the changing input (Figure~\ref{fig:fhn}\subref{fig:fhn_fixed_standard}). ESIPP produces wider predictive intervals, particularly where the observations depart from the constant-input trajectory (Figure~\ref{fig:fhn}\subref{fig:fhn_fixed_esipp}).

To assess whether the benefits of tempering persist across simulated datasets, we compare standard Bayesian inference and ESIPP over 100 repeated simulations, applying both methods to the same observations (Table~\ref{tab:fhn-summary}). ESIPP reduces the mean ES from $1.605$ to $1.494$, and predictive coverage increases for both state variables, with wider predictive intervals.

\begin{table}[htbp]
\centering
\caption{Average performance over 100 repeated simulations for the
FitzHugh--Nagumo model, with $\sigma$ fixed at its true value.}
\label{tab:fhn-summary}
\begin{tabular}{lcc}
\toprule
Metric & Standard Bayes & ESIPP \\
\midrule
Energy score & 1.605 & 1.494 \\
95\% predictive interval coverage ($v$) & 0.212 & 0.553 \\
95\% predictive interval coverage ($w$) & 0.754 & 0.971 \\
RMSE ($v$) & 0.134 & 0.140 \\
RMSE ($w$) & 0.052 & 0.049 \\
Mean 95\% predictive interval width ($v$) & 0.117 & 0.253 \\
Mean 95\% predictive interval width ($w$) & 0.116 & 0.223 \\
\bottomrule
\end{tabular}
\end{table}

\subsection{Real data case study}\label{sec:realdata}

We now apply ESIPP to a nonlinear ODE model of malaria transmission. Malaria transmission is a challenging setting for mechanistic inference because observed incidence reflects interactions among infection, acquired immunity, treatment, seasonality and other sources of population heterogeneity \citep[e.g.,][]{smith_agent-based_2018}. Compartmental ODE models summarize these mechanisms interpretably, but they inevitably simplify the transmission process. We use the model of \citet{alahmadiComparisonApproximateExact2020b}, with four compartments: susceptible non-immune individuals $S(t)$, infected individuals without prior immunity $I_1(t)$, infected individuals with prior immunity $I_2(t)$, and recovered individuals with immunity $R(t)$. The dynamics are
\begin{align}
\frac{dS}{dt} &= \frac{P}{L} - \left(\lambda + \frac{1}{L}\right)S + \frac{1}{d_{\mathrm{imm}}}R, \nonumber\\
\frac{dI_1}{dt} &= \lambda S - \left(\frac{\eta_0 p_1}{d_{\mathrm{treat}}} + \frac{1-\eta_0 p_1}{d_{\mathrm{in}}} + \frac{1}{L}\right)I_1, \nonumber\\
\frac{dI_2}{dt} &= \lambda R - \left(\frac{\eta_0 p_2}{d_{\mathrm{treat}}} + \frac{1-\eta_0 p_2}{d_{\mathrm{in}}} + \frac{1}{L}\right)I_2, \label{eq:malaria}\\
\frac{dR}{dt} &= \left(\frac{\eta_0 p_1}{d_{\mathrm{treat}}} + \frac{1-\eta_0 p_1}{d_{\mathrm{in}}}\right) I_1
+ \left(\frac{\eta_0 p_2}{d_{\mathrm{treat}}} + \frac{1-\eta_0 p_2}{d_{\mathrm{in}}}\right) I_2
- \left(\lambda + \frac{1}{d_{\mathrm{imm}}} + \frac{1}{L}\right) R, \nonumber
\end{align}
with force of infection $\lambda = R_0(t)\{1/L + 1/d_{\mathrm{in}}\}(I_1 + I_2)/P$ and cumulative number of observed (treated) cases $W(t)$, where $dW/dt = \lambda S \eta_0 p_1 + \lambda R \eta_0 p_2$. Here $P$ is the total population size, $L$ the average lifespan, $d_{\mathrm{imm}}$ the average duration of immunity, $d_{\mathrm{in}}$ the average duration of untreated infection and $d_{\mathrm{treat}}$ the average duration of treated infection. The parameters $p_1$ and $p_2$ are the proportions of infections that are clinically detectable in individuals without and with prior immunity, and $\eta_0$ is the proportion of clinically infected individuals who receive treatment. The basic reproduction number varies seasonally, $R_0(t)=R_m[1+A\cos\{2\pi(t-\phi)\}]$, with $t$ in years, mean $R_m=1.23$, relative amplitude $A=0.67$ and phase $\phi=3/12$, all fixed. The model-predicted number of new cases in the month $[t-1,t)$ is $C_t = W(t) - W(t-1)$.

Given the large range of the observed malaria case counts, we model the observations on the log scale. With $y_t$ the observed monthly case count at time $t$, we assume $\log(y_t+1) \sim N\{\log(C_t+1),\sigma_{\log}^2\}$, where $\sigma_{\log}$ is the standard deviation of the observation noise on the log scale. The data are monthly counts of malaria cases registered nationwide in Afghanistan from January 2005 to September 2015, as used by \citet{alahmadiComparisonApproximateExact2020b}, who give their source and further details. The model is fitted to the first five years of these observations, and the following year is held out for forward prediction. We first estimate $\sigma_{\log}$ jointly with the mechanistic parameters. The estimated observation noise then becomes so large that the posterior predictive intervals are excessively wide, extending far beyond the scale of the observed data (Supplementary Figure~S4). A substantial part of the model discrepancy is absorbed into $\sigma_{\log}$, which leads to an implausibly overdispersed predictive distribution rather than a satisfactory way to mitigate the effects of model misspecification.

\begin{figure}[!htbp]
    \centering
    \includegraphics[width=0.72\textwidth]{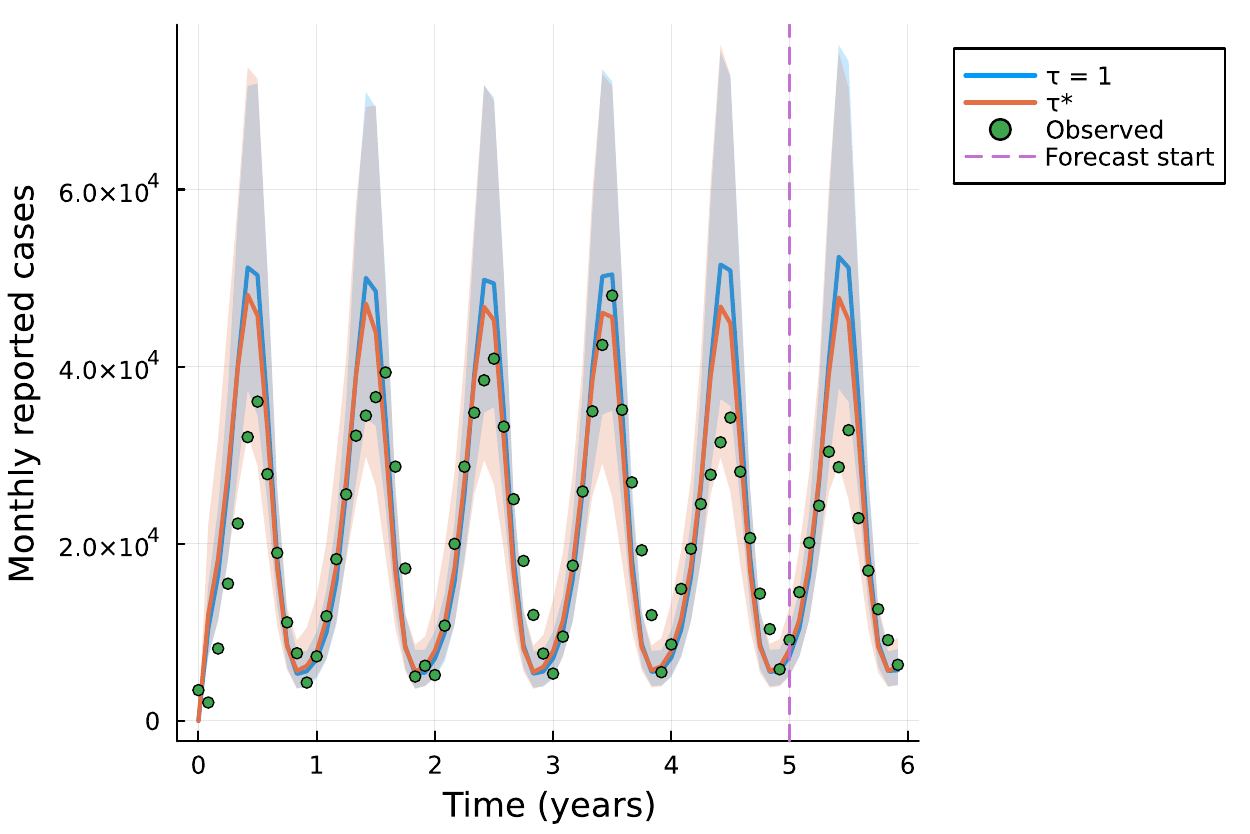}
    \caption{Posterior predictive distributions for the malaria model under the standard posterior ($\tau=1$) and ESIPP ($\tau^*$), with $\sigma_{\log}$ fixed. The model is fitted to the first five years of observations and evaluated on the following year.}
    \label{fig:malaria-fixed-ppd}
    \par\medskip
    {\small\justifying\noindent Alt text: Monthly reported malaria cases against time over six years, with the observed counts as points and a vertical dashed line at five years marking the start of the forecast year. Predictive medians and 95\% predictive intervals are shown for the standard posterior and for ESIPP. Both follow the seasonal peaks, and the ESIPP interval is wider and covers more of the low-incidence observations, particularly in the forecast year.\par}
\end{figure}

We then fix $\sigma_{\log}$ at $\hat{\sigma}_{\log}=0.183$, the estimate from a Gaussian process fitted to the log-transformed training data, to examine the effect of likelihood tempering. The predictive ES is then minimized at approximately $\tau^* \approx 0.057$, and the tempered posteriors are more dispersed than the standard posteriors, indicating increased parameter uncertainty (Supplementary Figure~S5). The standard posterior ($\tau=1$) produces relatively concentrated predictive intervals, whereas ESIPP ($\tau^*$) yields wider predictive uncertainty and better coverage of lower-incidence observations, particularly in the forecast period (Figure~\ref{fig:malaria-fixed-ppd}). Likelihood tempering can therefore improve predictive uncertainty quantification when the deterministic malaria model does not fully capture the variability in the observed data.

\section{Discussion}
\label{s:discuss}

This paper proposes a robust Bayesian inference approach for ODE models based on predictive performance. By selecting the temperature of the power posterior with the ES, the proposed method can reduce posterior overconfidence when model misspecification leaves the standard posterior predictive distribution too narrow. Across the simulation studies and the malaria application, likelihood tempering produced wider predictive intervals with higher coverage when the standard posterior was too concentrated, without a guarantee of nominal coverage. Section~\ref{sec:theory} gives a simple reason in its models: with enough data, a working error variance below the true one makes the standard predictive too narrow, and tempering widens it without estimating the variance.

These results are consistent with the motivation for likelihood tempering under model misspecification, where reducing the influence of an overly informative likelihood can mitigate posterior over-concentration \citep{grunwaldInconsistencyBayesianInference2017, holmesAssigningValuePower2017, millerRobustBayesianInference2019, mclatchiePredictivePerformancePower2025}. Our approach belongs to a family of methods that calibrate the learning rate, or temperature, of a generalized posterior. SafeBayes chooses it by cumulative predictive loss \citep{grunwaldSafeBayesianLearning2012a, grunwaldInconsistencyBayesianInference2017}, \citet{holmesAssigningValuePower2017} by matching Fisher information, and \citet{syringCalibratingGeneralPosterior2019} by the frequentist coverage of credible regions, while the coarsened posterior of \citet{millerRobustBayesianInference2019} ties it to a tolerated discrepancy between the model and the data. ESIPP instead chooses the temperature by a strictly proper multivariate scoring rule, evaluated on the predictive distribution of the whole trajectory, which suits ODE models whose predictions are joint over time and state. Unlike the PrO posterior \citep{mclatchiePredictivelyOrientedPosteriors2026} and prediction-centric uncertainty quantification \citep{shenPredictioncentricUncertaintyQuantification2025}, it keeps the power posterior. Our theoretical results complement those of \citet{mclatchiePredictivePerformancePower2025} on the predictive performance of power posteriors by giving, under the conditions stated in Section~\ref{sec:theory} and Appendices~F and~H, the sign of the effect of tempering under misspecification.

Computationally, ESIPP needs one run of an adaptive tempered SMC sampler, the same kind of run that standard Bayesian inference with SMC uses to reach the posterior at $\tau=1$. The power posteriors on the ladder are by-products of that run, so no separate fit is needed for each candidate temperature, in contrast with SafeBayes, which updates the posterior sequentially for each candidate learning rate. The additional work at each temperature is one ODE solve per particle, to simulate the posterior predictive draws, and one evaluation of the ES, whose pairwise term needs $O(J^2)$ distances between predictive draws of the size of the data. The Metropolis--Hastings moves already require at least one ODE solve per particle and step, and all experiments ran on a laptop.

The main limitation is the lack of flexibility in the posterior. The power posterior only tempers the likelihood, which flattens the posterior distribution but does not substantially shift its mass, so while the proposed method can alleviate overconfidence, it may not fully correct the bias caused by model misspecification. One direction for future work is to consider more flexible approximations of the posterior distribution, such as variational inference, where both the mean and the covariance can be optimized for predictive performance measures like the ES. Another is to extend the approach to gradient matching methods for ODE models \citep{ramsayParameterEstimationDifferential2007, calderheadAcceleratingBayesianInference2008}, which avoid repeated numerical integration by constructing smooth approximations to trajectories and matching their derivatives to those implied by the ODE system. These methods are typically applied to well-specified models, and taking misspecification into account would be of practical significance.


\section*{Acknowledgements}\pdfbookmark[1]{Acknowledgements}{bm:Acknowledgements}

JX, TTN, CD, and JF were supported by the Australian Research Council
Centre of Excellence for the Mathematical Analysis of Cellular
Systems (MACSYS) (CE230100001).
CD was supported by an Australian Research Council Future
Fellowship (FT210100260) and Australian Research Council Discovery Project (DP260101525).

The authors used Claude (Anthropic), a large language model, to assist with drafting and editing text, checking mathematical derivations and searching the literature. All content was reviewed and verified by the authors, who take full responsibility for the manuscript. 

\section*{Data Availability}\pdfbookmark[1]{Data Availability}{bm:DataAvailability}

\begin{sloppypar}
The malaria data analyzed in Section~\ref{sec:realdata} are the monthly case counts used by \citet{alahmadiComparisonApproximateExact2020b}, who give their source. The code that generates the simulated data and reproduces all analyses is available at \url{https://github.com/jiaminxu1208-ux/Robust-Bayesian-Inference-ODE}.
\end{sloppypar}


\bibliographystyle{apalike}
\bibliography{references}

@misc{mclatchiePredictivelyOrientedPosteriors2026,
	title = {Predictively oriented posteriors},
	author = {McLatchie, Yann and Cherief-Abdellatif, Badr-Eddine and Frazier, David T. and Knoblauch, Jeremias},
	publisher = {arXiv},
	year = {2026},
    note = {arXiv preprint arXiv:2510.01915}
}

@article{zhangEentropyKLentropyAnalysis2006,
	title = {From {$\varepsilon$}-entropy to {KL}-entropy: {Analysis} of minimum information complexity density estimation},
	author = {Zhang, Tong},
	journal = {The Annals of Statistics},
	volume = {34},
	number = {5},
	pages = {2180--2210},
	year = {2006},
}

@inproceedings{dondelingerODEParameterInference,
	title = {{ODE} parameter inference using adaptive gradient matching with {Gaussian} processes},
	author = {Dondelinger, F and Filippone, M and Rogers, S and Husmeier, D},
        volume    = {31},
        pages     = {216--228},
        year      = {2013},
        publisher = {Proceedings of Machine Learning Research},
        booktitle = {Proceedings of the Sixteenth International Conference on Artificial Intelligence and Statistics},
}

@article{valderrama-bahamondezMCMCTechniquesParameter2019,
	title = {{MCMC} techniques for parameter estimation of {ODE} based models in systems biology},
	volume = {5},
	journal = {Frontiers in Applied Mathematics and Statistics},
	author = {Valderrama-Bahamóndez, Gloria and Fröhlich, Holger},
	pages = {55},
	year = {2019},
}

@article{ramsayParameterEstimationDifferential2007,
	title = {Parameter estimation for differential equations: {A} generalized smoothing approach},
	author = {Ramsay, J. O. and Hooker, G. and Campbell, D. and Cao, J.},
	journal = {Journal of the Royal Statistical Society Series B: Statistical Methodology},
	volume = {69},
	number = {5},
	pages = {741--796},
	year = {2007},
}

@article{drovandiEstimationParametersMacroparasite2011,
	title = {Estimation of parameters for macroparasite population evolution using approximate {Bayesian} computation},
	author = {Drovandi, C. C. and Pettitt, A. N.},
	journal = {Biometrics},
	volume = {67},
	number = {1},
	pages = {225--233},
	year = {2011},
}

@article{jasraInferenceLevydrivenStochastic2011,
	title = {Inference for {Lévy}-driven stochastic volatility models via adaptive sequential {Monte Carlo}},
	author = {Jasra, Ajay and Stephens, David A. and Doucet, Arnaud and Tsagaris, Theodoros},
	journal = {Scandinavian Journal of Statistics},
	volume = {38},
	number = {1},
	pages = {1--22},
	year = {2011},
}

@misc{salimiBayesianInferenceOrdinary2026,
	title = {{Bayesian} inference for ordinary differential equations models with heteroscedastic measurement error},
	author = {Salimi, Selva and Warne, David J. and Drovandi, Christopher},
	publisher = {arXiv},
	year = {2026},
	note = {arXiv preprint arXiv:2603.21549}
}

@inproceedings{shahroudiEvaluationTrajectoryDistribution2024,
	title = {Evaluation of trajectory distribution predictions with energy score},
	booktitle = {Proceedings of the 41st International Conference on Machine Learning},
    publisher = {Proceedings of Machine Learning Research},
      volume     = {235},
  pages    = {44322--44341},
	author = {Shahroudi, Novin and Lepson, Mihkel and Kull, Meelis},
	year = {2024},
}

@techreport{pinsonDiscriminationAbilityEnergy2013,
	title = {Discrimination ability of the energy score},
	author={Pinson, Pierre and Tastu, Julija},
  institution={Technical University of Denmark},
  series={DTU Compute Technical Report-2013},
  number={15},
  year={2013}
}

@article{delmoralSequentialMonteCarlo2006,
	title = {Sequential {Monte}  {Carlo} samplers},
	author = {Del Moral, Pierre and Doucet, Arnaud and Jasra, Ajay},
	journal = {Journal of the Royal Statistical Society Series B: Statistical Methodology},
	volume = {68},
	number = {3},
	pages = {411--436},
	year = {2006},
}

@article{liuSequentialMonteCarlo1998,
	title = {Sequential {Monte} {Carlo} methods for dynamic systems},
	author = {Liu, Jun S. and Chen, Rong},
	journal = {Journal of the American Statistical Association},
	volume = {93},
	number = {443},
	pages = {1032--1044},
	year = {1998},

}

@article{huangBayesianApproachEstimate2020,
	title = {A {Bayesian} approach to estimate parameters of ordinary differential equation},
	author = {Huang, Hanwen and Handel, Andreas and Song, Xiao},
	journal = {Computational Statistics},
	volume = {35},
	number = {3},
	pages = {1481--1499},
	year = {2020},
}

@article{walkerBayesianInferenceMisspecified2013,
	title = {{Bayesian} inference with misspecified models},
	author = {Walker, Stephen G.},
	journal = {Journal of Statistical Planning and Inference},
	volume = {143},
	number = {10},
	pages = {1621--1633},
	year = {2013},
}

@incollection{grunwaldSafeBayesianLearning2012a,
	title = {The safe {Bayesian}: {Learning} the learning rate via the mixability gap},
	author = {Grünwald, Peter},
	booktitle = {Algorithmic {Learning} {Theory}},
	volume = {7568},
	pages = {169--183},
	publisher = {Springer Berlin Heidelberg},
	address = {Berlin, Heidelberg},
	year = {2012},
}

@article{kleijnBernsteinvonmisesTheoremMisspecification2012,
	title = {The {Bernstein}--von {Mises} theorem under misspecification},
	author = {Kleijn, B. J. K. and van der Vaart, A. W.},
	journal = {Electronic Journal of Statistics},
	volume = {6},
	pages = {354--381},
	year = {2012},
}

@article{hoffman_no-u-turn_2014,
	title = {The {No}-{U}-{Turn} {Sampler}: {Adaptively} {Setting} {Path} {Lengths} in {Hamiltonian} {Monte} {Carlo}},
	volume = {15},
	number = {47},
	journal = {Journal of Machine Learning Research},
	author = {Hoffman, Matthew D. and Gelman, Andrew},
	year = {2014},
	pages = {1593--1623},
}

@article{giampiccoloRobustParameterEstimation2024,
	title = {Robust parameter estimation and identifiability analysis with hybrid neural ordinary differential equations in computational biology},
	author = {Giampiccolo, Stefano and Reali, Federico and Fochesato, Anna and Iacca, Giovanni and Marchetti, Luca},
	journal = {npj Systems Biology and Applications},
	volume = {10},
	number = {1},
	pages = {139},
	year = {2024},
}

@article{alahmadiComparisonApproximateExact2020b,
	title = {A comparison of approximate versus exact techniques for {Bayesian} parameter inference in nonlinear ordinary differential equation models},
	author = {Alahmadi, Amani A. and Flegg, Jennifer A. and Cochrane, Davis G. and Drovandi, Christopher C. and Keith, Jonathan M.},
	journal = {Royal Society Open Science},
	volume = {7},
	number = {3},
	pages = {191315},
	year = {2020},
}

@article{girolamiBayesianInferenceDifferential2008,
	title = {{Bayesian} inference for differential equations},
	author = {Girolami, Mark},
	journal = {Theoretical Computer Science},
	volume = {408},
	number = {1},
	pages = {4--16},
	year = {2008},
}

@article{gaoNeuralODEbasedFrequency2025,
	title = {Neural {ODE}-based frequency stability assessment and control of energy storage systems},
	author = {Gao, Song and Liu, Enren and Wu, Zhuorui and Li, Jun and Zhang, Meng},
	journal = {Applied Sciences},
	volume = {15},
    number  = {22},
	pages = {12048},
	year = {2025},
}

@article{lyddonGeneralBayesianUpdating2018,
	title = {General {Bayesian} updating and the loss-likelihood bootstrap},
	author = {Lyddon, Simon and Holmes, Chris and Walker, Stephen},
	 journal = {Biometrika},
    year    = {2019},
    volume  = {106},
    number  = {2},
    pages   = {465--478},
}

@article{bissiriGeneralFrameworkUpdating2016,
	title = {A general framework for updating belief distributions},
	author = {Bissiri, Pier Giovanni and Holmes, Chris and Walker, Stephen},
	journal = {Journal of the Royal Statistical Society Series B: Statistical Methodology},
	volume = {78},
	number = {5},
	pages = {1103--1130},
	year = {2016},
}

@article{holmesAssigningValuePower2017,
	title = {Assigning a value to a power likelihood in a general {Bayesian} model},
	author = {Holmes, Chris and Walker, Stephen},
	journal = {Biometrika},
    volume  = {104},
    number  = {2},
    pages   = {497--503},
    year    = {2017},
}

@article{frazierModelMisspecificationApproximate2020,
	title = {Model misspecification in approximate {Bayesian} computation: {Consequences} and diagnostics},
	author = {Frazier, David T. and Robert, Christian P. and Rousseau, Judith},
	journal = {Journal of the Royal Statistical Society Series B: Statistical Methodology},
	volume = {82},
	number = {2},
	pages = {421--444},
	year = {2020},
}

@article{bhattacharyaBayesianFractionalPosteriors2016,
	title = {{Bayesian} fractional posteriors},
	author = {Bhattacharya, Anirban and Pati, Debdeep and Yang, Yun},
	journal = {The Annals of Statistics},
  volume  = {47},
  number  = {1},
  pages   = {39--66},
  year    = {2019},
}

@article{grunwaldInconsistencyBayesianInference2017,
	title = {Inconsistency of {Bayesian} inference for misspecified linear models, and a proposal for repairing it},
	author = {Grünwald, Peter and Ommen, Thijs Van},
	journal = {Bayesian Analysis},
	volume = {12},
	number = {4},
	pages = {1069--1103},
	year = {2017},
}

@article{liuBayesianInferenceMixedeffects2019,
	title = {{Bayesian} inference of mixed-effects ordinary differential equations models using heavy-tailed distributions},
	author = {Liu, Baisen and Wang, Liangliang and Nie, Yunlong and Cao, Jiguo},
	journal = {Computational Statistics \& Data Analysis},
	volume = {137},
	pages = {233--246},
	year = {2019},
}

@article{tuncerStructuralPracticalIdentifiability2025,
	title = {Structural and practical identifiability of within-host models of virus dynamics—a review},
	author = {Tuncer, Necibe and Martcheva, Maia and Ciupe, Stanca M.},
	journal = {Current Opinion in Systems Biology},
	volume = {42},
	pages = {100552},
	year = {2025},
}

@article{gneitingStrictlyProperScoring2007,
	title = {Strictly proper scoring rules, prediction, and estimation},
	volume = {102},
	number = {477},
	journal = {Journal of the American Statistical Association},
	author = {Gneiting, Tilmann and Raftery, Adrian E},
	year = {2007},
	pages = {359--378},
}

@article{mclatchiePredictivePerformancePower2025,
	title = {Predictive performance of power posteriors},
	author = {McLatchie, Y and Fong, E and Frazier, D T and Knoblauch, J},
	journal = {Biometrika},
	volume = {112},
	number = {3},
	pages = {asaf034},
	year = {2025},
}

@misc{shenPredictioncentricUncertaintyQuantification2025,
	title = {Prediction-centric uncertainty quantification via {MMD}},
	author = {Shen, Zheyang and Knoblauch, Jeremias and Power, Sam and Oates, Chris J.},
	publisher = {arXiv},
    note = {arXiv preprint arXiv:2410.11637},
	year = {2025}
}

@inproceedings{barberGaussianProcessesBayesian2014,
	title = {{Gaussian} processes for {Bayesian} estimation in ordinary differential equations},
	author = {Barber, David and Wang, Yali},
	booktitle = {Proceedings of the 31st {International} {Conference} on {Machine} {Learning}},
	pages = {1485--1493},
	publisher = {Proceedings of Machine Learning Research},
	year = {2014}
}

@article{salgadoNumericalSolutionsOrdinary2024,
	 title = {Enhancing {{Taylor}} Methods for Solving {{IVPs}} through the Spline-Integral Operator},
  author = {Salgado, Gustavo H. O. and Romanelli, Jo{\~a}o P. R.},
  year = {2025},
  journal = {Computational and Applied Mathematics},
  number={5},
  volume = {44},
  pages = {243}
}

@book{brooksHandbookMarkovChain2011,
	title = {Handbook of {Markov} chain {Monte Carlo}},
	editor = {Brooks, Steve and Gelman, Andrew and Jones, Galin and Meng, Xiao-Li},
	publisher = {Chapman and Hall/CRC},
	year = {2011}
}

@inproceedings{calderheadAcceleratingBayesianInference2008,
	title = {Accelerating {Bayesian} inference over nonlinear differential equations with {Gaussian} processes},
	author = {Calderhead, Ben and Girolami, Mark and Lawrence, Neil},
	booktitle = {Advances in {Neural} {Information} {Processing} {Systems}},
	volume = {21},
	publisher = {Curran Associates, Inc.},
	year = {2008}
}

@article{syringCalibratingGeneralPosterior2019,
	title = {Calibrating general posterior credible regions},
	author = {Syring, Nicholas and Martin, Ryan},
	journal = {Biometrika},
	volume = {106},
	number = {2},
	pages = {479--486},
	year = {2019}
}

@article{millerRobustBayesianInference2019,
	title = {Robust {Bayesian} inference via coarsening},
	author = {Miller, Jeffrey W. and Dunson, David B.},
	journal = {Journal of the American Statistical Association},
	volume = {114},
	number = {527},
	pages = {1113--1125},
	year = {2019}
}

@article{kleijnMisspecificationInfinitedimensionalBayesian2006,
	title = {Misspecification in infinite-dimensional {Bayesian} statistics},
	author = {Kleijn, B. J. K. and van der Vaart, A. W.},
        year = {2006},
        volume = {34},
        number = {2},
        pages  = {837--877},
       journal = {The Annals of Statistics}
}

@incollection{nealMCMCUsingHamiltonian2011,
	title = {{MCMC} using {Hamiltonian} dynamics},
	author = {Neal, Radford M.},
	year = {2011},
  booktitle = {Handbook of Markov Chain Monte Carlo},
  publisher = {Chapman and Hall/CRC},
  pages     = {113--162}
}

@misc{frazierCalibratedGeneralizedBayesian2024,
	title = {Calibrated generalized {Bayesian} inference},
	author = {Frazier, David T. and Drovandi, Christopher and Kohn, Robert},
	publisher = {arXiv},
	year = {2024},
    note = {arXiv preprint arXiv:2311.15485}
}

@article{beskosConvergenceAdaptiveSequential2016,
author = {Alexandros Beskos and Ajay Jasra and Nikolas Kantas and Alexandre Thiery},
title = {{On the convergence of adaptive sequential {Monte} {Carlo} methods}},
volume = {26},
journal = {The Annals of Applied Probability},
number = {2},
pages = {1111--1146},
year = {2016},
}

@book{boucheron2013concentration,
  title     = {Concentration Inequalities: A Nonasymptotic Theory of Independence},
  author    = {Boucheron, St{\'e}phane and Lugosi, G{\'a}bor and Massart, Pascal},
  year      = {2013},
  publisher = {Oxford University Press},
  address   = {Oxford}
}

@article{brynjarsdottir2014learning,
  title   = {Learning about Physical Parameters: The Importance of Model Discrepancy},
  author  = {Brynjarsd{\'o}ttir, Jenn{\'y} and O'Hagan, Anthony},
  journal = {Inverse Problems},
  volume  = {30},
  number  = {11},
  pages   = {114007},
  year    = {2014}
}

@article{gneitingCalibratedProbabilisticForecasting2005,
  title = {Calibrated Probabilistic Forecasting Using Ensemble Model Output Statistics and Minimum {{CRPS}} Estimation},
  author = {Gneiting, Tilmann and Raftery, Adrian E. and Westveld, Anton H. and Goldman, Tom},
  year = {2005},
  month = may,
  journal = {Monthly Weather Review},
  volume = {133},
  number = {5},
  pages = {1098--1118},
  publisher = {American Meteorological Society}
 
 
}

@article{kennedy2001bayesian,
  title   = {Bayesian Calibration of Computer Models},
  author  = {Kennedy, Marc C. and O'Hagan, Anthony},
  journal = {Journal of the Royal Statistical Society: Series B (Statistical Methodology)},
  volume  = {63},
  number  = {3},
  pages   = {425--464},
  year    = {2001}
}

@article{szekelyEnergyStatisticsClass2013,
  title = {Energy Statistics: {{A}} Class of Statistics Based on Distances},
  author = {Sz{\'e}kely, G{\'a}bor J. and Rizzo, Maria L.},
  year = {2013},
  journal = {Journal of Statistical Planning and Inference},
  volume = {143},
  number = {8},
  pages = {1249-1272},
}

@article{yoshino_synthetic_1999,
    title = {Synthetic analysis of periodically stimulated excitable and oscillatory membrane models},
    volume = {59},
    number = {1},
    journal = {Physical Review E},
    author = {Yoshino, K. and Nomura, T. and Pakdaman, K. and Sato, S.},
    year = {1999},
    pages = {956--969},
}

@article{bosco_influence_2024,
    title = {Influence of sinusoidal forcing on the master {FitzHugh}–nagumo neuron model and global dynamics of a unidirectionally coupled two-neuron system},
    volume = {34},
    number = {9},
    journal = {Chaos: An Interdisciplinary Journal of Nonlinear Science},
    author = {Bosco, Nívea D. and Rech, Paulo C. and Beims, Marcus W. and Manchein, Cesar},
    year = {2024},
    pages = {093124},
}

@article{nagumo_active_1962,
  title = {An active pulse transmission line simulating nerve axon},
  volume = {50},
  number = {10},
  journal = {Proceedings of the IRE},
  author = {Nagumo, J. and Arimoto, S. and Yoshizawa, S.},
  year = {1962},
  pages = {2061--2070},
}

@article{watanabeEquationsStatesStatistical2010,
	title = {Equations of states in statistical learning for an unrealizable and regular case},
	author = {Watanabe, Sumio},
	journal = {IEICE Transactions on Fundamentals of Electronics, Communications and Computer Sciences},
	volume = {E93-A},
	number = {3},
	pages = {617--626},
	year = {2010}
}

@article{zhangColdPosteriorEffect2024,
	title = {The cold posterior effect indicates underfitting, and cold posteriors represent a fully {Bayesian} method to mitigate it},
	author = {Zhang, Y. and Wu, Y. S. and Ortega, L. A. and Masegosa, A. R.},
	journal = {Transactions on Machine Learning Research},
	year = {2024}
}

@incollection{kassValidityPosteriorExpansions1990,
	title = {The validity of posterior expansions based on {Laplace}'s method},
	author = {Kass, Robert E. and Tierney, Luke and Kadane, Joseph B.},
	booktitle = {Bayesian and Likelihood Methods in Statistics and Econometrics: Essays in Honor of {George A. Barnard}},
	editor = {Geisser, S. and Hodges, J. S. and Press, S. J. and Zellner, A.},
	publisher = {North-Holland},
	address = {Amsterdam},
	pages = {473--488},
	year = {1990}
}

@article{frielImprovingPowerPosterior2014,
	title = {Improving power posterior estimation of statistical evidence},
	author = {Friel, Nial and Hurn, Merrilee and Wyse, Jason},
	journal = {Statistics and Computing},
	volume = {24},
	number = {5},
	pages = {709--723},
	year = {2014}
}

@book{teschlOrdinaryDifferentialEquations2012,
	title = {Ordinary Differential Equations and Dynamical Systems},
	author = {Teschl, Gerald},
	series = {Graduate Studies in Mathematics},
	volume = {140},
	publisher = {American Mathematical Society},
	address = {Providence, RI},
	year = {2012}
}

@article{frederiksenBayesianEnsembleApproach2004,
	title = {Bayesian ensemble approach to error estimation of interatomic potentials},
	author = {Frederiksen, S. L. and Jacobsen, K. W. and Brown, K. S. and Sethna, J. P.},
	journal = {Physical Review Letters},
	volume = {93},
	number = {16},
	pages = {165501},
	year = {2004}
}

@article{pernotParameterUncertaintyInflation2017,
	title = {The parameter uncertainty inflation fallacy},
	author = {Pernot, Pascal},
	journal = {The Journal of Chemical Physics},
	volume = {147},
	number = {10},
	pages = {104102},
	year = {2017}
}

@article{chakrabortyNewFrameworkDistance2021,
	title = {A new framework for distance and kernel-based metrics in high dimensions},
	author = {Chakraborty, Shubhadeep and Zhang, Xianyang},
	journal = {Electronic Journal of Statistics},
	volume = {15},
	pages = {5455--5522},
	year = {2021}
}

@misc{rayStatisticalGuaranteesDatadriven2026,
	title = {Statistical guarantees for data-driven posterior tempering},
	author = {Ray, R. and Avella Medina, M. and Rush, C.},
	publisher = {arXiv},
	year = {2026},
	note = {arXiv preprint arXiv:2601.09122}
}

@misc{leWhenCanPosterior2026,
	title = {When can a posterior predictive check identify the learning rate? {Exact} degeneracy in {Gaussian} models and implications for generalised {Bayesian} inference},
	author = {Le, N. A.},
	publisher = {arXiv},
	year = {2026},
	note = {arXiv preprint arXiv:2606.07169}
}

@misc{kellySimulationbasedBayesianInference2025,
	title = {Simulation-based {Bayesian} inference under model misspecification},
	author = {Kelly, R. P. and Warne, D. J. and Frazier, D. T. and Nott, D. J. and Gutmann, M. U. and Drovandi, C.},
	publisher = {arXiv},
	year = {2025},
	note = {arXiv preprint arXiv:2503.12315}
}

@article{smith_agent-based_2018,
  title = {Agent-based models of malaria transmission: {A} systematic review},
  volume = {17},
  number = {1},
  journal = {Malaria Journal},
  author = {Smith, Neal R. and Trauer, James M. and Gambhir, Manoj and Richards, Jack S. and Maude, Richard J. and Keith, Jonathan M. and Flegg, Jennifer A.},
  year = {2018},
  pmcid = {PMC6098619},
  pmid = {30119664},
  pages = {299},
}

@article{volterra_fluctuations_1926,
  title = {Fluctuations in the {Abundance} of a {Species} considered {Mathematically1}},
  volume = {118},
  copyright = {https://www.springernature.com/gp/researchers/text-and-data-mining},
  issn = {0028-0836, 1476-4687},
  url = {https://www.nature.com/articles/118558a0},
  doi = {10.1038/118558a0},
  language = {en},
  number = {2972},
  urldate = {2026-11-13},
  journal = {Nature},
  author = {Volterra, Vito},
  month = oct,
  year = {1926},
  pages = {558--560},
}

@article{tierney_accurate_1986,
  title = {Accurate approximations for posterior moments and marginal densities},
  volume = {81},
  issn = {0162-1459},
  url = {https://www.jstor.org/stable/2287970},
  doi = {10.2307/2287970},
  number = {393},
  urldate = {2026-12-07},
  journal = {Journal of the American Statistical Association},
  author = {Tierney, Luke and Kadane, Joseph B.},
  year = {1986},
  pages = {82--86},
}
\clearpage
\maincontentson
\pdfbookmark[1]{Supplementary Material}{bm:SupplementaryMaterial}
\section*{Supplementary Material for ``Robust Bayesian Inference for ODE Models using Energy Score Informed Power Posteriors''}
\begin{center}
Jiamin Xu, TrungTin Nguyen, David T. Frazier, Jennifer A. Flegg, and Christopher Drovandi
\end{center}
\begin{sloppypar}
Appendices A to H, Supplementary Table S1, and Supplementary Figures S1 to S5, referenced in Sections~2, 3 and~4, are included in the supplementary material accompanying this paper. The code, Julia scripts that reproduce the Lotka--Volterra, FitzHugh--Nagumo and malaria analyses, is available at \url{https://github.com/jiaminxu1208-ux/Robust-Bayesian-Inference-ODE}.
\end{sloppypar}
\appendix
\setcounter{figure}{0}
\setcounter{table}{0}
\setcounter{equation}{0}
\renewcommand{\figurename}{Supplementary Figure}
\renewcommand{\tablename}{Supplementary Table}
\renewcommand{\thefigure}{S\arabic{figure}}
\renewcommand{\thetable}{S\arabic{table}}
\makeatletter
\@for\cnt:=theorem,corollary,lemma,proposition,remark,equation\do{%
  \setcounter{\cnt}{0}\@addtoreset{\cnt}{section}}
\renewcommand{\thetheorem}{\thesection.\arabic{theorem}}
\renewcommand{\thecorollary}{\thesection.\arabic{corollary}}
\renewcommand{\thelemma}{\thesection.\arabic{lemma}}
\renewcommand{\theproposition}{\thesection.\arabic{proposition}}
\renewcommand{\theremark}{\thesection.\arabic{remark}}
\renewcommand{\theequation}{\thesection.\arabic{equation}}
\renewcommand{\theHfigure}{web.\arabic{figure}}
\renewcommand{\theHtable}{web.\arabic{table}}
\renewcommand{\theHequation}{web.\thesection.\arabic{equation}}
\providecommand{\theHtheorem}{}
\renewcommand{\theHtheorem}{web.\thesection.\arabic{theorem}}
\newcommand{\webappendix}[1]{\refstepcounter{section}\section*{Appendix \thesection: #1}%
  \addcontentsline{toc}{section}{Appendix \thesection: #1}}
\makeatother
{\renewcommand{\baselinestretch}{1}\normalsize\tableofcontents}

Section, equation, figure and table numbers referring to the main paper retain their original numbering; supplementary figures and tables use the prefix S. Algorithm~1 and Theorem~1 refer to the main paper. Supplementary Figures~S1 to~S5 complement Section~4. The temperature path, or simply the path, is the family $\{Q_\tau:\tau\in(0,1]\}$ of tempered posterior predictive distributions.

\webappendix{Details of the sampler}\label{app:sampler}
Resampling resets the particle weights to be equal but duplicates some particle values, and the mutation step of Algorithm~1 restores their diversity. Because a Metropolis--Hastings proposal may be rejected, the mutation step applies several Metropolis--Hastings iterations to each particle. Their number $k$ is chosen adaptively. With $\alpha_1$ the average acceptance probability of one iteration across particles, $k$ is chosen so that the probability of at least one accepted move,
\[
\alpha_k = 1 - (1 - \alpha_1)^k,
\]
exceeds a threshold $p \in (0,1)$ \citep{drovandiEstimationParametersMacroparasite2011}.

\webappendix{Monte Carlo error of the energy score estimators}\label{app:mc-es}

\noindent
In practice $\operatorname{ES}(Q_\tau,\vy)$ is estimated from a finite set of posterior predictive draws. The results of this appendix assume $M$ independent draws from $Q_\tau$. Algorithm~1 instead scores draws from the equal-weight particle approximation of $Q_\tau$, whose error is the subject of Theorem~\ref{thm:alg-guarantee}.
\begin{proposition}[Monte Carlo energy-score estimators]\label{prop:mc-es-consistency-main}
Let $\rvz_1,\rvz_2,\ldots$ be independent draws from $Q_\tau$ with $\mathbb E\|\rvz_1\|<\infty$ and, for $M\ge2$, define the unbiased $U$-statistic estimator and the plug-in $V$-statistic estimator
\[
\widehat{\operatorname{ES}}^{\,U}_M
=\frac1M\sum_{i=1}^M\|\rvz_i-\vy\|-\frac{1}{2M(M-1)}\sum_{i\ne j}\|\rvz_i-\rvz_j\|,
\quad
\widehat{\operatorname{ES}}^{\,V}_M
=\frac1M\sum_{i=1}^M\|\rvz_i-\vy\|-\frac{1}{2M^2}\sum_{i,j}\|\rvz_i-\rvz_j\|,
\]
where the last sum runs over all $M^2$ ordered pairs, diagonal included.  Then $\widehat{\operatorname{ES}}^{\,U}_M$ is unbiased for $\operatorname{ES}(Q_\tau,\vy)$,
\[
\mathbb E\widehat{\operatorname{ES}}^{\,V}_M=\operatorname{ES}(Q_\tau,\vy)+\tfrac{1}{2M}\mathbb E\|\rvz-\rvz'\|
\]
with $\rvz,\rvz'\sim Q_\tau$ independent, and both estimators converge almost surely to $\operatorname{ES}(Q_\tau,\vy)$ as $M\to\infty$.
\end{proposition}
\noindent The estimator used in our implementation is the plug-in estimator $\widehat{\operatorname{ES}}^{\,V}_M$.  Unbiasedness of the $U$-statistic estimator follows from linearity of expectation over the identically distributed off-diagonal pairs.  \forestgreen{Because $\|\rvz_i-\rvz_i\|=0$, the diagonal adds nothing to the double sum, so the pairwise average of the plug-in estimator equals $(M-1)/M$ times that of the $U$-statistic estimator; this gives the stated mean, hence a bias of order $M^{-1}$, and shows that the two estimators have the same almost-sure limit.  For that limit, the linear term converges by the strong law of large numbers.  For the pairwise term, let $\widehat Q_M$ denote the empirical measure of $\rvz_1,\dots,\rvz_M$.  Almost surely, $\widehat Q_M$ converges weakly to $Q_\tau$ and, by the strong law, $\int\|\vz\|\,\widehat Q_M(d\vz)\to\mathbb E\|\rvz_1\|$; weak convergence together with convergence of the first moments makes $\|\vz\|$ uniformly integrable along $\widehat Q_M$.  The product $\widehat Q_M\otimes\widehat Q_M$ then converges weakly to $Q_\tau\otimes Q_\tau$, and $\|\vz-\vz'\|\le\|\vz\|+\|\vz'\|$ is uniformly integrable along it, so $M^{-2}\sum_{i,j}\|\rvz_i-\rvz_j\|\to\mathbb E\|\rvz-\rvz'\|$ almost surely.}  Under a tail condition on the predictive, such as bounded support or Gaussian concentration, standard concentration inequalities \citep{boucheron2013concentration} also bound the Monte Carlo error by a term of order $M^{-1/2}$ with high probability.

\webappendix{Guarantees for Algorithm~1}\label{sec:alg-guarantee}
This appendix states and proves what Algorithm~1 guarantees as the number $J$ of particles grows, on a fixed ladder (Theorem~\ref{thm:alg-guarantee}) and on the limiting ladder of the adaptive schedule (Proposition~\ref{prop:adaptive-ladder}). Both results follow from standard arguments. They concern the computed in-sample objective at a fixed sample size, and Appendix~\ref{sec:insample-theory} describes the exact in-sample objective as $N$ grows. Here $\vtheta$ denotes all unknown quantities in a mechanistic model, including nuisance parameters such as the observation-error variance, $\pi_\tau(d\vtheta)\propto\exp\{\tau\ell(\vtheta)\}\pi(d\vtheta)$ with $\ell(\vtheta)=\log p(\vy\mid\vtheta)$ is the power posterior, and $Q_\tau(d\vz)=\int P_{\vtheta}(d\vz)\,\pi_\tau(d\vtheta)$ is its posterior predictive distribution, where $P_{\vtheta}$ is the law of a new observation at $\vtheta$, obtained by solving the ODE and applying the observation model.

\begin{theorem}[Consistency of the selected output]\label{thm:alg-guarantee}
\forestgreen{Fix the data $\vy$ and the ladder $\mathcal T\subset(0,1]$, a finite set of temperatures that contains
$\tau=1$, and run the SMC sampler along $\mathcal T$ with $J$ particles.  For $\tau\in\mathcal T$ write
$\widehat{\operatorname{ES}}_{J,M}(Q_\tau,\vy)$ for the stored ES, that is, the plug-in estimator
$\widehat{\operatorname{ES}}^{\,V}_M$ of Proposition~\ref{prop:mc-es-consistency-main}, which replaces the two expectations in $\operatorname{ES}(Q_\tau,\vy)$ by averages over the
$M$ predictive draws used to score $\tau$, the pairwise average running over all $M^2$ ordered pairs; write $\widehat Q^J_\tau$ for the empirical measure of the
$J$ predictive draws that score $\tau$, one per particle; and let
$\widehat\tau^\ast\in\arg\min_{\tau\in\mathcal T}\widehat{\operatorname{ES}}_{J,M}(Q_\tau,\vy)$ be the
returned temperature.}  Assume the strong law of large numbers for SMC samplers holds along
$\mathcal T$ for bounded measurable test functions of the particles, that the posterior predictive has a finite $(2+\epsilon)$ moment
$\mathbb E_{\rvz\sim Q_\tau}\|\rvz\|^{2+\epsilon}<\infty$ for some $\epsilon>0$ and every
$\tau\in\mathcal T$ \forestgreen{(with the strong law applying also to the unbounded test
function $\rvz\mapsto\|\rvz\|^{2+\epsilon}$ of the predictive draws)}, and that, given the particles, the predictive draws used to score each
temperature are conditionally independent, the draw made at a particle $\vtheta$ having law $P_{\vtheta}$ (the equal-weight draws produced after the
resampling step).  Then, almost surely as $J\to\infty$ with $M=J$:
\begin{enumerate}
\item[(i)] \emph{(Uniform consistency over the ladder.)}
$\displaystyle\max_{\tau\in\mathcal T}\bigl|\widehat{\operatorname{ES}}_{J,M}(Q_\tau,\vy)-\operatorname{ES}(Q_\tau,\vy)\bigr|\to0$.
\item[(ii)] \emph{(Selection consistency.)} If
$\tau^\ast\in\arg\min_{\tau\in\mathcal T}\operatorname{ES}(Q_\tau,\vy)$ is unique, then
$\widehat\tau^\ast=\tau^\ast$ for all sufficiently large $J$, and the output predictive converges
weakly, $\widehat Q^J_{\widehat\tau^\ast}\Rightarrow Q_{\tau^\ast}$.
\end{enumerate}
\end{theorem}

Theorem~\ref{thm:alg-guarantee} fixes the data and the ladder and takes $M=J$, one predictive draw per particle, as deployed. Its almost-sure statements concern the randomness of the sampler and of the predictive draws only, and the sample size $N$ stays fixed. For bounded test functions and kernels that do not adapt to the particles, a strong law holds under conditions such as a likelihood bounded on the parameter support and MCMC kernels invariant to each $\pi_{\tau_t}$ (see \citet{delmoralSequentialMonteCarlo2006} and the references there). The mutation kernels of Algorithm~1 adapt to the particles, and $\rvz\mapsto\|\rvz\|^{2+\epsilon}$ is unbounded, so the strong law is assumed here, not derived.
\begin{proof}[Proof of Theorem~\ref{thm:alg-guarantee}]
(i) Fix $\tau\in\mathcal T$. For a bounded continuous function $g$ on the observation space, let $\varphi(\vtheta)=\mathbb E\{g(\rvz)\mid\vtheta\}$ be the mean of $g$ under the predictive distribution at $\vtheta$, so that $\mathbb E_{\pi_\tau}\varphi=\mathbb E_{Q_\tau}g$. By the assumed strong law, the average of $\varphi$ over the $J$ equal-weight particles converges almost surely to $\mathbb E_{\pi_\tau}\varphi$. Given the particles, the predictive draws are conditionally independent, so by Hoeffding's inequality, whose tail bound is summable in $J$, the average of $g$ over the draws differs from that of $\varphi$ over the particles by a term that vanishes almost surely. Applied to a countable convergence-determining class of functions $g$, this shows that, almost surely, $\widehat Q^J_\tau$ converges weakly to $Q_\tau$, and hence $\widehat Q^J_\tau\otimes\widehat Q^J_\tau$ converges weakly to $Q_\tau\otimes Q_\tau$. The strong law for $\rvz\mapsto\|\rvz\|^{2+\epsilon}$ makes the empirical $(2+\epsilon)$-moments converge almost surely to the finite limit $\mathbb E_{Q_\tau}\|\rvz\|^{2+\epsilon}$, so $\|\rvz\|$ is uniformly integrable along $\widehat Q^J_\tau$ by de la Vall\'ee-Poussin and, since $\|\rvz-\rvz'\|\le\|\rvz\|+\|\rvz'\|$, so is $\|\rvz-\rvz'\|$ along the products. Both integrands of the ES are continuous, so both expectations converge, and $\operatorname{ES}(\widehat Q^J_\tau,\vy)\to\operatorname{ES}(Q_\tau,\vy)$ almost surely. With $M=J$, the scoring draws at $\tau$ are the atoms of $\widehat Q^J_\tau$, and the plug-in estimator computed from them is the ES of their empirical measure, so $\widehat{\operatorname{ES}}_{J,M}(Q_\tau,\vy)=\operatorname{ES}(\widehat Q^J_\tau,\vy)$ for every $J$, and the stored ES at $\tau$ converges almost surely to $\operatorname{ES}(Q_\tau,\vy)$. As $\mathcal T$ is finite, this convergence is uniform over $\mathcal T$.

(ii) Because $\mathcal T$ is finite and $\tau^\ast$ is the unique minimizer, there is $\Delta>0$ with $\operatorname{ES}(Q_\tau,\vy)\ge\operatorname{ES}(Q_{\tau^\ast},\vy)+\Delta$ for every other $\tau\in\mathcal T$.  By~(i), almost surely, for all large $J$ the stored and exact curves differ by less than $\Delta/2$ at every $\tau\in\mathcal T$, so $\tau^\ast$ is the only minimizer of the stored curve and $\widehat\tau^\ast=\tau^\ast$.  For those $J$ the output predictive $\widehat Q^J_{\widehat\tau^\ast}$ is $\widehat Q^J_{\tau^\ast}$, which converges weakly to $Q_{\tau^\ast}$ almost surely by the proof of~(i).
\end{proof}

The next proposition transfers Theorem~\ref{thm:alg-guarantee} to the adaptive ESS ladder.
\begin{proposition}[The adaptive ladder converges, so the guarantee transfers]\label{prop:adaptive-ladder}
Consider the ESS-based schedule of Algorithm~1 (next temperature chosen so that the
effective sample size equals the fixed fraction $E=J/2$, by bisection, which is treated as exact).  \forestgreen{Adopt the
hypotheses of Theorem~\ref{thm:alg-guarantee}, whose parts the conclusion transfers, with the strong law of large numbers in its adaptive-SMC form: at every step $t$ at which the current temperature $\tau_t^J$ converges almost surely to a limit $\tau_t^\infty$, the equal-weight particle average of every bounded measurable function converges almost surely to its expectation under $\pi_{\tau_t^\infty}$, and the average of $\|\rvz\|^{2+\epsilon}$ over the predictive draws converges almost surely to its expectation under $Q_{\tau_t^\infty}$.  \citet{beskosConvergenceAdaptiveSequential2016} prove the corresponding convergence in probability for bounded functions; the almost-sure form is assumed.  Adopt also the finite $(2+\epsilon)$ predictive moment at every temperature of the limiting schedule of \textup{(A1)}, and conditional independence of the scoring draws given the particles, with the laws of Theorem~\ref{thm:alg-guarantee}.  At a step that starts from temperature $s$, write $\{\mathbb E_{\pi_s}p(\vy\mid\vtheta)^{\tau-s}\}^2/\mathbb E_{\pi_s}p(\vy\mid\vtheta)^{2(\tau-s)}$ for the population ESS of a candidate $\tau>s$, the counterpart of $\mathrm{ESS}(\tau)/J$ for particles distributed according to $\pi_s$, and read the threshold $E$ as the fraction $E/J$ of the particle count.}  Assume \forestgreen{in addition}:
\begin{enumerate}
\item[\textup{(A1)}] \forestgreen{\emph{(regularity of the schedule)} the population ESS map has a unique
bisection solution at each step; the resulting deterministic limiting schedule
$\tau_0^\infty,\dots,\tau_{T^\infty}^\infty$ reaches $\tau=1$ in finitely many steps $T^\infty$; the
population effective sample size evaluated at the candidate $\tau=1$ at every step $t<T^\infty$ of the
limiting schedule is bounded away from the threshold $E$; and the regularity
conditions of \citet{beskosConvergenceAdaptiveSequential2016} hold along the schedule;}
\item[\textup{(A2)}] \emph{(continuity)} \forestgreen{$\tau\mapsto\operatorname{ES}(Q_\tau,\vy)$ is
continuous on $(0,1]$.}
\end{enumerate}
\forestgreen{Then, for the fixed data $\vy$ and as $J\to\infty$ with $M=J$, the random adaptive ladder $\mathcal T_J=\{\tau_1^J,\dots,\tau_{T_J}^J\}\subset(0,1]$ converges almost surely
to the deterministic ladder $\mathcal T^\infty=\{\tau_1^\infty,\dots,\tau_{T^\infty}^\infty\}$: almost surely, $T_J=T^\infty$ for all large $J$ and $\tau_t^J\to\tau_t^\infty$ for every $t$.  Almost surely, the following analogues of
parts \textup{(i) and (ii)} of Theorem~\ref{thm:alg-guarantee} also hold on $\mathcal T^\infty$, with rungs matched by their index $t$: the stored energy-score curve converges uniformly to $\operatorname{ES}(Q_\cdot,\vy)$ on $\mathcal T^\infty$, that is, $\max_{t\le T^\infty}|\widehat{\operatorname{ES}}_{J,M}(Q_{\tau_t^J},\vy)-\operatorname{ES}(Q_{\tau_t^\infty},\vy)|\to0$, and also $\max_{t\le T^\infty}|\widehat{\operatorname{ES}}_{J,M}(Q_{\tau_t^J},\vy)-\operatorname{ES}(Q_{\tau_t^J},\vy)|\to0$; and, if the in-sample minimizer over $\mathcal T^\infty$ is unique, the selected temperature converges to it.}
\end{proposition}
\noindent The margin in \textup{(A1)} concerns each choice between jumping to one and bisecting. At a non-terminal limiting temperature the population ESS equals the threshold by construction, so no margin can hold there. The consistency of the empirical schedule is derived from these conditions in the proof, not assumed. Continuity \textup{(A2)} is used only to compare the stored and exact scores at the realized rung. It follows from weak continuity of $\tau\mapsto Q_\tau$ together with uniform integrability of $\|\rvz\|$ along the path, for instance under a locally uniform $(1+\epsilon)$-moment bound. Weak continuity alone does not suffice: for a unit vector $\bm u$, $Q_n=(1-1/n)\delta_{\bm 0}+(1/n)\delta_{n^2\bm u}$ converges weakly to $\delta_{\bm 0}$ as $n\to\infty$, while $\operatorname{ES}(Q_n,\bm 0)=1$ for every $n$ and $\operatorname{ES}(\delta_{\bm 0},\bm 0)=0$.
\begin{proof}[Proof of Proposition~\ref{prop:adaptive-ladder}]
We argue by induction over the steps, starting from $\tau_0^J=\tau_0^\infty=0$.  Suppose that $\tau_t^J\to\tau_t^\infty$ almost surely.  The conditions of \citet{beskosConvergenceAdaptiveSequential2016} in \textup{(A1)} bound the log-likelihood, so the functions $\vtheta\mapsto p(\vy\mid\vtheta)^{a}$ are bounded for $a$ in a compact set, and the adopted strong law makes their particle averages at step $t$ converge almost surely for each rational $a$.  These averages are convex in $a$, so the convergence is uniform on compact sets of $a$.  Hence, as $\tau_t^J\to\tau_t^\infty$, the empirical ESS map of the step converges almost surely, uniformly in the candidate temperature, to its population counterpart from $\tau_t^\infty$, which those conditions make continuous.  Both maps are non-increasing in the candidate temperature \citep[Lemma~3.1]{beskosConvergenceAdaptiveSequential2016}, so the uniqueness of the bisection root gives $\tau_{t+1}^J\to\tau_{t+1}^\infty$ almost surely, and the margin in \textup{(A1)} makes the empirical jump-to-one decision agree with the population one for all large $J$.  Hence, almost surely, $T_J=T^\infty$ for all large $J$ and $\mathcal T_J\to\mathcal T^\infty$, the first conclusion.

On the event $T_J=T^\infty$, the proof of Theorem~\ref{thm:alg-guarantee}(i), run at each rung with the adopted strong law and the conditional independence of the scoring draws and with $Q_{\tau_t^\infty}$ as the limit, gives $\widehat{\operatorname{ES}}_{J,M}(Q_{\tau_t^J},\vy)\to\operatorname{ES}(Q_{\tau_t^\infty},\vy)$ for each $t$.  Since $\tau_t^J\to\tau_t^\infty$, \textup{(A2)} gives $\operatorname{ES}(Q_{\tau_t^J},\vy)\to\operatorname{ES}(Q_{\tau_t^\infty},\vy)$, so the stored value is also close to the exact ES at the realized rung.  As $T^\infty$ is finite, both limits are uniform over the rungs, and the gap argument in the proof of Theorem~\ref{thm:alg-guarantee}(ii), applied to the rung index $t$, shows that the selected index eventually equals the index $t^\ast$ of the unique minimizer $\tau_{t^\ast}^\infty$, so the selected temperature is eventually $\tau_{t^\ast}^J$, which converges to $\tau_{t^\ast}^\infty$.  The weak limit of the output predictive in part~\textup{(ii)} of Theorem~\ref{thm:alg-guarantee} is not claimed on the adaptive ladder.
\end{proof}

\noindent The returned temperature minimizes the computed objective over a ladder that always contains $\tau=1$, so $\widehat{\operatorname{ES}}_{J,M}(Q_{\widehat\tau^\ast},\vy)\le\widehat{\operatorname{ES}}_{J,M}(Q_1,\vy)$ for every $J$ and $M$. The inequality holds by construction, not as a limit, and says nothing about predictive risk.

\webappendix{Proof of Theorem~1: latent variability and the noise floor}\label{app:latent-criterion}

This appendix proves Theorem~1. Proposition~\ref{prop:latent-criterion} and Corollary~\ref{cor:noise-floor}, which the results of Appendix~\ref{app:ode-general} also use, lead to Corollary~\ref{cor:fixed-N-path}. Its parts (i) and (iii) in dimension one are Theorem~1, and part (iv) is the converse stated after it. The only external fact used is the characteristic-function form of the energy distance (Lemma~\ref{lem:ed-fourier}).

\subsection{Setting, notation and the energy distance}\label{app:latent-setting}
\forestgreen{Fix a dimension $D\ge1$.  The observation is $\rvy=\rvx+\bm e$, where the latent vector $\rvx$ has an arbitrary law on $\mathbb R^D$ with $\mathbb E\|\rvx\|<\infty$ and characteristic function $\varphi_{\rvx}(\bm\xi)=\mathbb E\exp(i\bm\xi^\top\rvx)$, and $\bm e\sim N_D(\bm 0,\sigma^2\mI_D)$ with $\sigma^2>0$ is independent of $\rvx$; $P_0$ is the law of $\rvy$.  Fix $\vm\in\mathbb R^D$ and symmetric positive semidefinite matrices $\bm\Delta_1$ (the parameter-uncertainty contribution) and $\bm\Delta'\neq\bm 0$ (the widening direction), write $\|\bm A\|_{\mathrm{op}}$ for the spectral norm, and set $\varepsilon_0=\sigma^2/(2\|\bm\Delta'\|_{\mathrm{op}})$.  For $|\varepsilon|<\varepsilon_0$ let
\[
\bm\Sigma_\varepsilon=\sigma^2\mI_D+\bm\Delta_1+\varepsilon\bm\Delta',\qquad
Q_\varepsilon=N_D(\vm,\bm\Sigma_\varepsilon),\qquad
R(\varepsilon)=\mathbb E_{\rvy\sim P_0}\operatorname{ES}(Q_\varepsilon,\rvy),
\]
and note that $\bm\Sigma_\varepsilon\succeq\sigma^2\mI_D-|\varepsilon|\,\|\bm\Delta'\|_{\mathrm{op}}\mI_D\succeq(\sigma^2/2)\mI_D$, so $Q_\varepsilon$ is a nondegenerate Gaussian.  Let $C_D=\pi^{(D+1)/2}/\Gamma\{(D+1)/2\}$, let $c_D=\Gamma\{(D+1)/2\}/\Gamma(D/2)$, and define the bracket
\[
B(\bm\xi)=\exp\bigl(-\tfrac12\bm\xi^\top\bm\Delta_1\bm\xi\bigr)-\operatorname{Re}\bigl\{\exp(-i\bm\xi^\top\vm)\,\varphi_{\rvx}(\bm\xi)\bigr\},\qquad\bm\xi\in\mathbb R^D .
\]
Here $\varepsilon$ is a widening parameter, not a temperature. Proposition~\ref{prop:latent-criterion} and Corollary~\ref{cor:noise-floor} concern a fixed predictive, and the temperature and the training sample size $N$ enter only in Corollary~\ref{cor:fixed-N-path} and in Appendix~\ref{app:ode-general}.}

For Borel probability measures $Q$ and $P$ on $\mathbb R^D$ with finite first moments, the energy distance \citep[Definition~1]{szekelyEnergyStatisticsClass2013} is
\[
\mathcal E(Q,P)=2\,\mathbb E\|\rvz-\rvy\|-\mathbb E\|\rvz-\rvz'\|-\mathbb E\|\rvy-\rvy'\|,
\]
where $\rvz,\rvz'\sim Q$ and $\rvy,\rvy'\sim P$ are independent. The three expectations are finite by the triangle inequality. The energy distance is nonnegative and vanishes only when $Q=P$ \citep{gneitingStrictlyProperScoring2007,szekelyEnergyStatisticsClass2013}. Both facts also follow from Lemma~\ref{lem:ed-fourier} below, because its integrand is nonnegative and characteristic functions are continuous and determine the law. By Tonelli's theorem, averaging the score over $\rvy\sim P$ gives
\begin{equation}\label{eq:energy-projection}
\mathbb E_{\rvy\sim P}\operatorname{ES}(Q,\rvy)=\mathbb E\|\rvz-\rvy\|-\tfrac12\,\mathbb E\|\rvz-\rvz'\|=\tfrac12\,\mathbb E\|\rvy-\rvy'\|+\tfrac12\,\mathcal E(Q,P).
\end{equation}
With $P=P_0$, write $R^\star=\tfrac12\mathbb E\|\rvy-\rvy'\|$, which does not depend on $Q$.

\subsection{Energy distance in terms of characteristic functions}
\begin{lemma}[Energy distance in terms of characteristic functions]\label{lem:ed-fourier}
Let $Q,P$ be Borel probability measures on $\mathbb R^D$ with finite first moments and characteristic functions $\widehat q,\widehat p$.  Then their energy distance satisfies
\[
\mathcal E(Q,P)=\frac{1}{C_D}\int_{\mathbb R^D}\frac{|\widehat q(\bm\xi)-\widehat p(\bm\xi)|^2}{\|\bm\xi\|^{D+1}}\,d\bm\xi .
\]
\end{lemma}
\begin{proof}
This is the characteristic-function form of the energy distance \citep{szekelyEnergyStatisticsClass2013}, with their constant $C_D=\pi^{(D+1)/2}/\Gamma\{(D+1)/2\}$.  We take it as a known result.
\end{proof}

\subsection{Widening under unexplained latent variability}
\begin{proposition}[Unexplained latent variability makes a Gaussian predictive improvable by widening]\label{prop:latent-criterion}
In the setting above, $R$ is finite and continuously differentiable on $(-\varepsilon_0,\varepsilon_0)$, and
\begin{equation}\label{eq:latent-derivative}
R'(0)=-\frac{1}{2C_D}\int_{\mathbb R^D}\bigl(\bm\xi^\top\bm\Delta'\bm\xi\bigr)\,
\exp\bigl(-\sigma^2\|\bm\xi\|^2-\tfrac12\bm\xi^\top\bm\Delta_1\bm\xi\bigr)\,B(\bm\xi)\,
\|\bm\xi\|^{-(D+1)}\,d\bm\xi .
\end{equation}
Consequently:
\begin{enumerate}
\item[(a)] if $B(\bm\xi)\ge0$ for almost every $\bm\xi$ and $B>0$ on a set of positive Lebesgue measure, then $R'(0)<0$, and there is $\varepsilon_1\in(0,\varepsilon_0)$ with $R(\varepsilon)<R(0)$ for every $\varepsilon\in(0,\varepsilon_1)$: a small widening along $\bm\Delta'$ strictly lowers the population ES;
\item[(b)] if $\bm\Delta_1=\bm 0$, then $R'(0)\le0$, with equality if and only if $\rvx=\vm$ almost surely;
\item[(c)] if $\rvx\sim N_D(\vm+\bm b,\bm S)$ for some $\bm b\in\mathbb R^D$ and positive semidefinite $\bm S$, then $B(\bm\xi)\ge0$ for every $\bm\xi$ if and only if $\bm S-\bm\Delta_1$ is positive semidefinite; in that case $R'(0)<0$ unless $\bm S=\bm\Delta_1$ and $\bm b=\bm 0$, in which case $Q_0=P_0$ and $R'(0)=0$.  If $\bm S-\bm\Delta_1$ is not positive semidefinite, $B$ is negative on a nonempty open set and (a) does not apply; \forestgreen{the condition is nevertheless not necessary for $R'(0)<0$ in general: for instance, for fixed $\bm S$, $\bm\Delta_1$ and $\bm\Delta'$ one has $R'(0)<0$ for all sufficiently large $\|\bm b\|$.  It is necessary in the isotropic case with $\bm b=\bm 0$ treated next.}  In the isotropic case $\bm S=s^2\mI_D$, $\bm\Delta_1=\delta\mI_D$, $\bm b=\bm 0$, the sign of $R'(0)$ is the sign of $\delta-s^2$.
\end{enumerate}
\end{proposition}

\begin{proof}[Proof of Proposition~\ref{prop:latent-criterion}]
\emph{Step 1 (energy distance).}  $\mathbb E\|\rvy\|\le\mathbb E\|\rvx\|+\mathbb E\|\bm e\|<\infty$, and every Gaussian has finite first moment, so~\eqref{eq:energy-projection} gives $R(\varepsilon)=R^\star+\tfrac12\mathcal E(Q_\varepsilon,P_0)$, finite, with $R^\star$ not depending on $\varepsilon$.

\emph{Step 2 (transforms).}  The characteristic function of $Q_\varepsilon$ is $\widehat q_\varepsilon(\bm\xi)=\exp(i\bm\xi^\top\vm-\tfrac12\bm\xi^\top\bm\Sigma_\varepsilon\bm\xi)$, and by independence of $\rvx$ and $\bm e$ that of $P_0$ is $\widehat p(\bm\xi)=\varphi_{\rvx}(\bm\xi)\exp(-\tfrac12\sigma^2\|\bm\xi\|^2)$.  By Lemma~\ref{lem:ed-fourier},
\[
R(\varepsilon)-R^\star=\frac{1}{2C_D}\int_{\mathbb R^D}h(\varepsilon,\bm\xi)\,d\bm\xi,\qquad
h(\varepsilon,\bm\xi)=|\widehat q_\varepsilon(\bm\xi)-\widehat p(\bm\xi)|^2\,\|\bm\xi\|^{-(D+1)} .
\]

\emph{Step 3 (differentiation under the integral).}  For $\bm\xi\neq\bm 0$ the map $\varepsilon\mapsto h(\varepsilon,\bm\xi)$ is continuously differentiable, with $\partial_\varepsilon\widehat q_\varepsilon=-\tfrac12(\bm\xi^\top\bm\Delta'\bm\xi)\,\widehat q_\varepsilon$ and hence, from $\partial_\varepsilon|u|^2=2\operatorname{Re}(u\,\overline{\partial_\varepsilon u})$ with $u=\widehat q_\varepsilon-\widehat p$,
\[
\partial_\varepsilon h(\varepsilon,\bm\xi)=-\bigl(\bm\xi^\top\bm\Delta'\bm\xi\bigr)\operatorname{Re}\bigl\{(\widehat q_\varepsilon-\widehat p)\,\overline{\widehat q_\varepsilon}\bigr\}(\bm\xi)\,\|\bm\xi\|^{-(D+1)} .
\]
For $|\varepsilon|<\varepsilon_0$, $\bm\Sigma_\varepsilon\succeq(\sigma^2/2)\mI_D$ gives $|\widehat q_\varepsilon(\bm\xi)|\le\exp(-\sigma^2\|\bm\xi\|^2/4)$, and $|\varphi_{\rvx}|\le1$ gives $|\widehat p(\bm\xi)|\le\exp(-\sigma^2\|\bm\xi\|^2/2)$.  Therefore
\[
\sup_{|\varepsilon|<\varepsilon_0}|\partial_\varepsilon h(\varepsilon,\bm\xi)|\le H(\bm\xi):=2\|\bm\Delta'\|_{\mathrm{op}}\,\|\bm\xi\|^{1-D}\exp(-\sigma^2\|\bm\xi\|^2/2),
\]
and in polar coordinates
\[
\int_{\mathbb R^D}H(\bm\xi)\,d\bm\xi=2\|\bm\Delta'\|_{\mathrm{op}}\,|\mathbb S^{D-1}|\int_0^\infty r^{1-D}r^{D-1}e^{-\sigma^2r^2/2}\,dr=\frac{2\|\bm\Delta'\|_{\mathrm{op}}\,|\mathbb S^{D-1}|\sqrt{\pi/2}}{\sigma}<\infty,
\]
where $|\mathbb S^{D-1}|=2\pi^{D/2}/\Gamma(D/2)$; the singularity at the origin is integrable because the factor $\|\bm\xi\|^2$ in $\bm\xi^\top\bm\Delta'\bm\xi$ offsets two powers of $\|\bm\xi\|^{-(D+1)}$.

The same bound with $h(0,\cdot)$ integrable (Step 2) and the mean value theorem give, by dominated convergence, that $R$ is differentiable on $(-\varepsilon_0,\varepsilon_0)$ with $R'(\varepsilon)=(2C_D)^{-1}\int\partial_\varepsilon h(\varepsilon,\bm\xi)\,d\bm\xi$, and a second application of dominated convergence shows that $R'$ is continuous.  At $\varepsilon=0$, $|\widehat q_0|^2=\exp(-\sigma^2\|\bm\xi\|^2-\bm\xi^\top\bm\Delta_1\bm\xi)$ and $\widehat p\,\overline{\widehat q_0}=\exp(-\sigma^2\|\bm\xi\|^2-\tfrac12\bm\xi^\top\bm\Delta_1\bm\xi)\exp(-i\bm\xi^\top\vm)\varphi_{\rvx}(\bm\xi)$, so
\[
\operatorname{Re}\bigl\{(\widehat q_0-\widehat p)\,\overline{\widehat q_0}\bigr\}
=\exp\bigl(-\sigma^2\|\bm\xi\|^2-\tfrac12\bm\xi^\top\bm\Delta_1\bm\xi\bigr)\,B(\bm\xi),
\]
which is \eqref{eq:latent-derivative}.  The factor $\exp(-\tfrac12\sigma^2\|\bm\xi\|^2)$ common to $\widehat q_0$ and $\widehat p$ is positive, so the observation noise affects the weight but not the sign of the integrand.  That sign is decided by $B$, which compares the characteristic function of $N_D(\bm 0,\bm\Delta_1)$ with the real part of that of $\rvx-\vm$.

\emph{Step 4 (sign).}  Write
\[
W(\bm\xi)=\bigl(\bm\xi^\top\bm\Delta'\bm\xi\bigr)\exp\bigl(-\sigma^2\|\bm\xi\|^2-\tfrac12\bm\xi^\top\bm\Delta_1\bm\xi\bigr)\|\bm\xi\|^{-(D+1)},
\]
so that $R'(0)=-(2C_D)^{-1}\int_{\mathbb R^D}W(\bm\xi)B(\bm\xi)\,d\bm\xi$.  Since $\bm\xi^\top\bm\Delta'\bm\xi=\|\bm\Delta'^{1/2}\bm\xi\|^2$, $W\ge0$, and $W>0$ outside $\ker\bm\Delta'$, a proper linear subspace because $\bm\Delta'\neq\bm 0$, hence a Lebesgue-null set.  The function $B$ is continuous, because characteristic functions are.

(a) $WB\ge0$ almost everywhere and $WB>0$ on $A\setminus\ker\bm\Delta'$, where $A$ is the positive-measure set on which $B>0$; so $\int WB>0$ and $R'(0)<0$.  \forestgreen{By the definition of the derivative, there is $\varepsilon_1\in(0,\varepsilon_0)$ with $R(\varepsilon)<R(0)$ for $\varepsilon\in(0,\varepsilon_1)$.}

(b) With $\bm\Delta_1=\bm 0$, $B(\bm\xi)=1-\operatorname{Re}\{\exp(-i\bm\xi^\top\vm)\varphi_{\rvx}(\bm\xi)\}=1-\operatorname{Re}\varphi_{\rvx-\vm}(\bm\xi)\ge0$ because $|\varphi_{\rvx-\vm}|\le1$; hence $R'(0)\le0$.  If $\rvx=\vm$ almost surely then $B\equiv0$ and $R'(0)=0$.  Conversely, if $R'(0)=0$ then $WB=0$ almost everywhere, so $B=0$ almost everywhere off $\ker\bm\Delta'$, hence everywhere by continuity; then $\operatorname{Re}\varphi_{\rvx-\vm}\equiv1$, which with $|\varphi_{\rvx-\vm}|\le1$ forces $\varphi_{\rvx-\vm}\equiv1$, the characteristic function of the point mass at $\bm 0$, and by uniqueness of characteristic functions $\rvx=\vm$ almost surely.  Equivalently, if $\mathbb P(\rvx\neq\vm)>0$ then $B>0$ on a nonempty open set and (a) gives $R'(0)<0$.

(c) Here $\exp(-i\bm\xi^\top\vm)\varphi_{\rvx}(\bm\xi)=\exp(i\bm\xi^\top\bm b-\tfrac12\bm\xi^\top\bm S\bm\xi)$, so
\[
B(\bm\xi)=\exp\bigl(-\tfrac12\bm\xi^\top\bm\Delta_1\bm\xi\bigr)-\cos\bigl(\bm\xi^\top\bm b\bigr)\exp\bigl(-\tfrac12\bm\xi^\top\bm S\bm\xi\bigr).
\]  If $\bm S\succeq\bm\Delta_1$ then $\exp(-\tfrac12\bm\xi^\top\bm S\bm\xi)\le\exp(-\tfrac12\bm\xi^\top\bm\Delta_1\bm\xi)$ and $\cos\le1$, so $B\ge0$.  In that case $B\equiv0$ forces equality in both inequalities for every $\bm\xi$, that is $\cos(\bm\xi^\top\bm b)=1$ for all $\bm\xi$, so $\bm b=\bm 0$, and $\bm\xi^\top\bm S\bm\xi=\bm\xi^\top\bm\Delta_1\bm\xi$ for all $\bm\xi$, so $\bm S=\bm\Delta_1$ by symmetry; then $P_0=N_D(\vm,\sigma^2\mI_D+\bm\Delta_1)=Q_0$ and $R'(0)=0$.  Otherwise $B$ is continuous, nonnegative and not identically zero, hence positive on a nonempty open set, and (a) gives $R'(0)<0$.

If $\bm S\not\succeq\bm\Delta_1$, pick $\bm u$ with $\bm u^\top\bm S\bm u<\bm u^\top\bm\Delta_1\bm u$.  If $\bm u^\top\bm b=0$ then $B(t\bm u)=e^{-t^2\bm u^\top\bm\Delta_1\bm u/2}-e^{-t^2\bm u^\top\bm S\bm u/2}<0$ for every $t>0$; if $\bm u^\top\bm b\neq0$, the same holds at $t=2\pi/|\bm u^\top\bm b|$, where the cosine equals one.  By continuity $B<0$ on a nonempty open set.

For the non-necessity claim, write
\[
R'(0)=-\frac{1}{2C_D}\Bigl\{\int_{\mathbb R^D}W(\bm\xi)e^{-\bm\xi^\top\bm\Delta_1\bm\xi/2}\,d\bm\xi-\int_{\mathbb R^D}W(\bm\xi)e^{-\bm\xi^\top\bm S\bm\xi/2}\cos(\bm\xi^\top\bm b)\,d\bm\xi\Bigr\}.
\]  The first integral is positive and does not depend on $\bm b$.  Since $0\le W(\bm\xi)\le\|\bm\Delta'\|_{\mathrm{op}}\|\bm\xi\|^{1-D}e^{-\sigma^2\|\bm\xi\|^2}$ is integrable, the second integral is the real part of the Fourier transform of an integrable function evaluated at $\bm b$, which tends to zero as $\|\bm b\|\to\infty$ by the Riemann-Lebesgue lemma.  Hence $R'(0)<0$ for all sufficiently large $\|\bm b\|$, whatever $\bm S$.

Finally, in the isotropic case $B(\bm\xi)=e^{-\delta\|\bm\xi\|^2/2}-e^{-s^2\|\bm\xi\|^2/2}$, which for every $\bm\xi\neq\bm 0$ has the sign of $s^2-\delta$; as $W>0$ almost everywhere, $R'(0)$ has the sign of $\delta-s^2$.
\end{proof}

\subsection{The noise floor and the working observation variance}
\begin{corollary}[The noise floor: understated and correctly stated observation noise]\label{cor:noise-floor}
Let $\rvy=\rvx+\bm e$ with $\bm e\sim N_D(\bm 0,\sigma_e^2\mI_D)$ independent of $\rvx$, $\sigma_e^2>0$ and $\mathbb E\|\rvx\|<\infty$, and let the working predictive fix the observation variance at $\sigma_w^2>0$: $Q_\varepsilon=N_D(\vm,\sigma_w^2\mI_D+\bm\Delta_1+\varepsilon\bm\Delta')$, with $\vm$, $\bm\Delta_1$, $\bm\Delta'$ as in Proposition~\ref{prop:latent-criterion} and $R(\varepsilon)=\mathbb E_{\rvy\sim P_0}\operatorname{ES}(Q_\varepsilon,\rvy)$.  Write $\kappa=\sigma_e^2-\sigma_w^2$.
\begin{enumerate}
\item[(i)] If $\kappa\ge0$, Proposition~\ref{prop:latent-criterion} applies with $\sigma^2=\sigma_w^2$ and latent vector $\rvx'=\rvx+\bm e_2$, where $\bm e_2\sim N_D(\bm 0,\kappa\mI_D)$ is independent of $\rvx$, so that $\varphi_{\rvx'}(\bm\xi)=\varphi_{\rvx}(\bm\xi)e^{-\kappa\|\bm\xi\|^2/2}$.
\item[(ii)] If $\kappa\ge0$ and $\bm\Delta_1\preceq\kappa\mI_D$, then $R'(0)\le0$, and $R'(0)<0$ unless $\bm\Delta_1=\kappa\mI_D$ and $\rvx=\vm$ almost surely (in which case $Q_0=P_0$).  In particular, if $\kappa>0$ and $\bm\Delta_1=\bm 0$ then $R'(0)<0$ for every $\vm$ and every law of $\rvx$; and if $\kappa=0$ then the condition reads $\bm\Delta_1=\bm 0$, and $R'(0)<0$ if and only if $\mathbb P(\rvx\neq\vm)>0$.
\item[(iii)] \forestgreen{If $\kappa<0$, widening can hurt: if $\rvx=\vm$ almost surely, $\bm\Delta_1=\bm 0$ and $\bm\Delta'=\mI_D$, then $R'(0)>0$.}
\end{enumerate}
\end{corollary}
\noindent\forestgreen{If $\kappa<0$, the construction in (i) is unavailable and the corollary makes no general statement about the sign of $R'(0)$: Proposition~\ref{prop:latent-criterion} then applies only if $P_0$ happens to be the law of $\rvx''+\bm e''$ with $\bm e''\sim N_D(\bm 0,\sigma_w^2\mI_D)$ independent of some $\rvx''$, which the hypotheses do not imply.}

\begin{proof}[Proof of Corollary~\ref{cor:noise-floor}]
(i) If $\kappa\ge0$, let $\bm e_1\sim N_D(\bm 0,\sigma_w^2\mI_D)$ and $\bm e_2\sim N_D(\bm 0,\kappa\mI_D)$ be independent of each other and of $\rvx$ (with $\bm e_2=\bm 0$ when $\kappa=0$).  Then $\bm e_1+\bm e_2\sim N_D(\bm 0,\sigma_e^2\mI_D)$, so $\rvy$ has the same law as $\rvx'+\bm e_1$ with $\rvx'=\rvx+\bm e_2$ independent of $\bm e_1$ and $\mathbb E\|\rvx'\|\le\mathbb E\|\rvx\|+\mathbb E\|\bm e_2\|<\infty$.  Since $R$ depends on $\rvy$ only through $P_0$, the hypotheses of Proposition~\ref{prop:latent-criterion} hold with $\sigma^2=\sigma_w^2$ and latent vector $\rvx'$, whose characteristic function is $\varphi_{\rvx}(\bm\xi)e^{-\kappa\|\bm\xi\|^2/2}$ by independence.

(ii) The bracket of Proposition~\ref{prop:latent-criterion} for $\rvx'$ is $B(\bm\xi)=e^{-\bm\xi^\top\bm\Delta_1\bm\xi/2}-e^{-\kappa\|\bm\xi\|^2/2}\operatorname{Re}\{e^{-i\bm\xi^\top\vm}\varphi_{\rvx}(\bm\xi)\}\ge e^{-\bm\xi^\top\bm\Delta_1\bm\xi/2}-e^{-\kappa\|\bm\xi\|^2/2}\ge0$, the last step by $\bm\Delta_1\preceq\kappa\mI_D$; so $R'(0)\le0$ by \eqref{eq:latent-derivative}.  If $\bm\Delta_1\neq\kappa\mI_D$, the middle expression is positive for every $\bm\xi$ outside $\ker(\kappa\mI_D-\bm\Delta_1)$, a proper subspace, so $B>0$ almost everywhere and part (a) gives $R'(0)<0$.  If $\bm\Delta_1=\kappa\mI_D$, then $B(\bm\xi)=e^{-\kappa\|\bm\xi\|^2/2}[1-\operatorname{Re}\{e^{-i\bm\xi^\top\vm}\varphi_{\rvx}(\bm\xi)\}]$, and the argument of part (b) shows that $B$ is positive on a nonempty open set unless $\rvx=\vm$ almost surely, in which case $P_0=N_D(\vm,\sigma_e^2\mI_D)=Q_0$.  The two special cases are $\bm\Delta_1=\bm 0\neq\kappa\mI_D$ and $\kappa=0$.

(iii) For the example, $P_0=N_D(\vm,\sigma_e^2\mI_D)$ and $Q_\varepsilon=N_D(\vm,(\sigma_w^2+\varepsilon)\mI_D)$, so by Lemma~\ref{lem:ed-fourier} and~\eqref{eq:energy-projection}, $R(\varepsilon)-R^\star=(2C_D)^{-1}\int(e^{-v\|\bm\xi\|^2/2}-e^{-\sigma_e^2\|\bm\xi\|^2/2})^2\|\bm\xi\|^{-(D+1)}\,d\bm\xi$ with $v=\sigma_w^2+\varepsilon$.  The $v$-derivative of the integrand is $\|\bm\xi\|^{1-D}e^{-v\|\bm\xi\|^2/2}(e^{-\sigma_e^2\|\bm\xi\|^2/2}-e^{-v\|\bm\xi\|^2/2})$, which for $v$ in a neighborhood of $\sigma_w^2$ bounded below by some $v_0>\sigma_e^2$ is positive for every $\bm\xi\neq\bm 0$ and dominated by $\|\bm\xi\|^{1-D}e^{-\sigma_e^2\|\bm\xi\|^2/2}$, integrable as in Step 3 of the proof of Proposition~\ref{prop:latent-criterion}.  Differentiating under the integral therefore gives $R'(0)=(2C_D)^{-1}\int\|\bm\xi\|^{1-D}e^{-\sigma_w^2\|\bm\xi\|^2/2}(e^{-\sigma_e^2\|\bm\xi\|^2/2}-e^{-\sigma_w^2\|\bm\xi\|^2/2})\,d\bm\xi>0$, because $\sigma_w^2>\sigma_e^2$ makes the integrand positive for every $\bm\xi\neq\bm 0$.
\end{proof}

\subsection{Understated noise: the sign of the effect at a fixed sample size}\label{app:fixed-N-path}
Corollary~\ref{cor:fixed-N-path} applies Corollary~\ref{cor:noise-floor}(ii) at every temperature of a range, not only at $\tau=1$. When the assumed variance understates the noise, $\kappa>0$, it gives the direction of the effect of tempering at each sample size for which $\tau_\kappa<1$ (in part (iii), every $N>\sigma_w^2/\kappa$), with no limit in $N$.

\begin{corollary}[Monotone risk along the temperature path when the noise is understated]\label{cor:fixed-N-path}
Let $\rvy=\rvx+\bm e$ with $\bm e\sim N_D(\bm 0,\sigma_e^2\mI_D)$ independent of $\rvx$, $\sigma_e^2>0$ and $\mathbb E\|\rvx\|<\infty$, let $\sigma_w^2>0$ and $\kappa=\sigma_e^2-\sigma_w^2$, and let $P_0$ be the law of $\rvy$. Fix $\vm\in\mathbb R^D$ and a positive semidefinite matrix $\bm\Delta\neq\bm 0$, and for $\tau\in(0,1]$ let $Q_\tau=N_D(\vm,\sigma_w^2\mI_D+\bm\Delta/\tau)$ and $R(\tau)=\mathbb E_{\rvy\sim P_0}\operatorname{ES}(Q_\tau,\rvy)$.
\begin{enumerate}
\item[(i)] Suppose that $\kappa>0$ and $\tau_\kappa=\|\bm\Delta\|_{\mathrm{op}}/\kappa<1$. Then $R$ is continuously differentiable on $(0,1]$, with a one-sided derivative at $1$, and $R'(\tau)>0$ for every $\tau\in(\tau_\kappa,1]$. Hence $R$ is strictly increasing on $[\tau_\kappa,1]$, and $R(\tau)<R(1)$ for every $\tau\in[\tau_\kappa,1)$. The largest eigenvalue of the covariance of $Q_{\tau_\kappa}$ equals $\sigma_e^2$.
\item[(ii)] Suppose that $\rvx=\rvx_0+\bm g$, where $\bm g\sim N_D(\bm 0,s^2\mI_D)$ with $s^2>0$, and $\rvx_0$, $\bm g$ and $\bm e$ are independent. If $\kappa+s^2>0$ and $\|\bm\Delta\|_{\mathrm{op}}/(\kappa+s^2)<1$, then the conclusions of (i) hold with $\kappa+s^2$ in place of $\kappa$ and $\sigma_e^2+s^2$ in place of $\sigma_e^2$.
\item[(iii)] Fit the Gaussian working model $\rvy_n\sim N_D(\bm\mu,\sigma_w^2\mI_D)$, $n=1,\dots,N$, with $\sigma_w^2$ held fixed and a flat prior on $\bm\mu\in\mathbb R^D$, and let $\bar{\vy}$ be the sample mean. For every data set and every $\tau\in(0,1]$, the tempered posterior predictive of a new observation is $Q_\tau=N_D[\bar{\vy},\sigma_w^2\{1+1/(N\tau)\}\mI_D]$. So $Q_\tau$ has the form above with $\vm=\bar{\vy}$ and $\bm\Delta=(\sigma_w^2/N)\mI_D$, and if $\kappa>0$ and $N>\sigma_w^2/\kappa$, then (i) applies with $\tau_\kappa=\sigma_w^2/(N\kappa)$, and the covariance of $Q_{\tau_\kappa}$ is $\sigma_e^2\mI_D$. If, moreover, $\rvx=\bar{\vy}$ almost surely, then $Q_{\tau_\kappa}=P_0$, and $\tau_\kappa$ minimizes $R$ over $(0,1]$.
\item[(iv)] In the model of (iii), suppose instead that $\rvx=\bar{\vy}$ almost surely and $\sigma_w^2(1+1/N)\ge\sigma_e^2$, with either sign of $\kappa$. Then $R(\tau)>R(1)$ for every $\tau\in(0,1)$.
\end{enumerate}
\end{corollary}

\begin{proof}[Proof of Corollary~\ref{cor:fixed-N-path}]
(i) Since $\kappa>0$, Corollary~\ref{cor:noise-floor}(i) shows that $P_0$ is the law of $\rvx'+\bm e_1$, with $\bm e_1\sim N_D(\bm 0,\sigma_w^2\mI_D)$ independent of $\rvx'=\rvx+\bm e_2$ and $\bm e_2\sim N_D(\bm 0,\kappa\mI_D)$. Fix $\tau_0\in(0,1]$ and write $\bm\Delta/\tau=\bm\Delta/\tau_0+(1/\tau-1/\tau_0)\bm\Delta$. Then $R(\tau)=R^{(\tau_0)}(1/\tau-1/\tau_0)$, where $R^{(\tau_0)}$ is the function $R$ of Proposition~\ref{prop:latent-criterion} with $\sigma^2=\sigma_w^2$, latent vector $\rvx'$, mean $\vm$, $\bm\Delta_1=\bm\Delta/\tau_0$ and $\bm\Delta'=\bm\Delta$. By that proposition, $R^{(\tau_0)}$ is continuously differentiable on $(-\varepsilon_0,\varepsilon_0)$ with $\varepsilon_0=\sigma_w^2/(2\|\bm\Delta\|_{\mathrm{op}})$, and $1/\tau-1/\tau_0$ lies in that interval for $\tau$ near $\tau_0$. By the chain rule, $R$ is continuously differentiable near $\tau_0$, with
\[
R'(\tau_0)=-\tau_0^{-2}\,R^{(\tau_0)\prime}(0).
\]
As $\tau_0\in(0,1]$ is arbitrary, $R$ is continuously differentiable on $(0,1]$, with a one-sided derivative at $1$. Now let $\tau_0\in(\tau_\kappa,1]$. Then $\|\bm\Delta/\tau_0\|_{\mathrm{op}}=\|\bm\Delta\|_{\mathrm{op}}/\tau_0<\kappa$, so $\bm\Delta/\tau_0\preceq\kappa\mI_D$ and $\bm\Delta/\tau_0\neq\kappa\mI_D$. Corollary~\ref{cor:noise-floor}(ii), applied with $\bm\Delta_1=\bm\Delta/\tau_0$ and $\bm\Delta'=\bm\Delta$, gives $R^{(\tau_0)\prime}(0)<0$, with no exception, and hence $R'(\tau_0)>0$. For $\tau_\kappa\le a<b\le1$, the mean value theorem gives $R(b)-R(a)=R'(c)(b-a)$ for some $c\in(a,b)\subset(\tau_\kappa,1]$, so $R(b)>R(a)$. Finally, the covariance of $Q_{\tau_\kappa}$ is $\sigma_w^2\mI_D+\kappa\bm\Delta/\|\bm\Delta\|_{\mathrm{op}}$, whose largest eigenvalue is $\sigma_w^2+\kappa=\sigma_e^2$.

(ii) Here $\rvy=\rvx_0+(\bm g+\bm e)$, and $\bm g+\bm e\sim N_D\{\bm 0,(\sigma_e^2+s^2)\mI_D\}$ is independent of $\rvx_0$, with $\mathbb E\|\rvx_0\|\le\mathbb E\|\rvx\|+\mathbb E\|\bm g\|<\infty$. The risk depends on $\rvy$ only through $P_0$, so (i) applies to the latent vector $\rvx_0$ and the noise variance $\sigma_e^2+s^2$, whose surplus over $\sigma_w^2$ is $\kappa+s^2>0$.

(iii) With a flat prior, the tempered posterior density of $\bm\mu$ is proportional to $\exp\{-\tau\sum_{n=1}^N\|\vy_n-\bm\mu\|^2/(2\sigma_w^2)\}$, which is proportional to $\exp\{-N\tau\|\bm\mu-\bar{\vy}\|^2/(2\sigma_w^2)\}$, the density of $N_D\{\bar{\vy},\sigma_w^2/(N\tau)\mI_D\}$; it is proper for every $\tau>0$. A new observation given $\bm\mu$ is $N_D(\bm\mu,\sigma_w^2\mI_D)$ under the working model, so the tempered predictive is $N_D[\bar{\vy},\sigma_w^2\{1+1/(N\tau)\}\mI_D]$. This is the form of (i) with $\vm=\bar{\vy}$ and $\bm\Delta=(\sigma_w^2/N)\mI_D\neq\bm 0$, so $\|\bm\Delta\|_{\mathrm{op}}=\sigma_w^2/N$ and $\tau_\kappa=\sigma_w^2/(N\kappa)$, which is below one exactly when $N>\sigma_w^2/\kappa$. The covariance of $Q_{\tau_\kappa}$ is $\sigma_w^2(1+\kappa/\sigma_w^2)\mI_D=\sigma_e^2\mI_D$. If $\rvx=\bar{\vy}$ almost surely, then $P_0=N_D(\bar{\vy},\sigma_e^2\mI_D)=Q_{\tau_\kappa}$. By~\eqref{eq:energy-projection} and $\mathcal E\ge0$, $R(\tau)=R^\star+\tfrac12\mathcal E(Q_\tau,P_0)\ge R^\star=R(\tau_\kappa)$ for every $\tau\in(0,1]$.

(iv) Now $P_0=N_D(\bar{\vy},\sigma_e^2\mI_D)$ and $Q_\tau=N_D(\bar{\vy},v_\tau\mI_D)$ with $v_\tau=\sigma_w^2\{1+1/(N\tau)\}$. The map $\tau\mapsto v_\tau$ is strictly decreasing, so $v_\tau>v_1\ge\sigma_e^2$ for every $\tau\in(0,1)$. By Lemma~\ref{lem:ed-fourier} and~\eqref{eq:energy-projection},
\[
R(\tau)-R^\star=\frac{1}{2C_D}\int_{\mathbb R^D}\bigl(e^{-\sigma_e^2\|\bm\xi\|^2/2}-e^{-v_\tau\|\bm\xi\|^2/2}\bigr)^2\,\|\bm\xi\|^{-(D+1)}\,d\bm\xi .
\]
For every $\bm\xi\neq\bm 0$ the integrand is strictly increasing in $v$ on $[\sigma_e^2,\infty)$, because $e^{-v\|\bm\xi\|^2/2}$ is strictly decreasing in $v$ and does not exceed $e^{-\sigma_e^2\|\bm\xi\|^2/2}$ there. Both integrals are finite, since all the laws involved have finite first moments, so $R(\tau)-R^\star>R(1)-R^\star$ for every $\tau\in(0,1)$.
\end{proof}

\noindent Part (i) needs $\kappa>0$. On $[\tau_\kappa,1]$ the parameter-uncertainty term $\bm\Delta/\tau$ stays below the noise surplus in every direction, the condition of Corollary~\ref{cor:noise-floor}(ii). Below $\tau_\kappa$ the corollary makes no statement, except in (iii) with $\rvx=\bar{\vy}$ almost surely, where $\tau_\kappa$ is a global minimizer. In part (ii), an independent isotropic Gaussian component of the latent signal acts as extra noise that the working model does not represent, so part (ii) covers a correctly stated noise variance, $\kappa=0$, when $s^2>0$. When $\kappa=0$ and the signal has no such component, Corollary~\ref{cor:ode-latent} in Appendix~\ref{app:ode-general} gives the sign for all large $N$ under its hypotheses (L), (C) and (V). In (iii) the data enter only through $\bar{\vy}$, so the conclusion holds for every data set, whatever law generated it.

\webappendix{Robustness: fixing versus estimating the noise scale}\label{app:lv-estimated-sigma}

The Lotka--Volterra experiment of Section~4.1 fixes the noise scale at its true value, $\sigma=1$. To see how much of the benefit survives when $\sigma$ is estimated, we repeated it over $8$ paired seeds, identical except that $\sigma$ is estimated jointly with $(\alpha,\beta)$ under a $\mathrm{Uniform}(0,10)$ prior (Supplementary Table~\ref{tab:lv-estimated-sigma}).

\begin{table}[tbp]
\centering
\caption{Lotka--Volterra over $8$ paired seeds, with the observation-noise scale fixed at its true value $\sigma=1$ (left) and estimated jointly with $(\alpha,\beta)$ (right).  $\Delta$ES is the percentage reduction in ES from $\tau=1$ to $\widehat\tau^\ast$; coverage is the prey predictive coverage at $\tau=1$ and at $\widehat\tau^\ast$; $\widehat\sigma$ is the posterior mean of the estimated noise scale (true value $1$).}
\label{tab:lv-estimated-sigma}
\small
\begin{tabular}{lccccccc}
\toprule
& \multicolumn{3}{c}{$\sigma$ fixed at truth} & \multicolumn{4}{c}{$\sigma$ estimated, $\mathrm{Uniform}(0,10)$} \\
\cmidrule(lr){2-4}\cmidrule(lr){5-8}
Seed & $\widehat\tau^\ast$ & $\Delta$ES & cover $1\!\to\!\widehat\tau^\ast$ & $\widehat\tau^\ast$ & $\Delta$ES & cover $1\!\to\!\widehat\tau^\ast$ & $\widehat\sigma$ \\
\midrule
1   & 0.005 & $7.5\%$  & $0.52\!\to\!0.82$ & 0.693 & $0.6\%$ & $0.89\!\to\!0.90$ & 2.34 \\
2   & 0.001 & $7.0\%$  & $0.16\!\to\!0.28$ & 0.555 & $0.0\%$ & $0.89\!\to\!0.89$ & 9.82 \\
3   & 0.016 & $3.2\%$  & $0.70\!\to\!0.90$ & 0.575 & $0.8\%$ & $0.95\!\to\!0.93$ & 1.56 \\
4   & 0.002 & $23.2\%$ & $0.67\!\to\!1.00$ & 0.148 & $1.9\%$ & $0.90\!\to\!0.93$ & 3.09 \\
5   & 0.046 & $1.4\%$  & $0.82\!\to\!0.85$ & 1.000 & $0.0\%$ & $0.95\!\to\!0.95$ & 1.40 \\
6   & 0.002 & $14.7\%$ & $0.66\!\to\!1.00$ & 0.310 & $1.3\%$ & $0.92\!\to\!0.95$ & 2.43 \\
8   & 0.017 & $3.2\%$  & $0.70\!\to\!0.84$ & 1.000 & $0.0\%$ & $0.93\!\to\!0.93$ & 1.72 \\
101 & 0.003 & $4.1\%$  & $0.48\!\to\!0.74$ & 1.000 & $0.0\%$ & $0.89\!\to\!0.89$ & 3.17 \\
\midrule
mean & 0.012 & $8.1\%$ & $0.59\!\to\!0.80$ & 0.660 & $0.6\%$ & $0.91\!\to\!0.92$ & 3.19 \\
\bottomrule
\end{tabular}
\end{table}

\noindent With $\sigma$ fixed, the result of Section~4.1 is reproduced: the selected temperature is small at every seed (mean $0.012$), the ES falls by $8.1\%$ on average (paired $t=2.5$, with right-skewed per-seed reductions of median $5.6\%$) and prey coverage rises from $0.59$ to $0.80$. With $\sigma$ estimated, the effect of tempering largely disappears. The selected temperature has mean $0.66$ and equals one at three of the eight seeds, and the mean ES reduction, $0.6\%$, is not significant (paired $t=2.1$, against $2.4$ at the $5\%$ level). The estimated scale is on average $3.2$ times the true value and absorbs the scatter from the stochastic dynamics: estimating $\sigma$ without tempering already gives prey coverage $0.91$, above the $0.80$ from tempering with $\sigma$ fixed. A narrower $\mathrm{Uniform}(0,5)$ prior gives a mean selected temperature of $0.38$, because capping $\sigma$ leaves under-dispersion for tempering to absorb. One seed stays at the bound even under $\mathrm{Uniform}(0,10)$ ($\widehat\sigma=9.82$), so these results, if anything, still favor tempering.

The selected temperature is still below one at five of the eight seeds, which suggests, for this experiment, that the fitted deterministic model keeps some under-dispersion that the estimated i.i.d.\ Gaussian scale does not absorb. This reading is tentative, because the mean gain is not significant and neither Corollary~\ref{cor:noise-floor} nor Corollary~\ref{cor:ode-latent} applies to a scale estimated jointly with the parameters. The size of the gain does not survive: with a freely estimated scale it is a fraction of a percent in ES and about one point of coverage, against $8.1\%$ and twenty-one points with $\sigma$ fixed at its true value.

The large benefit in Section~4.1 is therefore due in substantial part to holding the noise scale fixed, and it should not be read as evidence of a large model-level gain. A practitioner whose observation model already has a free dispersion parameter should expect little from tempering in this setting.

\webappendix{Overview of the general theoretical results}\label{app:overview}
This appendix states the general theoretical results informally. Their formal statements and proofs are in Appendices~\ref{app:latent-criterion} and~\ref{app:ode-general} for Appendix~\ref{sec:misspec-theory}, and in Appendix~\ref{app:insample-selector} for Appendix~\ref{sec:insample-theory}. Theorem~1 of the main paper comes from Corollary~\ref{cor:fixed-N-path}, which applies the criterion of Theorem~\ref{thm:informal-widening} below at every temperature of a range when the assumed noise variance understates the true one.

\subsection{When tempering lowers the population risk}
\label{sec:misspec-theory}
Let $P_0$ be the true law of a future, unobserved observation vector $\rvy$. The $N$ observations used for fitting are fixed and non-random, and they need not have law $P_0$. For an ODE model they form one trajectory, and $\rvy$ can be, for example, a vector of observations at future time points. When $\rvy$ depends on the fitted data, as future observations of a stochastic system do, $P_0$ is its conditional law given them. With $Q_\tau$ the tempered posterior predictive distribution of $\rvy$, the population risk of a predictive distribution $Q$, and of $Q_\tau$, is
\[
R(Q)=\mathbb{E}_{\rvy\sim P_0}\,\mathrm{ES}(Q,\rvy),\qquad R(\tau)=R(Q_\tau),\qquad \tau\in(0,1].
\]
It averages over the new $\rvy$ only, so it is conditional on the data, unlike the usual measure of predictive accuracy, which also averages over the fitting sample. Statements about $R(\tau)$ hold at the given sample size unless a limit in $N$ is stated. When $Q_\tau$ and $P_0$ have finite first moments, $R(\tau)$ equals a constant free of $\tau$ plus half the energy distance between $Q_\tau$ and $P_0$ \citep{szekelyEnergyStatisticsClass2013}. The ES is strictly proper relative to the class of distributions with finite first moments \citep{gneitingStrictlyProperScoring2007}, so this distance is nonnegative and vanishes only when $Q_\tau=P_0$ (Appendix~\ref{app:latent-setting}). A minimizer of $R(\tau)$ over $\tau\in(0,1]$, when one exists, therefore gives the tempered predictive closest to $P_0$ in energy distance, and under misspecification it need not be standard Bayes. At every fixed temperature in $(0,1]$ the power posterior concentrates on one and the same Kullback--Leibler pseudo-true parameter \citep{kleijnBernsteinvonmisesTheoremMisspecification2012,bhattacharyaBayesianFractionalPosteriors2016}, whose predictive need not be the closest to $P_0$. Tempering changes the spread of the posterior, and with it the predictive, but not the point of concentration \citep[Section~3.2.2]{kellySimulationbasedBayesianInference2025}. Whether some $\tau<1$ has $R(\tau)<R(1)$ depends on the unknown $P_0$, which is why Algorithm~1 selects the temperature from the data.

Theorem~1 of the main paper and its converse, parts (i), (iii) and (iv) of Corollary~\ref{cor:fixed-N-path} in dimension one, have an analog in ensemble post-processing. There the spread of a predictive distribution is fitted by minimizing the continuous ranked probability score, which is the ES in dimension one \citep{gneitingStrictlyProperScoring2007}. This minimum-CRPS estimation \citep{gneitingCalibratedProbabilisticForecasting2005} widens an over-confident ensemble and leaves a well-dispersed one alone. Tempering behaves in the same way in the Gaussian location model of Theorem~1. When the error variance is understated, $\kappa>0$, and $N>\sigma_w^2/\kappa$, every temperature in $[\tau_\kappa,1)$, with $\tau_\kappa=\sigma_w^2/(N\kappa)$, has a smaller risk than standard Bayes. When the signal equals the sample mean and the variance $\sigma_w^2(1+1/N)$ of the standard Bayesian predictive is at least $\sigma_e^2$, every temperature below one has a larger risk. This concerns the population risk, not the temperature returned by Algorithm~1. Post-processing rescales the predictive directly, whereas tempering inflates the parameter posterior, so it widens the predictive only in the directions in which the model's trajectories can move. Tempering therefore cannot supply missing observation noise when the mean model is rigid.

To go beyond the Gaussian location model of Theorem~1 of the main paper, write $\rvy=\rvx+\ve$, where $\rvx$ is a latent signal in the observation space and $\ve$ is zero-mean Gaussian measurement noise with covariance $\sigma_e^2\mI$, independent of $\rvx$. Let the working predictive, the predictive distribution of the assumed model, be Gaussian with mean $\vm$ and covariance $\sigma_w^2\mI+\bm\Delta$, where $\sigma_w^2>0$ is the assumed noise variance, held fixed, and the positive semidefinite matrix $\bm\Delta$ is the contribution of parameter uncertainty. The noise surplus $\kappa=\sigma_e^2-\sigma_w^2$ is nonnegative when the assumed noise is at or below the true noise.

\begin{informaltheorem}[Informal version of Proposition~\ref{prop:latent-criterion} and Corollary~\ref{cor:noise-floor}]\label{thm:informal-widening}
\forestgreen{Let $\rvy=\rvx+\ve$ and the working predictive be as above, with $\mathbb{E}\|\rvx\|<\infty$. The signal $\rvx$
need not be Gaussian, and the dimension is arbitrary. Suppose that the noise is not overstated,
$\kappa\ge0$. Suppose also that the parameter uncertainty is no larger in any direction than the noise
surplus, $\bm\Delta\preceq\kappa\mI$, so that $\bm\Delta=\bm 0$ when $\kappa=0$. Then adding a small
enough positive multiple of any nonzero positive semidefinite matrix to the covariance of the
working predictive strictly lowers $R$. The only exception is the case $\bm\Delta=\kappa\mI$ with $\rvx=\vm$ almost surely,
in which the working predictive equals $P_0$.}
\end{informaltheorem}

\noindent Under these hypotheses the working predictive is too narrow, so widening it slightly in any direction lowers the risk. This keeps the direction of Theorem~1 of the main paper for any dimension, predictive mean and widening direction, and asserts neither the converse nor exact recovery. The excess variability can be latent variation around $\vm$, such as process noise or a systematic gap between the realized and fitted paths, or a noise surplus not taken up by $\bm\Delta$. The computer-model literature represents such a gap, between a model at its best-fitting parameter values and the real process, by a discrepancy term \citep{kennedy2001bayesian}, and ignoring it can give biased and over-confident parameter estimates and predictions \citep{brynjarsdottir2014learning}. For a deterministic model, lowering the temperature widens the tempered predictive, at least under the Laplace-type form (L) below. The form is named after Laplace's method \citep{tierney_accurate_1986,kassValidityPosteriorExpansions1990}, a Gaussian approximation of the posterior at its mode: under a flat prior, tempering multiplies the curvature of the log-likelihood by $\tau$, so the method gives a posterior covariance $1/\tau$ times that at $\tau=1$, which linearizing the ODE solution in the parameters carries into the predictive covariance. Under (L), the result gives the following.

\begin{informaltheorem}[Informal version of Corollary~\ref{cor:ode-latent}]\label{thm:informal-ode}
\forestgreen{Fit a deterministic ODE model to $N$ training observations, which are held fixed. Let
$\rvy=\rvx+\ve$ be a new observation vector, independent of the training data and of a dimension that stays fixed as $N$ grows, where the noise $\ve\sim N(\bm 0,\sigma_e^2\mI)$ is independent of the signal $\rvx$, the noise surplus $\kappa=\sigma_e^2-\sigma_w^2$ over the assumed noise variance $\sigma_w^2$ is nonnegative and
$\mathbb{E}\|\rvx\|<\infty$. Let $R_N(\tau)$ be the risk of the tempered predictive $Q_{N,\tau}$, fix
$\tau_{\min}\in(0,1)$, and assume the following.
\begin{enumerate}
\item[(L)] (Laplace-type form) For $\tau\in[\tau_{\min},1]$, $Q_{N,\tau}$ is Gaussian, with a
mean $\vm_N$ and covariance $\sigma_w^2\mI+\bm\Delta_N/\tau$, where $\vm_N$ and the positive semidefinite matrix $\bm\Delta_N$ do not depend on $\tau$.
\item[(C)] (convergence) As $N$ grows, the predictive mean $\vm_N$ converges to a limit $\vm$, and $N\bm\Delta_N$ converges
to a nonzero limit.
\item[(V)] (unexplained variability) Either $\kappa>0$, or $\rvx\neq\vm$ with positive probability.
\end{enumerate}
Then there is $N_1$ such that, for every $N\ge N_1$, $R_N$ is strictly increasing on $[\tau_{\min},1]$, so every temperature in $[\tau_{\min},1)$ has a strictly smaller risk than $\tau=1$. Moreover, there is a constant $L\in(0,\infty)$, given by an explicit integral, such that $N\{R_N(1)-R_N(\tau)\}\to L(1/\tau-1)$ uniformly over $\tau\in[\tau_{\min},1]$.
For each $\tau\in[\tau_{\min},1)$, the gain from tempering is therefore of exact order $1/N$.}
\end{informaltheorem}

\noindent The training data are held fixed and enter Theorem~\ref{thm:informal-ode} only through $\vm_N$ and $\bm\Delta_N$, so the theorem concerns deterministic sequences. When the training data are random, the theorem applies to every realization along which (L), (C) and (V) hold, with $N_1$ depending on the realization. For example, if these conditions hold almost surely, so does the conclusion. Under the conditions of Remark~\ref{rem:averaged-risk} in Appendix~\ref{app:ode-general}, which include uniform integrability of $N\|\bm\Delta_N\|_{\mathrm{op}}$ over training samples, the same limit holds for the gain from tempering averaged over training samples, and this gain is positive on $[\tau_{\min},1)$ for all large $N$. It gives the direction of the effect of tempering on a fixed range $[\tau_{\min},1]$, not the optimal temperature. The form (L) is assumed, not proved, for a single dependent trajectory. For a nonlinear ODE model, (L) and (C) can be replaced by smoothness, convergence and identifiability conditions, which include a compact parameter space, a best fit in its interior and a bounded prior density that is positive and smooth near the best fit (Theorem~\ref{thm:fixed-tau-nonlinear} in Appendix~\ref{app:nonlinear-fixed}). The conclusion of Theorem~\ref{thm:informal-ode} then holds when the unexplained variability is symmetric about the best fit (Corollary~\ref{cor:nonlinear-sign}). In general the sign of the effect is set by the gain from widening against a term from the drift of the tempered mean, and both signs occur. For a deterministic discrepancy the symmetry holds only when the best fit is exact at the scored times. Theorem~\ref{thm:informal-ode} concerns the risk on new data, whereas Algorithm~1 scores the training data, the case of Theorem~\ref{thm:informal-insample} in Appendix~\ref{sec:insample-theory}.

The order $1/N$ in Theorem~\ref{thm:informal-ode} is consistent with \citet{mclatchiePredictivePerformancePower2025}. Their results cover temperatures in a fixed positive interval and temperatures tending to zero more slowly than $1/N$, where the effect of tempering on the predictive vanishes. They note that at temperatures of order $1/N$ the limiting risk depends on the scaling constant, with this setting outside their theoretical results. Under the hypotheses of Corollary~\ref{cor:ode-latent}, our result complements theirs by fixing the sign of that vanishing effect on a fixed range of temperatures, for all large $N$. For the log score and a regular model fitted to independent data, the corresponding expansion in the temperature of the risk averaged over training samples is classical \citep[Theorem~1]{watanabeEquationsStatesStatistical2010}, and Theorem~\ref{thm:informal-ode} is its energy-score counterpart (Remark~\ref{rem:watanabe} in Appendix~\ref{app:ode-general}). At temperatures of order $1/N$ the power posterior approaches the coarsened posterior of \citet{millerRobustBayesianInference2019}, and Appendix~\ref{sec:insample-theory} treats that scale for the in-sample objective.

Theorem~\ref{thm:informal-widening} needs $\kappa\ge0$. When $\kappa<0$, widening the working predictive can raise $R$ (Corollary~\ref{cor:noise-floor}(iii)). Theorems~\ref{thm:informal-widening} and~\ref{thm:informal-ode} take the noise scale as fixed. A scale estimated jointly with the parameters is tempered with them, so it lies outside their scope, and Appendix~\ref{app:lv-estimated-sigma} shows what happens in the Lotka--Volterra experiment when the scale is estimated. The fixed-noise simulations of Section~4.1 sit at the boundary case $\kappa=0$, with unexplained variability from stochastic dynamics in the Lotka--Volterra system and from a time-varying input in the FitzHugh--Nagumo system. The selector chooses temperatures below one there, which is consistent with the direction given by Theorem~\ref{thm:informal-ode}. How far below one they lie is the subject of Theorem~\ref{thm:informal-insample}, which treats the exact in-sample objective for a long trajectory. For the malaria data of Section~4.2 the true noise level, and hence whether $\kappa\ge0$, is unknown, so those results are consistent with Theorem~\ref{thm:informal-ode} without testing it.

\subsection{The selected temperature for a long trajectory}
\label{sec:insample-theory}
Algorithm~1 selects the temperature by the in-sample ES of the fitted data, and Appendix~\ref{sec:alg-guarantee} states what it guarantees at a fixed sample size. For a long trajectory the in-sample objective can also be analyzed as the sample size grows. Let $N$ be the number of scalar observations in the fitted trajectory, and write the temperature as $\tau=c/N$. With the noise variance fixed at $\sigma_w^2$, the power posterior at $\tau=c/N$ is proportional to $\pi(\vtheta)\exp\{-cA_N(\vtheta)/(2\sigma_w^2)\}$, where $A_N(\vtheta)$ is the mean squared residual of the fit at $\vtheta$. As $N$ grows it approaches the coarsened posterior of \citet{millerRobustBayesianInference2019}, with coarsening parameter $c$.
\begin{informaltheorem}[Informal version of Theorems~\ref{thm:insample-limit} and~\ref{thm:insample-sign} and Proposition~\ref{prop:ode-infill}]\label{thm:informal-insample}\forestgreen{Fit a smooth ODE model to one trajectory observed densely on a fixed time horizon, with independent Gaussian measurement noise, an assumed noise variance fixed at $\sigma_w^2$, a compact parameter space and a bounded prior density. Assume that the limit $A$ of the mean squared residual has a unique minimizer $\vtheta^\star$, with prior mass in every neighborhood of it. All limits and orders as $N\to\infty$ in this theorem hold almost surely.}\begin{enumerate}\item[(i)] \forestgreen{The exact in-sample ES of the predictive at $\tau=c/N$, divided by $\sqrt N$, converges uniformly over $c\in[0,N]$ to a curve $\Phi(c)$ with an explicit integral form, and every fixed temperature in $(0,1)$ has the same limit as standard Bayes.}\item[(ii)] \forestgreen{If $\Phi$ has a unique minimizer $c^\star\in(0,\infty)$ and $\Phi(c^\star)<\Phi(\infty)$, where $\Phi(\infty)=\lim_{c\to\infty}\Phi(c)$ is also the limit for standard Bayes, then a temperature $\tau^\ast_N$ that minimizes the exact in-sample ES over $(0,1]$, up to a vanishing error, satisfies $N\tau^\ast_N\to c^\star$, and the relative in-sample gain over standard Bayes tends to a positive limit.}\item[(iii)] \forestgreen{Suppose further that $\vtheta^\star$ is interior, that the prior density is continuous and positive there, and that the Hessian of $A$ at $\vtheta^\star$ is positive definite. Then $\Phi(c)=\Phi(\infty)+\sigma_w^2\zeta/c+o(1/c)$ as $c\to\infty$, where $\zeta$ is computed from $A(\vtheta^\star)$, the number of parameters, the first- and second-order sensitivities of the ODE solution at $\vtheta^\star$ and the residuals of the best fit. If $\zeta<0$, the minimum of $\Phi$ lies below $\Phi(\infty)$, so $\tau^\ast_N$ is $O(1/N)$ and the limiting gain is positive.}\item[(iv)] \forestgreen{Under the conditions of (iii), for a model that is affine in its parameters, $\zeta<0$ exactly when the reduced chi-square $A(\vtheta^\star)/\sigma_w^2$ exceeds one.}\end{enumerate}\end{informaltheorem}
\noindent For a long trajectory, Algorithm~1 thus behaves as a coarsened posterior whose coarsening parameter is chosen by the in-sample energy score. When $N\tau^\ast_N\to c^\star$, the selected posterior converges to a law that does not depend on $N$, so its credible sets do not shrink as $N$ grows. At this scale the prior is not dominated by the likelihood, and $c^\star$ and the gain depend on it. For a nonlinear model the sign of $\zeta$ is not decided by the misfit alone, because residual-weighted second-order sensitivities enter it.

Theorem~\ref{thm:informal-insample} concerns exact scores. On a finite ladder that contains $\tau=1$, the minimizer over the ladder has the same limit when $N$ times one of its rungs tends to $c^\star$. The adaptive ladder of Algorithm~1 is expected to be coarse at this scale, and the guaranteed limiting gain is then that of its best rung rather than that of $c^\star$ (Remark~\ref{rem:ladder} in Appendix~\ref{app:insample-selector}). Theorem~\ref{thm:alg-guarantee} treats the Monte Carlo error at a fixed sample size.

The gain carries over to new data on the same design that reproduce the misfit (Theorem~\ref{thm:newtraj} in Appendix~\ref{app:insample-selector}). Under the conditions of that theorem, the misfit is reproduced, almost surely, in two cases: a deterministic discrepancy, when the new trajectory has the same input and the same initial state, and an independent panel of the same kind, when the fitted data form a panel of a growing number of independent units with identically distributed latent paths. For a stochastic latent path the in-sample residual of the best fit is, on average, no larger than its residual on a new path, and the gain need not carry over.

In Section~4.1 the fitted trajectories have $N=122$ scalar observations for Lotka--Volterra and $N=214$ for FitzHugh--Nagumo. The selected temperatures are consistent with the scale $1/N$: $N\widehat\tau^\ast$ lies between about $0.1$ and $5.6$ in the fixed-noise Lotka--Volterra runs of Supplementary Table~\ref{tab:lv-estimated-sigma} and is about $0.74$ in the FitzHugh--Nagumo run. In the FitzHugh--Nagumo fits the standard posterior of $b$ concentrates at the upper bound of its prior, so the interior conditions of parts (iii) and (iv) of Theorem~\ref{thm:informal-insample} and of Theorem~\ref{thm:fixed-tau-nonlinear} fail there, while parts (i) and (ii) need no interior condition. The latent path of the Lotka--Volterra experiment is stochastic, so its gains are in-sample statements.


\webappendix{General results for ODE models}\label{app:ode-general}
This appendix proves Corollary~\ref{cor:ode-latent}, the formal version of Theorem~\ref{thm:informal-ode}, for a deterministic mean model, and gives its version for the risk averaged over training samples (Remark~\ref{rem:averaged-risk}). It rests on Proposition~\ref{prop:latent-criterion} and Corollary~\ref{cor:noise-floor} and uses the notation of Appendix~\ref{app:latent-criterion}. It then drops the Laplace-type form (L) for nonlinear solution maps (Appendix~\ref{app:nonlinear-fixed}) and states the scope of the results (Remark~\ref{rem:latent-vs-dichotomy}). The only external fact that Corollary~\ref{cor:ode-latent} uses is the characteristic-function representation of the energy distance (Lemma~\ref{lem:ed-fourier}). The later results also use classical Laplace expansions \citep{kassValidityPosteriorExpansions1990} and the differentiable dependence of ODE solutions on parameters \citep{teschlOrdinaryDifferentialEquations2012}.

\subsection{Tempering just below one for a deterministic mean model}
Corollary~\ref{cor:ode-latent} applies Proposition~\ref{prop:latent-criterion} along the temperature path, through the reduction of Corollary~\ref{cor:noise-floor}(i). When $\kappa=0$, Corollary~\ref{cor:noise-floor}(ii) needs $\bm\Delta_1=\bm 0$. At $\tau=1$, $\bm\Delta_1$ is the matrix $\bm\Delta_N$ of (L) below, which hypothesis (C) makes nonzero for all large $N$, so the corollary obtains the sign from the limit in its part (i). The corollary assumes the Laplace-type form (L) and does not prove it. The form is needed exactly at each $N$, whereas a Bernstein-von Mises theorem, which we do not have for the power posterior of a single dependent trajectory, would give it only as $N\to\infty$, and a non-flat prior would make the tempered mean move with $\tau$.

\begin{corollary}[Deterministic mean model: tempering just below one helps for all large samples]\label{cor:ode-latent}
Fix $D\ge1$, $\tau_{\min}\in(0,1)$ and an integer $N_0\ge1$.  Let the scored observation vector be $\rvy=\rvx+\bm e\in\mathbb R^D$ as in Corollary~\ref{cor:noise-floor}, independent of the $N$ training observations, with $\kappa=\sigma_e^2-\sigma_w^2\ge0$ and $\rvx'=\rvx+\bm e_2$ as there.  For each training sample size $N\ge N_0$ let $Q_{N,\tau}$ be the tempered posterior predictive of $\rvy$ and $R_N(\tau)=\mathbb E_{\rvy\sim P_0}\operatorname{ES}(Q_{N,\tau},\rvy)$, and assume:
\begin{enumerate}
\item[\textup{(L)}] \emph{(Laplace-type form)} for every $\tau\in[\tau_{\min},1]$, $Q_{N,\tau}=N_D(\vm_N,\sigma_w^2\mI_D+\bm\Delta_N/\tau)$, with $\vm_N\in\mathbb R^D$ and positive semidefinite $\bm\Delta_N$ not depending on $\tau$;
\item[\textup{(C)}] \emph{(convergence)} $\vm_N\to\vm$ and $N\bm\Delta_N\to\bm\Delta_\infty$ as $N\to\infty$, with $\bm\Delta_\infty\neq\bm 0$ positive semidefinite;
\item[\textup{(V)}] \emph{(unexplained variability)} $\kappa>0$, or $\mathbb P(\rvx\neq\vm)>0$.
\end{enumerate}
Then, with $D_-R_N(1)=\lim_{h\downarrow0}\{R_N(1)-R_N(1-h)\}/h$ the left derivative at one,
\begin{enumerate}
\item[(i)] $N\,D_-R_N(1)\to L$ as $N\to\infty$, where
\[
L=\frac{1}{2C_D}\int_{\mathbb R^D}\bigl(\bm\xi^\top\bm\Delta_\infty\bm\xi\bigr)\,e^{-\sigma_w^2\|\bm\xi\|^2}\bigl[1-\operatorname{Re}\bigl\{e^{-i\bm\xi^\top\vm}\varphi_{\rvx'}(\bm\xi)\bigr\}\bigr]\,\|\bm\xi\|^{-(D+1)}\,d\bm\xi\in(0,\infty);
\]
\item[(ii)] consequently there is $N_1$ such that for every $N\ge N_1$ there is $\varepsilon_N>0$ with $R_N(\tau)<R_N(1)$ for all $\tau\in(1-\varepsilon_N,1)$;
\item[(iii)] for every $N\ge N_0$ and $\tau\in[\tau_{\min},1]$, $|R_N(\tau)-R_N(1)|\le c_D\,\|\bm\Delta_N\|_{\mathrm{op}}(1-\tau)/(\sigma_w\tau)$, so that $\sup_{\tau\in[\tau_{\min},1]}|R_N(\tau)-R_N(1)|=O(1/N)$.
\item[(iv)] $R_N$ is continuously differentiable on $[\tau_{\min},1]$, with one-sided derivatives at the end points, and $\sup_{\tau\in[\tau_{\min},1]}|NR_N'(\tau)-L/\tau^2|\to0$. Consequently $\sup_{\tau\in[\tau_{\min},1]}|N\{R_N(1)-R_N(\tau)\}-L(1/\tau-1)|\to0$, and there is $N_2$ such that $R_N'(\tau)\ge L/(2N)$ for every $N\ge N_2$ and $\tau\in[\tau_{\min},1]$. For such $N$, $R_N$ is strictly increasing on $[\tau_{\min},1]$, and on any finite ladder contained in $[\tau_{\min},1]$ the smallest temperature has the smallest risk.
\end{enumerate}
The dimension $D$ of the scored vector is held fixed as $N$ grows.
\end{corollary}
\noindent The scored vector may be, for instance, a fixed design of time points and states scored jointly, a held-out block or a fresh replicate, provided it is independent of the training sample. Part (iv) places the minimizer of $R_N$ over $[\tau_{\min},1]$ at $\tau_{\min}$ for all large $N$, and Appendix~\ref{app:insample-selector} treats temperatures of order $1/N$, for the in-sample objective and for a new trajectory on the same design, not for $R_N$.  The quantities $\vm_N$ and $\bm\Delta_N$ are computed from the realized training sample, so (C) is a condition on that realization, and $N_1$ and $\varepsilon_N$ in (ii), and $N_2$ in (iv), depend on it.  If (C) holds only in probability, with constant limits, the same argument along almost surely convergent subsequences gives (i) in probability, so that $D_-R_N(1)>0$ with probability tending to one, and the supremum in (iii) is $O_P(1/N)$.  \forestgreen{Assumption (L) holds at every $N$ when, under the Gaussian working likelihood with fixed variance $\sigma_w^2$, the observation function applied to the ODE solution is affine in the parameters at every training and scored time point, the parameter space is all of $\mathbb R^P$, the prior is flat on it and the posterior is proper.  If these hold only approximately, for instance with a flat prior on a bounded box, so does (L).  For a nonlinear solution map the tempered predictive mean also moves with $\tau$, through the curvature of the solution map and the prior, at the same order $1/N$ as the covariance. Theorem~\ref{thm:fixed-tau-nonlinear} and Corollary~\ref{cor:nonlinear-sign} in Appendix~\ref{app:nonlinear-fixed} drop (L) for such maps. The mean shift then adds the term $-\bm\gamma^\top\bm d$ to the limit in (i), and that term can reverse its sign.}

\begin{proof}[Proof of Corollary~\ref{cor:ode-latent}]
Let $G_N(\tau)=\mathbb E_{\rvy\sim P_0}\operatorname{ES}\{N_D(\vm_N,\sigma_w^2\mI_D+\bm\Delta_N/\tau),\rvy\}$ for $\tau>0$; by (L), $R_N=G_N$ on $[\tau_{\min},1]$, so $D_-R_N(1)=G_N'(1)$ whenever the latter exists.  By Corollary~\ref{cor:noise-floor}(i), $P_0$ is the law of $\rvx'+\bm e_1$ with $\bm e_1\sim N_D(\bm 0,\sigma_w^2\mI_D)$, so $\widehat p(\bm\xi)=\varphi_{\rvx'}(\bm\xi)e^{-\sigma_w^2\|\bm\xi\|^2/2}$ and $|\widehat p(\bm\xi)|\le e^{-\sigma_w^2\|\bm\xi\|^2/2}$.  By (C), $\bm\Delta_N\neq\bm 0$ for all large $N$; we consider only such $N$ in (i) and (ii).

(i) Writing $\bm\Delta_N/\tau=\bm\Delta_N+(1/\tau-1)\bm\Delta_N$ gives $G_N(\tau)=R^{(N)}(1/\tau-1)$, where $R^{(N)}$ is the function $R$ of Proposition~\ref{prop:latent-criterion} with $\sigma^2=\sigma_w^2$, latent vector $\rvx'$, $\vm=\vm_N$ and $\bm\Delta_1=\bm\Delta'=\bm\Delta_N$.  As $1/\tau-1$ is differentiable with derivative $-1$ at $\tau=1$ and lies in $(-\varepsilon_0,\varepsilon_0)$ near $\tau=1$, the chain rule and \eqref{eq:latent-derivative} give
\begin{multline*}
N\,G_N'(1)=\frac{1}{2C_D}\int_{\mathbb R^D}\bigl(\bm\xi^\top N\bm\Delta_N\bm\xi\bigr)\,e^{-\sigma_w^2\|\bm\xi\|^2-\frac12\bm\xi^\top\bm\Delta_N\bm\xi}\\
\times\Bigl[e^{-\frac12\bm\xi^\top\bm\Delta_N\bm\xi}-\operatorname{Re}\bigl\{e^{-i\bm\xi^\top\vm_N}\varphi_{\rvx'}(\bm\xi)\bigr\}\Bigr]\,\|\bm\xi\|^{-(D+1)}\,d\bm\xi .
\end{multline*}
For each $\bm\xi\neq\bm 0$ the integrand converges to that of $L$, because $N\bm\Delta_N\to\bm\Delta_\infty$, $\bm\Delta_N\to\bm 0$ and $\vm_N\to\vm$.  A convergent sequence is bounded, so $K=\sup_N\|N\bm\Delta_N\|_{\mathrm{op}}<\infty$, and since the bracket has modulus at most $2$, the integrands are dominated by $2K\|\bm\xi\|^{1-D}e^{-\sigma_w^2\|\bm\xi\|^2}$, integrable on $\mathbb R^D$ by the polar-coordinate computation of Step 3 of the proof of Proposition~\ref{prop:latent-criterion}.  Dominated convergence gives $N\,G_N'(1)\to L$, and $L<\infty$ by the same bound.

For $L>0$: the bracket $1-\operatorname{Re}\{e^{-i\bm\xi^\top\vm}\varphi_{\rvx'}(\bm\xi)\}$ is the bracket of Proposition~\ref{prop:latent-criterion}(b) for the latent vector $\rvx'$, which is nonnegative and positive on a nonempty open set unless $\rvx'=\vm$ almost surely.  Under (V) that exception cannot occur: if $\kappa>0$ then $\rvx'$ has a nondegenerate Gaussian component and $\mathbb P(\rvx'=\vm)=0$, and if $\kappa=0$ then $\rvx'=\rvx$.  \forestgreen{The matrix $\bm\Delta_\infty$ may be rank-deficient, but $\bm\Delta_\infty\neq\bm 0$ by (C), so $\ker\bm\Delta_\infty$ is a proper linear subspace and hence Lebesgue-null.  Since $\bm\xi^\top\bm\Delta_\infty\bm\xi=\|\bm\Delta_\infty^{1/2}\bm\xi\|^2>0$ outside it, the integrand of $L$ is nonnegative everywhere and positive on the nonempty open set where the bracket is positive, minus a null set, which has positive Lebesgue measure; hence $L>0$.}

(ii) By (i) there is $N_1$ with $D_-R_N(1)=G_N'(1)>0$ for $N\ge N_1$, and, for such $N$, the definition of the left derivative gives $\varepsilon_N$.

(iii) Fix $N\ge N_0$; if $\bm\Delta_N=\bm 0$ there is nothing to prove.  For $\tau\in[\tau_{\min}/2,2]$ let $\widehat q_\tau(\bm\xi)=\exp(i\bm\xi^\top\vm_N-\tfrac12\sigma_w^2\|\bm\xi\|^2-\tfrac1{2\tau}\bm\xi^\top\bm\Delta_N\bm\xi)$.  Then $\partial_\tau\widehat q_\tau=(2\tau^2)^{-1}(\bm\xi^\top\bm\Delta_N\bm\xi)\,\widehat q_\tau$, $|\widehat q_\tau|\le e^{-\sigma_w^2\|\bm\xi\|^2/2}$ and $|\widehat p|\le e^{-\sigma_w^2\|\bm\xi\|^2/2}$, so
\[
\bigl|\partial_\tau|\widehat q_\tau-\widehat p|^2\bigr|
\le\tau^{-2}\bigl(\bm\xi^\top\bm\Delta_N\bm\xi\bigr)|\widehat q_\tau|\bigl(|\widehat q_\tau|+|\widehat p|\bigr)
\le2\tau^{-2}\|\bm\Delta_N\|_{\mathrm{op}}\|\bm\xi\|^2e^{-\sigma_w^2\|\bm\xi\|^2} .
\]
As in Step 3 of the proof of Proposition~\ref{prop:latent-criterion}, dominated convergence (with the bound at $\tau=\tau_{\min}/2$ as a dominating function) shows that $G_N$ is continuously differentiable on $(\tau_{\min}/2,2)$, and integrating the bound against $(2C_D)^{-1}\|\bm\xi\|^{-(D+1)}$ in polar coordinates,
\[
|G_N'(\tau)|\le\frac{\|\bm\Delta_N\|_{\mathrm{op}}}{C_D\,\tau^2}\,|\mathbb S^{D-1}|\int_0^\infty e^{-\sigma_w^2r^2}\,dr
=\frac{\|\bm\Delta_N\|_{\mathrm{op}}}{\tau^2}\,\frac{\Gamma\{(D+1)/2\}}{\pi^{(D+1)/2}}\,\frac{2\pi^{D/2}}{\Gamma(D/2)}\,\frac{\sqrt\pi}{2\sigma_w}
=\frac{c_D\,\|\bm\Delta_N\|_{\mathrm{op}}}{\sigma_w\,\tau^2}.
\]
By the fundamental theorem of calculus, for $\tau\in[\tau_{\min},1]$, $|R_N(\tau)-R_N(1)|=|G_N(\tau)-G_N(1)|\le\int_\tau^1c_D\|\bm\Delta_N\|_{\mathrm{op}}\sigma_w^{-1}t^{-2}\,dt=c_D\|\bm\Delta_N\|_{\mathrm{op}}(1-\tau)/(\sigma_w\tau)$.  By (C), $\|\bm\Delta_N\|_{\mathrm{op}}\le K/N$, so the supremum over $[\tau_{\min},1]$ is at most $c_DK(1-\tau_{\min})/(\sigma_w\tau_{\min}N)=O(1/N)$.

(iv) Let $\widehat q_\tau$ be as in the proof of (iii). Since $\kappa\ge0$, $\widehat p(\bm\xi)=\varphi_{\rvx'}(\bm\xi)e^{-\sigma_w^2\|\bm\xi\|^2/2}$, and with $a_N(\bm\xi)=\bm\xi^\top\bm\Delta_N\bm\xi$,
\[
\partial_\tau|\widehat q_\tau-\widehat p|^2=\tau^{-2}a_N(\bm\xi)\,e^{-\sigma_w^2\|\bm\xi\|^2-a_N(\bm\xi)/(2\tau)}\bigl[e^{-a_N(\bm\xi)/(2\tau)}-\operatorname{Re}\{e^{-i\bm\xi^\top\vm_N}\varphi_{\rvx'}(\bm\xi)\}\bigr].
\]
So $\tau^2NG_N'(\tau)=(2C_D)^{-1}\int k_N(\tau,\bm\xi)\,d\bm\xi$, with $k_N(\tau,\bm\xi)=(\bm\xi^\top N\bm\Delta_N\bm\xi)e^{-\sigma_w^2\|\bm\xi\|^2}B_N(\tau,\bm\xi)\|\bm\xi\|^{-(D+1)}$ and $B_N(\tau,\bm\xi)=e^{-a_N/(2\tau)}[e^{-a_N/(2\tau)}-\operatorname{Re}\{e^{-i\bm\xi^\top\vm_N}\varphi_{\rvx'}(\bm\xi)\}]$, while $L=(2C_D)^{-1}\int k(\bm\xi)\,d\bm\xi$, where $k$ is the integrand in the definition of $L$, with bracket $B(\bm\xi)=1-\operatorname{Re}\{e^{-i\bm\xi^\top\vm}\varphi_{\rvx'}(\bm\xi)\}$. Since $|1-e^{-t}|\le t$ for $t\ge0$ and $|e^{-i\bm\xi^\top\vm_N}-e^{-i\bm\xi^\top\vm}|\le\|\bm\xi\|\|\vm_N-\vm\|$, for $\tau\in[\tau_{\min},1]$
\[
|B_N(\tau,\bm\xi)-B(\bm\xi)|\le\min\Bigl\{4,\ \tfrac{3}{2\tau_{\min}}\|\bm\Delta_N\|_{\mathrm{op}}\|\bm\xi\|^2+\|\bm\xi\|\|\vm_N-\vm\|\Bigr\},
\]
and $|B_N|\le2$. Therefore $\sup_{\tau\in[\tau_{\min},1]}|k_N(\tau,\bm\xi)-k(\bm\xi)|$ is at most $\|\bm\xi\|^{1-D}e^{-\sigma_w^2\|\bm\xi\|^2}$ times $2\|N\bm\Delta_N-\bm\Delta_\infty\|_{\mathrm{op}}+\|\bm\Delta_\infty\|_{\mathrm{op}}\min\{4,\frac{3}{2\tau_{\min}}\|\bm\Delta_N\|_{\mathrm{op}}\|\bm\xi\|^2+\|\bm\xi\|\|\vm_N-\vm\|\}$. By (C) this tends to zero for every $\bm\xi\neq\bm 0$, and it is dominated by $(2K'+4\|\bm\Delta_\infty\|_{\mathrm{op}})\|\bm\xi\|^{1-D}e^{-\sigma_w^2\|\bm\xi\|^2}$, with $K'=\sup_N\|N\bm\Delta_N-\bm\Delta_\infty\|_{\mathrm{op}}<\infty$, which is integrable. By dominated convergence, $\sup_{\tau\in[\tau_{\min},1]}|NG_N'(\tau)-L/\tau^2|\le\tau_{\min}^{-2}(2C_D)^{-1}\int\sup_\tau|k_N(\tau,\cdot)-k|\,d\bm\xi\to0$. As $R_N=G_N$ on $[\tau_{\min},1]$, this is the first claim. Integrating $NR_N'$ over $[\tau,1]$, with $\int_\tau^1t^{-2}\,dt=1/\tau-1$, gives the second. By (i), $L>0$, so there is $N_2$ with $NR_N'(\tau)\ge L/\tau^2-L/2\ge L/2$ on $[\tau_{\min},1]$ for $N\ge N_2$, and the mean value theorem gives the monotonicity.
\end{proof}

\begin{remark}[Comparison with the log score]\label{rem:watanabe}
For a regular model with $d_{\mathrm W}$ parameters fitted to $n$ independent observations from a law outside the model, \citet[Theorem~1]{watanabeEquationsStatesStatistical2010} gives the expected Bayes generalization loss under the likelihood power $\beta_{\mathrm W}$ as $S+(\lambda_{\mathrm W}-\nu_{\mathrm W})/(n\beta_{\mathrm W})+\nu_{\mathrm W}/n+o(1/n)$, with $\lambda_{\mathrm W}=d_{\mathrm W}/2$ and $\nu_{\mathrm W}=\operatorname{tr}(\bm I_{\mathrm W}\bm J_{\mathrm W}^{-1})/2$. Here $S$ is the expected log loss at the pseudo-true parameter, and $\bm I_{\mathrm W}$ and $\bm J_{\mathrm W}$ are the covariance of the score and the expected negative Hessian of the log-likelihood there. The log-score risk at $\beta_{\mathrm W}$ minus that at $\beta_{\mathrm W}=1$ is therefore $(\lambda_{\mathrm W}-\nu_{\mathrm W})(1/\beta_{\mathrm W}-1)/n+o(1/n)$. Corollary~\ref{cor:ode-latent}(iv) has the same form for the energy score, with $L$ in place of $\nu_{\mathrm W}-\lambda_{\mathrm W}$. Both rest on the inflation of the posterior covariance by $1/\tau$, and on a first-order response of the risk that is linear in the predictive covariance. Corollary~\ref{cor:ode-latent}(iv) is, in addition, uniform on $[\tau_{\min},1]$ and controls the derivative, which gives monotonicity on the whole range. In the regular log-score setting the posterior mean moves with $\beta_{\mathrm W}$ at order $1/n$ without changing the term of order $1/n$, because the log-score risk is stationary at the pseudo-true parameter when the scored vector has the training law. In the setting of Corollary~\ref{cor:ode-latent}, where the scored vector need not have the training law, a mean shift of order $1/N$ can enter the energy-score risk at order $1/N$ (Theorem~\ref{thm:fixed-tau-nonlinear}), which is why (L) fixes the mean. At fixed training data, \citet[Proposition~6]{zhangColdPosteriorEffect2024} give an exact identity for the derivative of the expected log loss in the temperature.
\end{remark}

\begin{remark}[The risk averaged over training samples]\label{rem:averaged-risk}
Corollary~\ref{cor:ode-latent} holds for each training sample that satisfies its hypotheses, and it carries over to the risk averaged over training samples. Let the training sample be random and independent of $\rvy$, with $\vm_N$ and $\bm\Delta_N$ measurable functions of it. Suppose that (L) holds for every sample and every $N\ge N_0$, that (C) holds almost surely with non-random limits $\vm$ and $\bm\Delta_\infty$, that (V) holds for this $\vm$, and that the sequence $N\|\bm\Delta_N\|_{\mathrm{op}}$, $N\ge N_0$, is uniformly integrable. By part (iii) and this condition, the averaged gain $\bar g_N(\tau)=\mathbb E\{R_N(1)-R_N(\tau)\}$ is finite for $\tau\in[\tau_{\min},1]$. Then $\sup_{\tau\in[\tau_{\min},1]}|N\bar g_N(\tau)-L(1/\tau-1)|\to0$, and there is $N_3$, which does not depend on the sample, such that for every $N\ge N_3$ the function $\bar g_N$ is strictly decreasing on $[\tau_{\min},1]$, and hence positive on $[\tau_{\min},1)$. If $\mathbb E R_N(1)<\infty$, the averaged risk $\mathbb E R_N$ is therefore strictly increasing on $[\tau_{\min},1]$ for $N\ge N_3$.

For the proof, let $\delta_N$ be $\tau_{\min}^{-2}(2C_D)^{-1}$ times the integral of the bound on $\sup_\tau|k_N(\tau,\bm\xi)-k(\bm\xi)|$ in the proof of (iv), a measurable function of the sample. That proof gives $|NR_N'(\tau)-L/\tau^2|\le\delta_N$ on $[\tau_{\min},1]$, and $\delta_N\to0$ along every sample for which (C) holds. As the minimum in that bound is at most $4$, the polar-coordinate integral of the proof of (iii) gives $\delta_N\le c_D(N\|\bm\Delta_N\|_{\mathrm{op}}+3\|\bm\Delta_\infty\|_{\mathrm{op}})/(\sigma_w\tau_{\min}^2)$, so $\delta_N$ is uniformly integrable and Vitali's convergence theorem gives $\mathbb E\delta_N\to0$. For $\tau_{\min}\le s<t\le1$, the mean value theorem gives $|N\{R_N(1)-R_N(s)\}-L(1/s-1)|\le\delta_N$ and, since $NR_N'(u)\ge L/u^2-\delta_N\ge L-\delta_N$, also $N\{R_N(t)-R_N(s)\}\ge(L-\delta_N)(t-s)$. Taking expectations gives the limit and $N\{\bar g_N(s)-\bar g_N(t)\}\ge(L-\mathbb E\delta_N)(t-s)$, which is positive for all large $N$ because $L>0$ by (i).

The averaged gain is thus $L(1/\tau-1)/N+o(1/N)$, uniformly in $\tau$, which has the form of the expansion of \citet[Theorem~1]{watanabeEquationsStatesStatistical2010} in Remark~\ref{rem:watanabe}, also averaged over training samples. In the affine case described after Corollary~\ref{cor:ode-latent}, with a fixed design, $\bm\Delta_N$ does not depend on the observed values, so under (C) the sequence $N\|\bm\Delta_N\|_{\mathrm{op}}$ is non-random and bounded, hence uniformly integrable.
\end{remark}

\subsection{Nonlinear solution maps without the Laplace-type form}\label{app:nonlinear-fixed}
Corollary~\ref{cor:ode-latent} assumes the Laplace-type form (L). This part drops it for a nonlinear solution map. The training data $\vy_1,\dots,\vy_N$ are fitted with a Gaussian working likelihood of fixed variance $\sigma_w^2$ and noise-free model values $\bm f_n(\vtheta)$, and
\[
A_N(\vtheta)=\frac1N\sum_{n=1}^N\|\vy_n-\bm f_n(\vtheta)\|^2
\]
is the mean squared residual. With $s=2\sigma_w^2$ and $\pi_{c,N}(d\vtheta)\propto\pi(\vtheta)\exp\{-cA_N(\vtheta)/s\}\,d\vtheta$, the power posterior at temperature $\tau$ is $\pi_{N\tau,N}$. We write $\mathbb E_{c,N}$ and $\operatorname{Cov}_{c,N}$ for expectation and covariance under $\pi_{c,N}$; for a complex $F$ and a real $G$, $\operatorname{Cov}(F,G)=\mathbb E\{(F-\mathbb EF)(G-\mathbb EG)\}$. The scored vector $\rvy=\rvx+\bm e\in\mathbb R^D$ is as in Corollary~\ref{cor:ode-latent}, independent of the training data, and $\bm g(\vtheta)$ is its noise-free model mean, so the tempered predictive is the mixture $Q_{N,\tau}=\int N_D\{\bm g(\vtheta),\sigma_w^2\mI_D\}\,\pi_{N\tau,N}(d\vtheta)$, and $R_N(\tau)=\mathbb E_{\rvy\sim P_0}\operatorname{ES}(Q_{N,\tau},\rvy)$. For a mean $\vmu$ and a covariance $\bm\Sigma\succeq\bm 0$, let $\mathcal R(\vmu,\bm\Sigma)=\mathbb E_{\rvy\sim P_0}\operatorname{ES}\{N_D(\vmu,\bm\Sigma),\rvy\}$. Assume:
\begin{enumerate}
\item[\textup{(N1)}] $\Theta\subset\mathbb R^P$ is compact and $\pi$ is a bounded probability density on $\Theta$. Moreover, $\sup_\Theta|A_N-A|\to0$ for a continuous $A$ with a unique minimizer $\vtheta^\star$ in the interior of $\Theta$, $A$ is twice continuously differentiable near $\vtheta^\star$ with $\bm H=\nabla^2A(\vtheta^\star)\succ\bm 0$, and $\pi$ is continuous at $\vtheta^\star$ with $\pi(\vtheta^\star)>0$;
\item[\textup{(N2)}] $\bm g$ is continuous on $\Theta$ and twice continuously differentiable near $\vtheta^\star$, with Jacobian $\bm J\neq\bm 0$ at $\vtheta^\star$;
\item[\textup{(N3)}] there is $\delta_0>0$ with $\bar B_{\delta_0}(\vtheta^\star)\subset\operatorname{int}\Theta$ such that $A$ and every $A_N$ are three times continuously differentiable on an open set containing $\bar B_{\delta_0}(\vtheta^\star)$, $\nabla^2A_N\to\nabla^2A$ and $\nabla^3A_N\to\nabla^3A$ uniformly on $\bar B_{\delta_0}(\vtheta^\star)$, and $\pi$ and $\bm g$ are, respectively, once and twice continuously differentiable on such an open set.
\end{enumerate}
We write \textup{(N3$'$)} for \textup{(N3)} with ``twice'' in place of ``three times'' for $A$ and $A_N$, with only $\nabla^2A_N\to\nabla^2A$ required, and with no differentiability of $\pi$. Let $\vm=\bm g(\vtheta^\star)$, $\bm V=s\bm H^{-1}$, $\bm T=\nabla^3A(\vtheta^\star)$ and $\bm\Delta_\infty=\bm J\bm V\bm J^\top$. The Laplace drifts of the posterior mean and of the predictive mean \citep[eq.~(2.6) and Theorem~4]{kassValidityPosteriorExpansions1990} are
\[
\bm b=\bm V\nabla\log\pi(\vtheta^\star)-(2s)^{-1}\bm V\bm T[\bm V],\qquad\bm d=\bm J\bm b+\tfrac12\nabla^2\bm g(\vtheta^\star)[\bm V],
\]
with $\bm T[\bm V]_j=\sum_{k,l}T_{jkl}V_{kl}$ and $\nabla^2\bm g[\bm V]_i=\operatorname{tr}(\nabla^2g_i\bm V)$; this $\bm b$ is unrelated to the vector $\bm b$ of Proposition~\ref{prop:latent-criterion}(c). Finally, $L$ is the constant of Corollary~\ref{cor:ode-latent}(i) with this $\vm$ and $\bm\Delta_\infty$, and $\bm\gamma=\bm\gamma_{\vm}$ is the gradient of the risk in the predictive mean at the plug-in predictive (Lemma~\ref{lem:gauss-risk-C1}(c) below).

\begin{lemma}[The energy-score risk of a Gaussian predictive]\label{lem:gauss-risk-C1}
Let $\rvy\sim P_0$ with $\mathbb E\|\rvy\|<\infty$.
\begin{enumerate}
\item[(a)] For predictive laws $Q_1$ and $Q_2$ with finite first moments and any coupling $(\rvz_1,\rvz_2)$ of them, $|\mathbb E\operatorname{ES}(Q_1,\rvy)-\mathbb E\operatorname{ES}(Q_2,\rvy)|\le2\,\mathbb E\|\rvz_1-\rvz_2\|$.
\item[(b)] $\mathcal R$ is continuously differentiable on $\mathbb R^D\times\{\bm\Sigma=\bm\Sigma^\top\succ\bm 0\}$, with $\nabla_{\vmu}\mathcal R(\vmu,\bm\Sigma)=\mathbb E\{(\rvz-\rvy)/\|\rvz-\rvy\|\}$ for $\rvz\sim N_D(\vmu,\bm\Sigma)$ independent of $\rvy$, and, for symmetric $\bm H'$, $D_{\bm\Sigma}\mathcal R(\vmu,\bm\Sigma)[\bm H']=-(2C_D)^{-1}\int(\bm\xi^\top\bm H'\bm\xi)\operatorname{Re}\{(\widehat q-\widehat p)\overline{\widehat q}\}(\bm\xi)\|\bm\xi\|^{-(D+1)}d\bm\xi$, where $\widehat q$ and $\widehat p$ are the characteristic functions of $N_D(\vmu,\bm\Sigma)$ and $P_0$.
\item[(c)] In the setting of Corollary~\ref{cor:ode-latent} with $\kappa\ge0$, $D_{\bm\Sigma}\mathcal R(\vm,\sigma_w^2\mI_D)[\bm\Delta]=-L_{\vm}(\bm\Delta)$ for every positive semidefinite $\bm\Delta$, where $L_{\vm}(\bm\Delta)$ is the integral that defines $L$ in Corollary~\ref{cor:ode-latent}(i), with $\bm\Delta$ in place of $\bm\Delta_\infty$. Moreover, $\nabla_{\vmu}\mathcal R(\vm,\sigma_w^2\mI_D)=\bm\gamma_{\vm}=\mathbb E\{(\rvz-\rvy)/\|\rvz-\rvy\|\}$ for $\rvz\sim N_D(\vm,\sigma_w^2\mI_D)$ independent of $\rvy$, $\|\bm\gamma_{\vm}\|\le1$, and $\bm\gamma_{\vm}=\bm 0$ if the law of $\rvx-\vm$ is symmetric about $\bm 0$.
\end{enumerate}
\end{lemma}

\begin{proof}
(a) For fixed $\vy$, the triangle inequality, applied with an independent copy of the coupling to the second term of the score, gives $|\operatorname{ES}(Q_1,\vy)-\operatorname{ES}(Q_2,\vy)|\le2\mathbb E\|\rvz_1-\rvz_2\|$. Integrating over $\vy$ is allowed because both risks are finite, by~\eqref{eq:energy-projection}. (b) The map $\vmu\mapsto\|\vmu+\bm\Sigma^{1/2}\rvg-\rvy\|$, with $\rvg\sim N_D(\bm 0,\mI_D)$ independent of $\rvy$, is $1$-Lipschitz and differentiable with probability one, so dominated convergence gives the gradient and its continuity. The derivative in $\bm\Sigma$ and its continuity follow as in Step~3 of the proof of Proposition~\ref{prop:latent-criterion}, with $|\widehat p|\le1$ and the dominating function $2\|\bm\xi\|^{1-D}e^{-\lambda_0\|\bm\xi\|^2/4}$ where $\lambda_{\min}(\bm\Sigma)\ge\lambda_0/2$. (c) With $\widehat p=\varphi_{\rvx'}e^{-\sigma_w^2\|\bm\xi\|^2/2}$ from Corollary~\ref{cor:noise-floor}(i), part (b) at $(\vm,\sigma_w^2\mI_D)$ gives the first claim. If $\rvx-\vm$ is symmetric about $\bm 0$, so is $\rvz-\rvy=(\rvz-\vm)-(\rvy-\vm)$ in the representation of Corollary~\ref{cor:noise-floor}(i), and $\bm\gamma_{\vm}=\bm 0$ because $\vu\mapsto\vu/\|\vu\|$ is odd.
\end{proof}

\begin{lemma}[Laplace expansion along the tempered family]\label{lem:moving-laplace}
Assume \textup{(N1)} and \textup{(N3$'$)}. There is $N_0$ such that, for $N\ge N_0$, $A_N$ has a unique minimizer $\widehat\vtheta_N$ on $\Theta$; moreover $\widehat\vtheta_N$ is interior and $\widehat\vtheta_N\to\vtheta^\star$. Let $\vu=\vtheta-\widehat\vtheta_N$ with $\vtheta\sim\pi_{c,N}$.
\begin{enumerate}
\item[(a)] For every $k\ge0$ there are $K_k<\infty$ and $c_k>0$ with $c^{k/2}\mathbb E_{c,N}\|\vu\|^k\le K_k$ for all $N\ge N_0$ and $c\ge c_k$.
\item[(b)] Along every sequence $(N_j,c_j)$ with $N_j\to\infty$ and $c_j\to\infty$, $c_j^{1/2}\mathbb E\vu\to\bm 0$, $c_j\mathbb E\vu\vu^\top\to\bm V$ and $c_j^2\mathbb E\vu^{\otimes4}\to\mathbb E\bm h^{\otimes4}$ with $\bm h\sim N_P(\bm 0,\bm V)$, the expectations being under $\pi_{c_j,N_j}$.
\item[(c)] If \textup{(N3)} holds, then along every such sequence $c_j\mathbb E\vu\to\bm b$, and, for every bounded measurable $F:\Theta\to\mathbb C$ that is twice continuously differentiable on an open set containing $\bar B_{\delta_0}(\vtheta^\star)$,
\[
\frac{c_j^2}{s}\operatorname{Cov}_{c_j,N_j}(F,A_{N_j})\to\nabla F(\vtheta^\star)^\top\bm b+\tfrac12\operatorname{tr}\{\nabla^2F(\vtheta^\star)\bm V\}.
\]
\item[(d)] If \textup{(N3)} holds, there are $K<\infty$, $\bar c$ and $\bar N$ such that, for all $N\ge\bar N$, $c\ge\bar c$, unit vectors $\bm v\in\mathbb R^P$ and all $F$ as in (c), $c\|\mathbb E_{c,N}\vu\|\le K$, $c^2|\mathbb E_{c,N}(\bm v^\top\vu)^3|\le K$ and $(c^2/s)|\operatorname{Cov}_{c,N}(F,A_N)|\le K(\|\nabla F\|_{\delta_0}+\|\nabla^2F\|_{\delta_0}+\sup_\Theta|F-F(\widehat\vtheta_N)|)$, where $\|\cdot\|_{\delta_0}$ is the supremum over $\bar B_{\delta_0}(\vtheta^\star)$ of the Euclidean or operator norm.
\end{enumerate}
\end{lemma}

\begin{proof}[Proof sketch]
Parts (a) and (b), the first limit in (c) and the first two bounds in (d) are classical Laplace expansions of posterior moments, which \citet[Section~2, Theorems~1 and~4 and eq.~(2.6)]{kassValidityPosteriorExpansions1990} prove for a data-dependent sequence of functions, with constants uniform in the index, under more derivatives than (N3$'$) and (N3) ask for. The same argument goes through under these conditions, with constants free of $N$ for all large $N$. Uniform convergence and the uniqueness of $\vtheta^\star$ keep $A_N$ above $A_N(\vtheta^\star)$ by a fixed margin off a fixed ball, so $\widehat\vtheta_N$ lies in the ball, is unique and interior by the uniform convergence of $\nabla^2A_N$, and tends to $\vtheta^\star$. On the ball, $\Delta A_N(\vu)=A_N(\widehat\vtheta_N+\vu)-A_N(\widehat\vtheta_N)$ lies between $\lambda\|\vu\|^2/4$ and $\Lambda\|\vu\|^2/2$, with $\lambda=\lambda_{\min}(\bm H)$ and $\Lambda$ a bound on $\|\nabla^2A_N\|_{\mathrm{op}}$ there. So the mass off the ball is smaller than any power of $1/c$, and after the substitution $\bm h=c^{1/2}\vu$ dominated convergence gives (a) and (b). Under (N3), third-order expansions of $\Delta A_N$ and first-order expansions of $\pi$ give, for odd $k$, $c^{(k+1)/2}\mathbb E[\vu^{\otimes k}]\to\mathbb E[\bm h^{\otimes k}\{\nabla\log\pi(\vtheta^\star)^\top\bm h-\bm T[\bm h,\bm h,\bm h]/(6s)\}]$ with $\bm h\sim N_P(\bm 0,\bm V)$, which by Isserlis' theorem is $\bm b$ for $k=1$ and an explicit array $\bm t$ for $k=3$. For the covariance form, $\operatorname{Cov}(F,A_N)=\operatorname{Cov}(F-F(\widehat\vtheta_N),\Delta A_N)$, with $F$ expanded to second order. Using $\bm V\bm H=s\mI_P$, the linear part of $c^2\operatorname{Cov}(F,A_N)$ tends to $s\nabla F^\top\bm b$, because $c^2\{\mathbb E[\vu\Delta A_N]-\mathbb E[\vu]\mathbb E[\Delta A_N]\}\to\frac12\sum_{k,l}H_{kl}t_{jkl}+\frac16\mathbb E[\bm h\,\bm T[\bm h,\bm h,\bm h]]-\frac12sP\bm b=s\bm b$, and the quadratic part contributes $\frac s2\operatorname{tr}\{\nabla^2F(\vtheta^\star)\bm V\}$ by Isserlis' identity. The remainders and tails are $o(c^{-2})$, with constants that give the third bound in (d), and dividing by $s$ gives (c).
\end{proof}

\begin{lemma}[A mixture predictive and its moment-matched Gaussian]\label{lem:mixture-gauss}
Let $\bm W$ be a random vector in $\mathbb R^D$ with $\mathbb E\|\bm W\|^4<\infty$, mean $\vmu$ and covariance $\bm\Gamma$, let $Q$ be the law of $\bm W+\sigma_w\bm\zeta$ with $\bm\zeta\sim N_D(\bm 0,\mI_D)$ independent of $\bm W$, and let $Q_G=N_D(\vmu,\sigma_w^2\mI_D+\bm\Gamma)$. For every law $P_0$ of $\rvy$ with $\mathbb E\|\rvy\|<\infty$,
\[
\bigl|\mathbb E\operatorname{ES}(Q,\rvy)-\mathbb E\operatorname{ES}(Q_G,\rvy)\bigr|\le\frac{4c_D}{\sqrt\pi}\Bigl\{\frac{k_3}{6\sigma_w^2}+\sqrt{\frac\pi2}\,\frac{\mathbb E\|\bm W-\vmu\|^4/24+\|\bm\Gamma\|_{\mathrm{op}}^2/8}{\sigma_w^3}\Bigr\},
\]
where $k_3=\sup_{\|\bm v\|=1}|\mathbb E\{\bm v^\top(\bm W-\vmu)\}^3|$.
\end{lemma}

\begin{proof}
By Lemma~\ref{lem:ed-fourier} and~\eqref{eq:energy-projection}, the difference of the risks is $(2C_D)^{-1}\int(|\widehat q-\widehat p|^2-|\widehat q_G-\widehat p|^2)\|\bm\xi\|^{-(D+1)}d\bm\xi$, and the integrand is at most $4|\widehat q-\widehat q_G|$ in modulus. With $Y=\bm\xi^\top(\bm W-\vmu)$, $|\widehat q-\widehat q_G|=e^{-\sigma_w^2\|\bm\xi\|^2/2}|\mathbb Ee^{iY}-e^{-\mathbb EY^2/2}|$, and Taylor bounds of orders three and four give $|\mathbb Ee^{iY}-e^{-\mathbb EY^2/2}|\le\frac16k_3\|\bm\xi\|^3+\|\bm\xi\|^4(\frac1{24}\mathbb E\|\bm W-\vmu\|^4+\frac18\|\bm\Gamma\|_{\mathrm{op}}^2)$. Integration in polar coordinates, with $2|\mathbb S^{D-1}|/C_D=4c_D/\sqrt\pi$, gives the bound.
\end{proof}

\begin{theorem}[Fixed temperatures for a nonlinear solution map, without (L)]\label{thm:fixed-tau-nonlinear}
Assume \textup{(N1)}, \textup{(N2)} and \textup{(N3)}, and fix $\tau_{\min}\in(0,1]$. Let $\vm_N(\tau)$ and $\bm\Gamma_N(\tau)$ be the mean and covariance of $\bm g(\vtheta)$ under $\pi_{N\tau,N}$, and let $G_N(\tau)=\mathcal R(\vm_N(\tau),\sigma_w^2\mI_D+\bm\Gamma_N(\tau))$ be the risk of the moment-matched Gaussian predictive.
\begin{enumerate}
\item[(a)] \emph{(Gaussian form up to $O(N^{-2})$.)} $\sup_{\tau\in[\tau_{\min},1]}N^2|R_N(\tau)-G_N(\tau)|$ is bounded, and the third and fourth central moments of the law of $\bm g(\vtheta)$ under $\pi_{N\tau,N}$ are $O(N^{-2})$, uniformly on $[\tau_{\min},1]$. Moreover, uniformly on $[\tau_{\min},1]$, $N\{\vm_N(\tau)-\bm g(\widehat\vtheta_N)\}\to\bm d/\tau$ and $N\bm\Gamma_N(\tau)\to\bm\Delta_\infty/\tau$, and $\bm g(\widehat\vtheta_N)\to\vm$.
\item[(b)] \emph{(The derivative.)} Let $\kappa\ge0$. For every $N\ge N_0$, $R_N$ is continuously differentiable on $(0,\infty)$, and
\[
\sup_{\tau\in[\tau_{\min},1]}\Bigl|NR_N'(\tau)-\frac{L-\bm\gamma^\top\bm d}{\tau^2}\Bigr|\to0 .
\]
Consequently $N\,D_-R_N(1)\to L-\bm\gamma^\top\bm d$, and $\sup_{\tau\in[\tau_{\min},1]}|N\{R_N(1)-R_N(\tau)\}-(L-\bm\gamma^\top\bm d)(1/\tau-1)|\to0$.
\item[(c)] \emph{(Monotonicity.)} Let $\kappa\ge0$. If $L>\bm\gamma^\top\bm d$, then for all large $N$, $R_N'(\tau)\ge(L-\bm\gamma^\top\bm d)/(2N)$ for every $\tau\in[\tau_{\min},1]$, so $R_N$ is strictly increasing on $[\tau_{\min},1]$. If $L<\bm\gamma^\top\bm d$, then for all large $N$, $R_N$ is strictly decreasing on $[\tau_{\min},1]$, so every $\tau\in[\tau_{\min},1)$ has a strictly larger risk than $\tau=1$.
\end{enumerate}
\end{theorem}

\begin{proof}
A statement that is uniform on $[\tau_{\min},1]$ is proved along sequences. If it failed, there would be $\epsilon>0$, $N_j\to\infty$ and $\tau_j\to\bar\tau\in[\tau_{\min},1]$ violating it by $\epsilon$; then $c_j=N_j\tau_j\to\infty$, and Lemma~\ref{lem:moving-laplace}(b) to (d) applies along $(N_j,c_j)$. Write $\widehat{\bm g}=\bm g(\widehat\vtheta_N)$ and $\bm J_N=\nabla\bm g(\widehat\vtheta_N)$. Near $\widehat\vtheta_N$, $\bm g(\vtheta)-\widehat{\bm g}=\bm J_N\vu+\frac12\nabla^2\bm g(\widehat\vtheta_N)[\vu,\vu]+o(\|\vu\|^2)$, and $\bm g$ is bounded on $\Theta$.

(a) By Lemma~\ref{lem:moving-laplace}(a) and (d), $\|\mathbb E\bm g(\vtheta)-\widehat{\bm g}\|=O(c^{-1})$ and $\mathbb E\|\bm g(\vtheta)-\widehat{\bm g}\|^4=O(c^{-2})$. Every unit projection $X=\bm v^\top\{\bm g(\vtheta)-\widehat{\bm g}\}$ has $\mathbb EX^3=O(c^{-2})$, by the bound of Lemma~\ref{lem:moving-laplace}(d) on third moments applied to the unit vector $\bm J_N^\top\bm v/\|\bm J_N^\top\bm v\|$ when $\bm J_N^\top\bm v\neq\bm 0$. So the third and fourth central moments of $\bm g(\vtheta)$ and $\|\bm\Gamma_N(\tau)\|_{\mathrm{op}}^2$ are $O(c^{-2})=O(N^{-2})$, uniformly on $[\tau_{\min},1]$, and Lemma~\ref{lem:mixture-gauss} bounds $N^2|R_N-G_N|$. Along sequences, Lemma~\ref{lem:moving-laplace}(b) and (c) give $c\{\mathbb E\bm g(\vtheta)-\widehat{\bm g}\}\to\bm J\bm b+\frac12\nabla^2\bm g(\vtheta^\star)[\bm V]=\bm d$ and $c\bm\Gamma_N\to\bm J\bm V\bm J^\top=\bm\Delta_\infty$. With $c=N\tau$ these are the remaining claims, and $\widehat{\bm g}\to\vm$ by continuity.

(b) \emph{A Fourier formula.} Let $F_{\bm\xi}(\vtheta)=e^{i\bm\xi^\top\bm g(\vtheta)}$ and let $\chi_\tau(\bm\xi)=\mathbb E_{N\tau,N}F_{\bm\xi}$ be the characteristic function of the mixing law. Since $\kappa\ge0$, $\widehat p=e^{-\sigma_w^2\|\bm\xi\|^2/2}\varphi_{\rvx'}$, while $Q_{N,\tau}$ has characteristic function $e^{-\sigma_w^2\|\bm\xi\|^2/2}\chi_\tau$. By Lemma~\ref{lem:ed-fourier} and~\eqref{eq:energy-projection},
\[
R_N(\tau)-R^\star=\frac1{2C_D}\int e^{-\sigma_w^2\|\bm\xi\|^2}|\chi_\tau(\bm\xi)-\varphi_{\rvx'}(\bm\xi)|^2\|\bm\xi\|^{-(D+1)}d\bm\xi .
\]
The quotient rule gives $\partial_\tau\chi_\tau=-(N/s)\operatorname{Cov}_{N\tau,N}(F_{\bm\xi},A_N)$, whose modulus is at most a constant times $\|\bm\xi\|$, and $|\chi_\tau-\varphi_{\rvx'}|\le\min\{2,C_\chi\|\bm\xi\|\}$ with $C_\chi=\sup_\Theta\|\bm g-\vm\|+\mathbb E\|\rvx'-\vm\|$. Dominated convergence, with the dominating function of Step~3 of the proof of Proposition~\ref{prop:latent-criterion}, shows that $R_N$ is continuously differentiable on $(0,\infty)$, with
\[
NR_N'(\tau)=\frac1{C_D}\int e^{-\sigma_w^2\|\bm\xi\|^2}\operatorname{Re}\Bigl\{(\chi_\tau-\varphi_{\rvx'})\,\overline{N\partial_\tau\chi_\tau}\Bigr\}\|\bm\xi\|^{-(D+1)}d\bm\xi,
\]
where, with $c=N\tau$, $N\partial_\tau\chi_\tau=-\tau^{-2}(c^2/s)\operatorname{Cov}_{c,N}(F_{\bm\xi},A_N)$.

\emph{The limit.} Along a sequence as above, Lemma~\ref{lem:moving-laplace}(c) with $F=F_{\bm\xi}$, for which $\nabla F_{\bm\xi}=iF_{\bm\xi}\nabla\bm g^\top\bm\xi$ and $\nabla^2F_{\bm\xi}=F_{\bm\xi}\{i\nabla^2(\bm\xi^\top\bm g)-\nabla\bm g^\top\bm\xi\bm\xi^\top\nabla\bm g\}$, gives
\[
\frac{c_j^2}{s}\operatorname{Cov}_{c_j,N_j}(F_{\bm\xi},A_{N_j})\to e^{i\bm\xi^\top\vm}\bigl\{i\bm\xi^\top\bm d-\tfrac12\bm\xi^\top\bm\Delta_\infty\bm\xi\bigr\},
\]
and $\chi_{\tau_j}(\bm\xi)\to e^{i\bm\xi^\top\vm}$. With $\varphi=e^{-i\bm\xi^\top\vm}\varphi_{\rvx'}=\varphi_r+i\varphi_i$, the integrand therefore converges to $\bar\tau^{-2}e^{-\sigma_w^2\|\bm\xi\|^2}\{(1-\varphi_r)\frac12\bm\xi^\top\bm\Delta_\infty\bm\xi+\varphi_i\,\bm\xi^\top\bm d\}\|\bm\xi\|^{-(D+1)}$. By Lemma~\ref{lem:moving-laplace}(d), the integrands are dominated by a constant times $(\|\bm\xi\|^{1-D}+\|\bm\xi\|^{2-D})e^{-\sigma_w^2\|\bm\xi\|^2}$, which is integrable. So $NR_{N_j}'(\tau_j)\to\bar\tau^{-2}(L-\bm\gamma^\top\bm d)$, because $L=(2C_D)^{-1}\int\bm\xi^\top\bm\Delta_\infty\bm\xi\,e^{-\sigma_w^2\|\bm\xi\|^2}(1-\varphi_r)\|\bm\xi\|^{-(D+1)}d\bm\xi$ and, for every $\bm v$, $\bm\gamma^\top\bm v=-C_D^{-1}\int e^{-\sigma_w^2\|\bm\xi\|^2}\varphi_i(\bm\xi)\,\bm\xi^\top\bm v\,\|\bm\xi\|^{-(D+1)}d\bm\xi$. The last identity is the derivative at $\epsilon=0$ of $\mathcal R(\vm+\epsilon\bm v,\sigma_w^2\mI_D)$, computed under the integral of Lemma~\ref{lem:ed-fourier} and identified with $\bm\gamma^\top\bm v$ by Lemma~\ref{lem:gauss-risk-C1}(c).

Finally, $D_-R_N(1)=R_N'(1)$, and integrating $NR_N'$ over $[\tau,1]$ gives the last claim.

(c) Take $N_2$ such that $\sup_\tau|NR_N'(\tau)-(L-\bm\gamma^\top\bm d)/\tau^2|\le|L-\bm\gamma^\top\bm d|/2$ for $N\ge N_2$, and apply the mean value theorem.
\end{proof}

\begin{corollary}[Corollary~\ref{cor:ode-latent} for nonlinear solution maps under symmetry, and the sign criterion]\label{cor:nonlinear-sign}
Assume \textup{(N1)}, \textup{(N2)}, \textup{(N3)}, $\kappa\ge0$ and \textup{(V)} of Corollary~\ref{cor:ode-latent}, and fix $\tau_{\min}\in(0,1)$. Then $L\in(0,\infty)$, and:
\begin{enumerate}
\item[(i)] if the law of $\rvx-\vm$ is symmetric about $\bm 0$, then $\bm\gamma=\bm 0$. Hence $N\,D_-R_N(1)\to L$, the uniform limit in Theorem~\ref{thm:fixed-tau-nonlinear}(b) holds with $L(1/\tau-1)$, and for all large $N$, $R_N$ is strictly increasing on $[\tau_{\min},1]$. So conclusions (i), (ii) and (iv) of Corollary~\ref{cor:ode-latent}, and the order $1/N$ in its conclusion (iii), hold with (L) and (C) replaced by \textup{(N1)} to \textup{(N3)};
\item[(ii)] in general, if $L>\bm\gamma^\top\bm d$, then for all large $N$, $R_N(\tau)<R_N(1)$ for every $\tau\in[\tau_{\min},1)$, and if $L<\bm\gamma^\top\bm d$, then for all large $N$, $R_N(\tau)>R_N(1)$ for every $\tau\in[\tau_{\min},1)$;
\item[(iii)] $\|\bm\gamma\|\le\min\{1,\tfrac12\ell_DW_1(\mathcal L(\rvx-\vm),\mathcal L(\vm-\rvx))\}$, where $W_1$ is the Wasserstein distance of order one, $\ell_1=(\sqrt\pi\sigma_w)^{-1}$ and $\ell_D=\Gamma\{(D-1)/2\}/\{2\sigma_w\Gamma(D/2)\}$ for $D\ge2$. Also $L\ge L_\kappa=\{c_D\operatorname{tr}(\bm\Delta_\infty)/(2D)\}\{\sigma_w^{-1}-(\sigma_w^2+\kappa/2)^{-1/2}\}$. Hence $L>\|\bm d\|\min\{1,\tfrac12\ell_DW_1(\mathcal L(\rvx-\vm),\mathcal L(\vm-\rvx))\}$ is sufficient for the first case of (ii).
\end{enumerate}
\end{corollary}

\begin{proof}
By (N2) and $\bm V\succ\bm 0$, $\bm\Delta_\infty=\bm J\bm V\bm J^\top\neq\bm 0$, so $L\in(0,\infty)$ under (V) by Corollary~\ref{cor:ode-latent}(i). (i) $\bm\gamma=\bm 0$ by Lemma~\ref{lem:gauss-risk-C1}(c), and the rest is Theorem~\ref{thm:fixed-tau-nonlinear}(b) and (c); the uniform limit gives $\sup_{[\tau_{\min},1]}|R_N(\tau)-R_N(1)|=O(1/N)$. (ii) is Theorem~\ref{thm:fixed-tau-nonlinear}(c). (iii) By Corollary~\ref{cor:noise-floor}(i), $\rvz-\rvy$ has the law of $\vm-\rvx'+\bm w$ with $\bm w\sim N_D(\bm 0,2\sigma_w^2\mI_D)$ independent of $\rvx'$. Hence $\bm\gamma=\mathbb E\bm\psi(\vm-\rvx')$ with $\bm\psi(\bm a)=\mathbb E\{(\bm a+\bm w)/\|\bm a+\bm w\|\}$, an odd map with $\|\bm\psi\|\le1$, so $\|\bm\gamma\|\le1$ and $\bm\gamma=\frac12(\int\bm\psi\,d\mu_{-}-\int\bm\psi\,d\mu_{+})$, where $\mu_\pm$ are the laws of $\pm(\rvx'-\vm)$. For $D=1$, $\psi(a)=2\Phi\{a/(\sqrt2\sigma_w)\}-1$ has derivative at most $(\sqrt\pi\sigma_w)^{-1}$. For $D\ge2$, the map $\bm v\mapsto\bm v/\|\bm v\|$ has derivative of operator norm $1/\|\bm v\|$ off $\bm 0$, a segment $\{\bm a_t+\bm w\}$ avoids $\bm 0$ almost surely, and $\mathbb E\|\bm a+\bm w\|^{-1}\le\mathbb E\|\bm w\|^{-1}=\ell_D$, by the identity $\|\bm x\|^{-1}=\pi^{-1/2}\int_0^\infty t^{-1/2}e^{-t\|\bm x\|^2}dt$ and $\mathbb Ee^{-t\|\bm a+\bm w\|^2}\le\mathbb Ee^{-t\|\bm w\|^2}$. So $\bm\psi$ is $\ell_D$-Lipschitz, and any coupling of $\mu_-$ and $\mu_+$ gives $\|\bm\gamma\|\le\frac12\ell_DW_1(\mu_-,\mu_+)$. Coupling the two laws for $\rvx$ optimally and adding the same symmetric $\bm e_2$ shows $W_1(\mu_-,\mu_+)\le W_1(\mathcal L(\vm-\rvx),\mathcal L(\rvx-\vm))$. For the bound on $L$, $1-\operatorname{Re}\varphi_{\rvx'-\vm}(\bm\xi)\ge1-e^{-\kappa\|\bm\xi\|^2/2}$, and polar coordinates with $\int_0^\infty(e^{-ar^2}-e^{-a'r^2})dr=\frac{\sqrt\pi}2(a^{-1/2}-a'^{-1/2})$ and $|\mathbb S^{D-1}|/C_D=2c_D/\sqrt\pi$ give $L\ge L_\kappa$. The last sentence follows from $|\bm\gamma^\top\bm d|\le\|\bm\gamma\|\|\bm d\|$.
\end{proof}

\noindent These limits are asymptotic. With a uniform prior on a box, they need the posterior standard deviation, of order $N^{-1/2}$, to be small against the distance from $\vtheta^\star$ to the boundary of the box. For a deterministic discrepancy, $\rvx-\vm$ is symmetric about $\bm 0$ only where the best fit is exact at the scored times, and there (V) needs $\kappa>0$. Scored times on the training trajectory, such as a held-out block, give a deterministic discrepancy, because Lemma~\ref{lem:ode-regularity} conditions on the latent path $\bm X$: the scored latent vector is then the point mass at the values of $\bm X$ at those times. If $D=1$, $\kappa=0$ and a single time $s_0$ is scored, then $\rvx-\vm$ is the point mass at the residual $r(s_0)$ of the best fit. Then $L=\Delta_\infty\{1-e^{-r(s_0)^2/(4\sigma_w^2)}\}/(2\sqrt\pi\sigma_w)$ and $\gamma=2\Phi\{-r(s_0)/(2^{1/2}\sigma_w)\}-1$, where $\Phi$ is the standard normal distribution function, so the limit in Theorem~\ref{thm:fixed-tau-nonlinear}(b) is $L-\gamma d(s_0)=\{r(s_0)/(\sqrt\pi\sigma_w)\}\{d(s_0)+\Delta_\infty r(s_0)/(8\sigma_w^2)\}+O\{r(s_0)^3\}$. When $d(s_0)\neq0$ and $r(s_0)\neq0$ is small, this limit has the sign of $r(s_0)d(s_0)$, which can change with the scored time. The constants $L$ and $\bm\gamma$ depend on the latent law, so estimating them needs independent replicates of the scored vector. Lemma~\ref{lem:ode-regularity} below covers ODE models observed densely on a fixed horizon.

\begin{lemma}[ODE regularity and dense observation on a fixed horizon]\label{lem:ode-regularity}
Let $\Omega\subset\mathbb R^{D_x}$ and $U\subset\mathbb R^P$ be open with $\Theta\subset U$, let $\bm f:\mathbb R\times\Omega\times U\to\mathbb R^{D_x}$, $\bm x_0:U\to\Omega$ and $\bm h:\Omega\to\mathbb R^q$ be three times continuously differentiable, and assume that the solution $\bm x(\cdot\,;\vtheta)$ of $\dot{\bm x}=\bm f(t,\bm x,\vtheta)$, $\bm x(0)=\bm x_0(\vtheta)$, exists on $[0,\bar T]$ for every $\vtheta\in U$.
\begin{enumerate}
\item[(i)] $\bm g(t,\vtheta)=\bm h\{\bm x(t;\vtheta)\}$ has $\vtheta$-derivatives up to order three that are continuous on $[0,\bar T]\times U$. They follow from the variational equations obtained by differentiating $\dot{\bm x}=\bm f(t,\bm x(t;\vtheta),\vtheta)$ in $\vtheta$, with initial values the derivatives of $\bm x_0$.
\item[(ii)] Let $0<T\le\bar T$, let the empirical measures $\nu_N$ of design points $t_{N,1},\dots,t_{N,N}\in[0,T]$ converge weakly to a probability measure $\nu$, let $\bm X:[0,T]\to\mathbb R^q$ be continuous, and let $\vy_n=\bm X(t_{N,n})+\bm e_{N,n}$, with independent $N_q(\bm 0,\sigma_e^2\mI_q)$ errors; no relation across $N$ is needed. Then, almost surely, $\nabla^kA_N\to\nabla^kA$ uniformly on $\Theta$ for $k=0,1,2,3$, where $A_N(\vtheta)=N^{-1}\sum_n\|\vy_n-\bm g(t_{N,n},\vtheta)\|^2$ and $A(\vtheta)=q\sigma_e^2+\int\|\bm X(t)-\bm g(t,\vtheta)\|^2\,\nu(dt)$.
\item[(iii)] With $\bm r(t)=\bm X(t)-\bm g(t,\vtheta)$, $\nabla^2A=2\int\{\nabla\bm g^\top\nabla\bm g-\sum_kr_k\nabla^2g_k\}\,d\nu$, and $\nabla^3A$ is the corresponding integral of first-, second- and third-order sensitivities, in which the third-order sensitivities are weighted by $\bm r$. If $A$ has a unique minimizer $\vtheta^\star\in\operatorname{int}\Theta$ with $\nabla^2A(\vtheta^\star)\succ\bm 0$, then, almost surely, (N1) and (N3) hold for every bounded prior density on $\Theta$ that is positive at $\vtheta^\star$ and continuously differentiable near it, and a scored map $\vtheta\mapsto(\bm g(s_1,\vtheta),\dots,\bm g(s_J,\vtheta))$, with $s_j\in[0,\bar T]$, satisfies (N2) whenever its Jacobian at $\vtheta^\star$ is nonzero.
\end{enumerate}
\end{lemma}

\begin{proof}
(i) Adding $t$ and $\vtheta$ to the dependent variables makes the system autonomous, with a three times continuously differentiable vector field. Its flow is three times continuously differentiable on its open domain, and its derivatives solve the variational equations \citep[Theorems~2.10, 2.13 and~6.1]{teschlOrdinaryDifferentialEquations2012}. The chain rule gives the claims for $\bm g$.

(ii) For a multi-index $\alpha$ of order at most three, $\partial^\alpha A_N(\vtheta)=\int\varphi_\alpha(t,\vtheta)\,\nu_N(dt)+2T_N(\vtheta)+\mathbf 1\{\alpha=0\}S_N$, with $\varphi_\alpha=\partial^\alpha_{\vtheta}\|\bm X-\bm g\|^2$, $T_N(\vtheta)=N^{-1}\sum_n\bm e_{N,n}^\top\psi_\alpha(t_{N,n},\vtheta)$, $\psi_\alpha=\partial^\alpha_{\vtheta}(\bm X-\bm g)$ and $S_N=N^{-1}\sum_n\|\bm e_{N,n}\|^2$. By (i), $\varphi_\alpha$ and $\psi_\alpha$ are uniformly continuous on $[0,T]\times\Theta$. The first term converges to $\int\varphi_\alpha\,d\nu$ uniformly in $\vtheta$, since otherwise a sequence $\vtheta_j\to\bar\vtheta$ would, by uniform continuity, contradict weak convergence at $\bar\vtheta$. For fixed $\vtheta$, $T_N(\vtheta)$ is Gaussian with variance at most $\sigma_e^2\|\psi_\alpha\|_\infty^2/N$, so by the Borel--Cantelli lemma $T_N(\vtheta)\to0$ almost surely on a countable dense set, and $S_N\to q\sigma_e^2$ almost surely by a fourth-moment bound. Since $|T_N(\vtheta)-T_N(\vtheta')|\le S_N^{1/2}\omega_\alpha(\|\vtheta-\vtheta'\|)$ by the Cauchy--Schwarz inequality, with $\omega_\alpha$ the modulus of continuity of $\psi_\alpha$, a finite net gives $\sup_\Theta|T_N|\to0$ almost surely.

(iii) The formulas follow by differentiating under the integral, and (ii) gives the uniform convergence that (N1) and (N3) require.
\end{proof}

\noindent By Lemma~\ref{lem:ode-regularity}(iii), $\bm H$ and $\bm T$ are integrals of first-, second- and third-order sensitivities over the training design, with the third-order sensitivities weighted by the residual of the limiting fit. The drift $\bm d=\bm J\bm b+\frac12\nabla^2\bm g(\vtheta^\star)[\bm V]$ therefore needs the first- and second-order sensitivities at the scored times, the first- and second-order sensitivities on the training design, the residual-weighted third-order sensitivities on the training design, and $\nabla\log\pi(\vtheta^\star)$, which is zero for a uniform prior on a box with $\vtheta^\star$ in its interior. In practice $\bm d$ is estimated at the fit, with $A_N$ in place of $A$. The in-sample coefficient $\zeta$ of Theorem~\ref{thm:insample-sign} in Appendix~\ref{app:insample-selector} needs only first- and second-order sensitivities.

\subsection{Scope of the results}
\begin{remark}[Scope]\label{rem:latent-vs-dichotomy}
(1) An exact-recovery temperature is asserted only in a Gaussian special case, the flat-prior model of Corollary~\ref{cor:fixed-N-path}(iii) with $\rvx=\bar{\vy}$ almost surely. The latent law is in general non-Gaussian, biased and of full rank, while under the delta method $\bm\Delta_N$ has rank at most the number of parameters, so no temperature needs to match the true law or its covariance. (2) Under correct specification with $\sigma_w^2=\sigma_e^2$, hypothesis (V) fails because the latent vector equals the limiting mean. At finite $N$ the realized mean $\vm_N$ differs from that limit by a random amount, so these results do not determine the sign of $D_-R_N(1)$ for a given data set.
\end{remark}

\webappendix{The in-sample selector at the scale \texorpdfstring{$\tau=c/N$}{tau = c/N}}\label{app:insample-selector}

This appendix studies the rule of Algorithm~1 as deployed, which chooses the temperature by the energy score of the fitted trajectory itself. It proves Theorems~\ref{thm:insample-limit} and~\ref{thm:insample-sign} and Proposition~\ref{prop:ode-infill}, the formal versions of Theorem~\ref{thm:informal-insample}, with supporting results. The energy scores are exact throughout. The Monte Carlo error, treated at a fixed sample size in Theorem~\ref{thm:alg-guarantee} and Proposition~\ref{prop:adaptive-ladder}, is not combined here with the limit in $N$.

\subsection{Setting: one long trajectory and the coarsened posterior}
Stack all time points and observed components of the fitted trajectory into $\vy\in\mathbb R^N$, so that $N=nm$ for $n$ time points and $m$ observed components. Let $\bm g_N(\vtheta)\in\mathbb R^N$ stack the noise-free model values $h(\vx(t_i;\vtheta))$, and fit the Gaussian working likelihood $N_N\{\bm g_N(\vtheta),\sigma_w^2\mI_N\}$ with $\sigma_w>0$ fixed, as in the fixed-noise experiments of Section~4.1. Write
\[
A_N(\vtheta)=\frac{\|\vy-\bm g_N(\vtheta)\|^2}{N},\qquad D_N(\vtheta,\vtheta')=\frac{\|\bm g_N(\vtheta)-\bm g_N(\vtheta')\|^2}{N}
\]
for the mean squared residual of the fit at $\vtheta$ and the mean squared distance between two fitted trajectories. For a probability measure $\rho$ on $\Theta$, let $Q_\rho=\int N_N\{\bm g_N(\vtheta),\sigma_w^2\mI_N\}\,\rho(d\vtheta)$ be the corresponding predictive. The log-likelihood is $-NA_N(\vtheta)/(2\sigma_w^2)$ up to a constant, so the power posterior at $\tau=c/N$ is
\[
\pi_{c,N}(d\vtheta)\propto\pi(\vtheta)\exp\{-cA_N(\vtheta)/(2\sigma_w^2)\}\,d\vtheta,\qquad c\in[0,N],
\]
the prior at $c=0$ and the standard posterior at $c=N$. We write $Q_{c/N}=Q_{\pi_{c,N}}$ and $\Psi_N(c)=\operatorname{ES}(Q_{c/N},\vy)/\sqrt N$. When $A_N$ converges to a limit $A$, $\pi_{c,N}$ converges to $\pi_c\propto\pi e^{-cA/(2\sigma_w^2)}$. This limit is the asymptotic coarsened posterior of \citet[Section~2.1 and Supplement~S3.1]{millerRobustBayesianInference2019} with coarsening parameter $\alpha=c$, because with a Gaussian working likelihood of fixed variance their conditional relative entropy equals $A/(2\sigma_w^2)$ up to a constant. \citet[Proposition~1]{rayStatisticalGuaranteesDatadriven2026} prove an analogous limit for conjugate exponential families, and \citet[Section~6 and Supplement~B.3]{mclatchiePredictivePerformancePower2025} note that their theory does not cover this scale.

\subsection{A reduction of the in-sample energy score}
\begin{lemma}[High-dimensional reduction of the energy score]\label{lem:hd-reduction}
Let $N\ge1$, $\vy\in\mathbb R^N$ and $\sigma_w>0$, let $\bm g_N:\Theta\to\mathbb R^N$ be Borel, and let $\rho$ be a probability measure on $\Theta$ with $\int\|\bm g_N\|\,d\rho<\infty$. Put
\[
F_N(\rho)=\int\sqrt{A_N+\sigma_w^2}\,d\rho-\frac12\iint\sqrt{D_N+2\sigma_w^2}\,d(\rho\otimes\rho).
\]
Then, with $k_0=2(2/3)^{3/2}\approx1.089$,
\[
-\frac{k_0\sigma_w}{N}\le\frac{\operatorname{ES}(Q_\rho,\vy)}{\sqrt N}-F_N(\rho)\le\frac{k_0\sigma_w}{\sqrt2\,N}.
\]
\end{lemma}

\begin{proof}
Let $\vtheta,\vtheta'$ be independent with law $\rho$, and let $\bm\zeta,\bm\zeta'$ be independent $N_N(\bm 0,\mI_N)$ vectors, independent of $(\vtheta,\vtheta')$. Then $\rvz=\bm g_N(\vtheta)+\sigma_w\bm\zeta$ and $\rvz'=\bm g_N(\vtheta')+\sigma_w\bm\zeta'$ are independent with law $Q_\rho$, and $\rvz-\rvz'=\bm g_N(\vtheta)-\bm g_N(\vtheta')+\sqrt2\sigma_w\bm\zeta''$, where $\bm\zeta''=(\bm\zeta-\bm\zeta')/\sqrt2\sim N_N(\bm 0,\mI_N)$ is independent of $(\vtheta,\vtheta')$. By Tonelli's theorem, $\operatorname{ES}(Q_\rho,\vy)=\int a\,d\rho-\frac12\iint b\,d(\rho\otimes\rho)$, with $a(\vtheta)=\mathbb E\|\bm g_N(\vtheta)-\vy+\sigma_w\bm\zeta\|$ and $b(\vtheta,\vtheta')=\mathbb E\|\bm g_N(\vtheta)-\bm g_N(\vtheta')+\sqrt2\sigma_w\bm\zeta\|$. Both integrals are finite, because $a(\vtheta)\le\|\bm g_N(\vtheta)\|+\|\vy\|+\sigma_w\sqrt N$ and $b(\vtheta,\vtheta')\le\|\bm g_N(\vtheta)\|+\|\bm g_N(\vtheta')\|+\sigma_w\sqrt{2N}$.

Fix $\vmu\in\mathbb R^N$ and $v>0$, and let $W=\|\vmu+\sqrt v\bm\zeta\|^2$. Then $m_W=\mathbb EW=\|\vmu\|^2+Nv$ and $\operatorname{Var}W=4v\|\vmu\|^2+2Nv^2$. For every $w\ge0$, $\sqrt w-\sqrt{m_W}-(w-m_W)/(2\sqrt{m_W})=-(w-m_W)^2/\{2\sqrt{m_W}(\sqrt w+\sqrt{m_W})^2\}$, which lies in $[-(w-m_W)^2/(2m_W^{3/2}),0]$. Taking expectations, $0\le\sqrt{m_W}-\mathbb E\sqrt W\le\operatorname{Var}W/(2m_W^{3/2})$. Write $\|\vmu\|^2=Nvt$ with $t\ge0$. Then $\operatorname{Var}W/(2m_W^{3/2})=\sqrt v(1+2t)/\{\sqrt N(1+t)^{3/2}\}\le k_0\sqrt v/\sqrt N$, because $t\mapsto(1+2t)(1+t)^{-3/2}$ has derivative $(1+t)^{-5/2}(1/2-t)$ and so attains its maximum $k_0$ at $t=1/2$. Dividing by $\sqrt N$,
\[
0\le\sqrt{\|\vmu\|^2/N+v}-\mathbb E\|\vmu+\sqrt v\bm\zeta\|/\sqrt N\le k_0\sqrt v/N .
\]
With $\vmu=\bm g_N(\vtheta)-\vy$ and $v=\sigma_w^2$, this gives $0\le\sqrt{A_N(\vtheta)+\sigma_w^2}-a(\vtheta)/\sqrt N\le k_0\sigma_w/N$. With $\vmu=\bm g_N(\vtheta)-\bm g_N(\vtheta')$ and $v=2\sigma_w^2$, it gives $0\le\sqrt{D_N(\vtheta,\vtheta')+2\sigma_w^2}-b(\vtheta,\vtheta')/\sqrt N\le\sqrt2k_0\sigma_w/N$. Integrating the first bound against $\rho$, and one half of the second against $\rho\otimes\rho$, gives the result.
\end{proof}

\noindent Up to an error of order $\sigma_w/N$, the in-sample energy score of a long trajectory, divided by $\sqrt N$, therefore depends on the posterior only through the mean squared residuals $A_N$ and the mean squared distances $D_N$ between fitted trajectories. It does not depend on the temporal dependence of the predictive. In high dimension the Euclidean energy distance depends only on mean differences and covariance traces \citep[Section~4.1]{chakrabortyNewFrameworkDistance2021}. Lemma~\ref{lem:hd-reduction} is a non-asymptotic version of that fact, with an explicit constant, for a posterior predictive mixture with Gaussian noise scored at one observed point.

\subsection{The limit of the in-sample energy score}
\begin{theorem}[The in-sample energy score at the scale $\tau=c/N$]\label{thm:insample-limit}
In the setting above, assume:
\begin{enumerate}
\item[\textup{(T1)}] $\Theta\subset\mathbb R^P$ is compact, $\pi$ is a bounded probability density on $\Theta$, and every $\bm g_N$ is continuous;
\item[\textup{(T2)}] there are continuous functions $A:\Theta\to[0,\infty)$ and $D:\Theta\times\Theta\to[0,\infty)$ with $\sup_\Theta|A_N-A|\to0$ and $\sup_{\Theta\times\Theta}|D_N-D|\to0$;
\item[\textup{(T3)}] $A$ has a unique minimizer $\vtheta^\star$, and $\int_{\Theta\cap B_r(\vtheta^\star)}\pi>0$ for every $r>0$.
\end{enumerate}
For $c\in[0,\infty)$ let $\pi_c\propto\pi e^{-cA/(2\sigma_w^2)}$ and
\[
\Phi(c)=\int\sqrt{A+\sigma_w^2}\,d\pi_c-\frac12\iint\sqrt{D+2\sigma_w^2}\,d(\pi_c\otimes\pi_c),\qquad\Phi(\infty)=\sqrt{A^\star+\sigma_w^2}-\frac{\sigma_w}{\sqrt2},
\]
with $A^\star=A(\vtheta^\star)$. Then $\Phi$ is continuous on $[0,\infty]$, and
\[
\sup_{0\le c\le N}|\Psi_N(c)-\Phi(c)|\to0,\qquad\text{so that}\qquad\operatorname{ES}(Q_1,\vy)/\sqrt N\to\Phi(\infty).
\]
Let $\Phi^\star=\min_{[0,\infty]}\Phi$ and $\mathcal C^\star=\operatorname*{arg\,min}_{[0,\infty]}\Phi$. Let $\widehat c_N\in(0,N]$ satisfy $\Psi_N(\widehat c_N)\le\inf_{(0,N]}\Psi_N+\epsilon_N$ with $\epsilon_N\to0$, for instance $\widehat c_N=N\tau^\ast_N$ for a minimizer $\tau^\ast_N$ of $\tau\mapsto\operatorname{ES}(Q_\tau,\vy)$ on $(0,1]$ when one exists, and let
\[
\mathcal G_N=\frac{\operatorname{ES}(Q_1,\vy)-\inf_{\tau\in(0,1]}\operatorname{ES}(Q_\tau,\vy)}{\operatorname{ES}(Q_1,\vy)}
\]
be the relative in-sample gain over standard Bayes. Then:
\begin{enumerate}
\item[(i)] every limit point of $(\widehat c_N)$ in $[0,\infty]$ lies in $\mathcal C^\star$;
\item[(ii)] if $\Phi^\star<\Phi(\infty)$, then $\limsup_N\widehat c_N<\infty$. If, in addition, $\Phi(0)>\Phi^\star$, then $\liminf_N\widehat c_N>0$. If $\mathcal C^\star=\{c^\star\}$ with $c^\star\in(0,\infty)$, then $\widehat c_N\to c^\star$;
\item[(iii)] $\mathcal G_N\to\{\Phi(\infty)-\Phi^\star\}/\Phi(\infty)$;
\item[(iv)] if $\Phi(c)>\Phi(\infty)$ for every $c\in[0,\infty)$, then $\widehat c_N\to\infty$ and $\mathcal G_N\to0$;
\item[(v)] for every fixed $\tau_0\in(0,1)$, $\sup_{\tau\in[\tau_0,1]}|\operatorname{ES}(Q_\tau,\vy)-\operatorname{ES}(Q_1,\vy)|/\sqrt N\to0$;
\item[(vi)] let $\mathcal T_N\subset(0,1]$ be a finite ladder containing $1$, and let $\mathcal G^{\mathcal T}_N$ be the relative gain of its minimizer, defined as $\mathcal G_N$ with the infimum over $\mathcal T_N$. If $N\mathcal T_N$ contains points $c'_N\to c'\in[0,\infty)$ with $\Phi(c')<\Phi(\infty)$, then $\liminf_N\mathcal G^{\mathcal T}_N\ge\{\Phi(\infty)-\Phi(c')\}/\Phi(\infty)$. If $\mathcal C^\star=\{c^\star\}\subset(0,\infty)$ and the distance from $c^\star$ to $N\mathcal T_N$ tends to zero, the minimizer $\widehat\tau_N$ over the ladder satisfies $N\widehat\tau_N\to c^\star$.
\end{enumerate}
\end{theorem}

\begin{proof}
Write $\delta_N=\sup_\Theta|A_N-A|$, $\delta'_N=\sup_{\Theta\times\Theta}|D_N-D|$, $K_A=\max A$, $K_D=\max D$ and $\Pi(B)=\int_B\pi$. All integrands below are bounded, so every integral is finite.

\emph{Step 1 (reduction).} Each $\bm g_N$ is continuous on the compact $\Theta$, so Lemma~\ref{lem:hd-reduction} applies and $|\Psi_N(c)-F_N(\pi_{c,N})|\le k_0\sigma_w/N$ for every $c\in[0,N]$.

\emph{Step 2 (from $A_N$, $D_N$ to $A$, $D$).} Since $|\sqrt{a+s}-\sqrt{a'+s}|\le|a-a'|/(2\sqrt s)$ for $a,a'\ge0$ and $s>0$, $|F_N(\rho)-F(\rho)|\le\delta_N/(2\sigma_w)+\delta'_N/(4\sqrt2\sigma_w)$ for every probability measure $\rho$, where $F$ is $F_N$ with $A$ and $D$ in place of $A_N$ and $D_N$.

\emph{Step 3 (bounded $c$).} Fix $C>0$. The density of $\pi_{c,N}$ with respect to $\pi_c$ is $e^{-c(A_N-A)/(2\sigma_w^2)}Z_c/Z_{c,N}$, and $Z_{c,N}/Z_c=\int e^{-c(A_N-A)/(2\sigma_w^2)}\,d\pi_c$ lies in $[e^{-c\delta_N/(2\sigma_w^2)},e^{c\delta_N/(2\sigma_w^2)}]$. For $c\le C$ this density is therefore within $\varepsilon_N=e^{C\delta_N/\sigma_w^2}-1$ of one. Hence $|\int f\,d\pi_{c,N}-\int f\,d\pi_c|\le\varepsilon_N\sup|f|$ and $|\iint g\,d(\pi_{c,N}\otimes\pi_{c,N})-\iint g\,d(\pi_c\otimes\pi_c)|\le(2\varepsilon_N+\varepsilon_N^2)\sup|g|$. With $f=\sqrt{A+\sigma_w^2}$ and $g=\sqrt{D+2\sigma_w^2}$, $\sup_{c\le C}|F(\pi_{c,N})-\Phi(c)|\le\varepsilon_N\sqrt{K_A+\sigma_w^2}+(\varepsilon_N+\varepsilon_N^2/2)\sqrt{K_D+2\sigma_w^2}\to0$.

\emph{Step 4 (concentration, uniform in $N$).} Fix $r>0$ with $\Theta\setminus B_r(\vtheta^\star)$ nonempty. By compactness, continuity and uniqueness, $\eta_r=\min_{\Theta\setminus B_r(\vtheta^\star)}(A-A^\star)>0$. Choose $r'\in(0,r)$ with $A-A^\star\le\eta_r/4$ on $\Theta\cap B_{r'}(\vtheta^\star)$. If $\delta_N\le\eta_r/8$, then $A_N-A^\star\ge7\eta_r/8$ on $\Theta\setminus B_r(\vtheta^\star)$ and $A_N-A^\star\le3\eta_r/8$ on $\Theta\cap B_{r'}(\vtheta^\star)$, so $\pi_{c,N}(\Theta\setminus B_r(\vtheta^\star))\le e^{-c\eta_r/(4\sigma_w^2)}/\Pi(B_{r'}(\vtheta^\star))$ for every $c\ge0$. The same bound holds for $\pi_c$.

\emph{Step 5 (near a point mass).} If $\rho(\Theta\setminus B_r(\vtheta^\star))\le p$, then $\rho\otimes\rho$ puts mass at most $2p$ outside $B_r(\vtheta^\star)\times B_r(\vtheta^\star)$, and $|F(\rho)-\Phi(\infty)|\le\omega_1(r)+\omega_2(r)/2+2p\{\sqrt{K_A+\sigma_w^2}+\sqrt{K_D+2\sigma_w^2}\}$, where $\omega_1(r)=\sup_{B_r(\vtheta^\star)}|\sqrt{A+\sigma_w^2}-\sqrt{A^\star+\sigma_w^2}|$ and $\omega_2(r)=\sup_{B_r(\vtheta^\star)^2}|\sqrt{D+2\sigma_w^2}-\sqrt2\sigma_w|$. Both tend to zero as $r\to0$, because $A$ and $D$ are continuous and $D(\vtheta^\star,\vtheta^\star)=\lim_ND_N(\vtheta^\star,\vtheta^\star)=0$.

\emph{Step 6 (uniform convergence).} Given $\varepsilon>0$, choose $r$ with $\omega_1(r)+\omega_2(r)/2\le\varepsilon$, then $C$ with $2\{\sqrt{K_A+\sigma_w^2}+\sqrt{K_D+2\sigma_w^2}\}e^{-C\eta_r/(4\sigma_w^2)}/\Pi(B_{r'}(\vtheta^\star))\le\varepsilon$. For $N$ with $\delta_N\le\eta_r/8$ and every $c\ge C$, Steps 4 and 5 give $|F(\pi_{c,N})-\Phi(\infty)|\le2\varepsilon$ and $|\Phi(c)-\Phi(\infty)|\le2\varepsilon$, so $|F(\pi_{c,N})-\Phi(c)|\le4\varepsilon$ on $[C,N]$. With Step 3 on $[0,C]$ and Steps 1 and 2, $\sup_{0\le c\le N}|\Psi_N(c)-\Phi(c)|\le k_0\sigma_w/N+\delta_N/(2\sigma_w)+\delta'_N/(4\sqrt2\sigma_w)+4\varepsilon$ for all large $N$. The same estimate shows $\Phi(c)\to\Phi(\infty)$. Continuity of $\Phi$ on $[0,\infty)$ follows by dominated convergence, since $c\mapsto\pi_c$ is continuous in total variation and the integrands are bounded.

\emph{Consequences.} The same total-variation argument, with the bounded integrands of the proof of Lemma~\ref{lem:hd-reduction}, shows that $\Psi_N$ is continuous on $[0,N]$, so $\inf_{(0,N]}\Psi_N=\min_{[0,N]}\Psi_N$. Extend $\Phi$ to the compact $[0,\infty]$ by $\Phi(\infty)$; it is continuous there. Then $\min_{[0,N]}\Phi\to\Phi^\star$, and by uniform convergence $\inf_{(0,N]}\Psi_N\to\Phi^\star$. (i) $\Phi(\widehat c_N)\le\Psi_N(\widehat c_N)+o(1)\le\Phi^\star+o(1)$, so every limit point $\bar c\in[0,\infty]$ has $\Phi(\bar c)=\Phi^\star$. (ii) If $\Phi^\star<\Phi(\infty)$, then $\infty\notin\mathcal C^\star$, so no subsequence of $\widehat c_N$ tends to infinity. If also $\Phi(0)>\Phi^\star$, then $0\notin\mathcal C^\star$. If $\mathcal C^\star=\{c^\star\}$, compactness of $[0,\infty]$ and (i) give $\widehat c_N\to c^\star$. (iii) $\mathcal G_N=1-\inf_{(0,N]}\Psi_N/\Psi_N(N)$, and $\Psi_N(N)\to\Phi(\infty)\ge\sigma_w(1-2^{-1/2})>0$. (iv) Here $\mathcal C^\star=\{\infty\}$. (v) $|\Psi_N(\tau N)-\Psi_N(N)|\le2\sup_{[0,N]}|\Psi_N-\Phi|+2\sup_{c\ge\tau_0N}|\Phi(c)-\Phi(\infty)|\to0$. (vi) The ladder minimizer has a score at most $\Psi_N(c'_N)\to\Phi(c')$, by uniform convergence and continuity of $\Phi$ at $c'$, which gives the bound on the gain. If the distance from $c^\star$ to $N\mathcal T_N$ tends to zero, choose $c'_N\to c^\star$, so that $N\widehat\tau_N$ is a near-minimizer and (ii) applies.
\end{proof}

\noindent Four readings of Theorem~\ref{thm:insample-limit} matter for the experiments. First, every fixed temperature in $(0,1)$ behaves like standard Bayes at the scale $\sqrt N$ of the score (part (v)), and by the uniform limit so does every $\tau_N$ with $N\tau_N\to\infty$, so a temperature that changes the in-sample score at that scale is $O(1/N)$. Part (ii) gives $\tau^\ast_N=O(1/N)$ whenever $\Phi^\star<\Phi(\infty)$, of exact order $1/N$ when also $\Phi(0)>\Phi^\star$, while $\tau^\ast_N=o(1/N)$ is possible when the prior predictive is optimal, $\Phi(0)=\Phi^\star$. Second, by Step 3 of the proof, when $N\tau^\ast_N\to c^\star\in(0,\infty)$ the selected power posterior converges in total variation to $\pi_{c^\star}$, a law free of $N$, so it does not contract and its credible sets do not shrink with $N$. Third, at this scale $\pi_c$, and hence $\Phi$, $c^\star$ and the limiting gain, depend on the prior and on the realized latent path, so the selected temperatures of Section~4.1 depend on the uniform prior boxes used there. Fourth, when the limiting gain is small, $N\tau^\ast_N$ is weakly identified.

\subsection{The sign of the effect near standard Bayes}
\begin{theorem}[Sign of the in-sample effect near standard Bayes]\label{thm:insample-sign}
Assume \textup{(T1)} to \textup{(T3)} and:
\begin{enumerate}
\item[\textup{(E1)}] $\vtheta^\star$ is an interior point of $\Theta$, and $\pi$ is continuous at $\vtheta^\star$ with $\pi(\vtheta^\star)>0$;
\item[\textup{(E2)}] $A$ is twice continuously differentiable near $\vtheta^\star$, and $\bm H=\nabla^2A(\vtheta^\star)$ is positive definite;
\item[\textup{(E3)}] there is a symmetric positive semidefinite matrix $\tilde{\bm G}$ with $D(\vtheta,\vtheta')=(\vtheta-\vtheta')^\top\tilde{\bm G}(\vtheta-\vtheta')+o(\|\vtheta-\vtheta^\star\|^2+\|\vtheta'-\vtheta^\star\|^2)$ as $\vtheta,\vtheta'\to\vtheta^\star$.
\end{enumerate}
Then, as $c\to\infty$,
\[
\Phi(c)=\Phi(\infty)+\frac{\sigma_w^2\zeta}{c}+o(c^{-1}),\qquad
\zeta=\frac{P}{2\sqrt{A^\star+\sigma_w^2}}-\frac{\operatorname{tr}(\tilde{\bm G}\bm H^{-1})}{\sqrt2\,\sigma_w}.
\]
If $\zeta<0$, then $\Phi^\star<\Phi(\infty)$, and parts (ii) and (iii) of Theorem~\ref{thm:insample-limit} hold with a positive limiting gain. If $\zeta>0$, then $\Phi(c)>\Phi(\infty)$ for all large $c$. If $\bm g_N(\vtheta)=\bm a_N+\bm G_N\vtheta$ is affine, then $\bm H=2\tilde{\bm G}$, and $\zeta<0$ if and only if $A^\star>\sigma_w^2$.
\end{theorem}

\begin{proof}
Let $\vu=\vtheta-\vtheta^\star$ with $\vtheta\sim\pi_c$, and $\bm V=2\sigma_w^2\bm H^{-1}$. The fixed family $\pi_c$ is the case $A_N\equiv A$ of Lemma~\ref{lem:moving-laplace} in Appendix~\ref{app:nonlinear-fixed}, whose hypotheses on $A$ and $\pi$ follow from \textup{(T1)} to \textup{(T3)}, \textup{(E1)} and \textup{(E2)}. Parts (a) and (b) of that lemma and the tail bound in its proof give three facts. (L1) $c^{k/2}\mathbb E\|\vu\|^k$ is bounded for large $c$, for $k\le4$. (L2) $\pi_c(\|\vu\|\ge r)$ is smaller than any power of $1/c$, for every $r>0$. (L3) $c\,\mathbb E[\vu\vu^\top]\to\bm V$ and $\sqrt c\,\mathbb E[\vu]\to\bm 0$. Choose $r_0>0$ and $\Lambda$ with $B_{r_0}(\vtheta^\star)\subset\Theta$ and $A(\vtheta^\star+\vu)-A^\star\le\Lambda\|\vu\|^2$ for $\|\vu\|\le r_0$, and let $K_A=\max A$ and $K_D=\max D$.

Now $\Phi(c)-\Phi(\infty)=I_1-\frac12I_2$, with $I_1=\mathbb E[\sqrt{A+\sigma_w^2}-\sqrt{A^\star+\sigma_w^2}]$ under $\pi_c$ and $I_2=\mathbb E[\sqrt{D+2\sigma_w^2}-\sqrt2\sigma_w]$ under $\pi_c\otimes\pi_c$. For $a>0$ and $h\ge0$, $0\le\sqrt a+h/(2\sqrt a)-\sqrt{a+h}\le h^2/(8a^{3/2})$. Since $A\ge A^\star$ and $D\ge0$, $I_1=\mathbb E[A-A^\star]/(2\sqrt{A^\star+\sigma_w^2})-\rho_1$ with $0\le\rho_1\le\mathbb E[(A-A^\star)^2]/\{8(A^\star+\sigma_w^2)^{3/2}\}$, and $I_2=\mathbb E[D]/(2\sqrt2\sigma_w)-\rho_2$ with $0\le\rho_2\le\mathbb E[D^2]/\{8(2\sigma_w^2)^{3/2}\}$.

\emph{Second-order terms.} $A-A^\star\le\Lambda\|\vu\|^2$ on $B_{r_0}(\vtheta^\star)$ and $A-A^\star\le K_A$ elsewhere, so $\mathbb E(A-A^\star)^2\le\Lambda^2\mathbb E\|\vu\|^4+K_A^2\pi_c(\|\vu\|\ge r_0)=O(c^{-2})$ by (L1) and (L2). By (E3), $D\le C_1(\|\vu\|^2+\|\vu'\|^2)$ when $\|\vu\|,\|\vu'\|\le r_1$ for some $r_1>0$, and $D\le K_D$ elsewhere, so $\mathbb E[D^2]=O(c^{-2})$. Hence $c\rho_1\to0$ and $c\rho_2\to0$.

\emph{First-order terms.} Write $A-A^\star=\frac12\vu^\top\bm H\vu+\rho_A(\vu)$. By (E2), for every $\varepsilon>0$ there is $r_\varepsilon$ with $|\rho_A(\vu)|\le\varepsilon\|\vu\|^2$ for $\|\vu\|\le r_\varepsilon$, and $\rho_A$ is bounded on $\Theta$, so $c|\mathbb E\rho_A|\le\varepsilon\,c\,\mathbb E\|\vu\|^2+c\sup|\rho_A|\,\pi_c(\|\vu\|>r_\varepsilon)$, and $c\,\mathbb E\rho_A\to0$ by (L1) and (L2), $\varepsilon$ being arbitrary. By (L3), $c\,\mathbb E[\frac12\vu^\top\bm H\vu]=\frac12\operatorname{tr}(\bm H\cdot c\,\mathbb E[\vu\vu^\top])\to\frac12\operatorname{tr}(\bm H\bm V)=\sigma_w^2P$. Hence $cI_1\to\sigma_w^2P/(2\sqrt{A^\star+\sigma_w^2})$. In the same way, by (E3) and with $\vu'$ an independent copy of $\vu$, $c\,\mathbb E[D]=\operatorname{tr}(\tilde{\bm G}\cdot c\,\mathbb E[(\vu-\vu')(\vu-\vu')^\top])+o(1)=2\operatorname{tr}(\tilde{\bm G}\cdot c\{\mathbb E[\vu\vu^\top]-\mathbb E[\vu]\mathbb E[\vu]^\top\})+o(1)\to2\operatorname{tr}(\tilde{\bm G}\bm V)$, using both parts of (L3). Hence $cI_2\to2\operatorname{tr}(\tilde{\bm G}\bm V)/(2\sqrt2\sigma_w)=\sqrt2\,\sigma_w\operatorname{tr}(\tilde{\bm G}\bm H^{-1})$, and $c\{\Phi(c)-\Phi(\infty)\}=cI_1-\frac12cI_2\to\sigma_w^2\zeta$.

\emph{Consequences.} If $\zeta<0$, then $\Phi(c)<\Phi(\infty)$ for all large $c$, so $\Phi^\star<\Phi(\infty)$. If $\zeta>0$, then $\Phi(c)>\Phi(\infty)$ for all large $c$. If $\bm g_N$ is affine, then $A_N(\vtheta)=\widehat A_N+(\vtheta-\widehat\vtheta_N)^\top\bm G_N^\top\bm G_N(\vtheta-\widehat\vtheta_N)/N$ and $D_N(\vtheta,\vtheta')=(\vtheta-\vtheta')^\top\bm G_N^\top\bm G_N(\vtheta-\vtheta')/N$, where $\widehat\vtheta_N$ is the least-squares fit and $\widehat A_N=A_N(\widehat\vtheta_N)$. Both are quadratic polynomials, and by (T2) they converge uniformly on a ball around the interior point $\vtheta^\star$, so their coefficients converge. Hence $\bm G_N^\top\bm G_N/N$ converges to a matrix $\tilde{\bm G}$, and, as $\nabla A(\vtheta^\star)=\bm 0$, the uniform limits in (T2) are $A^\star+(\vtheta-\vtheta^\star)^\top\tilde{\bm G}(\vtheta-\vtheta^\star)$ and $(\vtheta-\vtheta')^\top\tilde{\bm G}(\vtheta-\vtheta')$. So $\bm H=2\tilde{\bm G}$, $\operatorname{tr}(\tilde{\bm G}\bm H^{-1})=P/2$, and $\zeta=(P/2)\{(A^\star+\sigma_w^2)^{-1/2}-(2\sigma_w^2)^{-1/2}\}$, which is negative if and only if $A^\star>\sigma_w^2$.
\end{proof}

\noindent In $\zeta$, the first term is the cost of moving the fitted trajectories away from the best fit, and the second is the gain from their spread. The proof uses only $c\,\mathbb E[\vu\vu^\top]\to\bm V$ and $\sqrt c\,\mathbb E[\vu]\to\bm 0$. A shift of the posterior mean of order $1/c$, from the prior gradient or from the third derivatives of $A$, changes $\mathbb E[\vu^\top\bm H\vu]$ only by $O(c^{-2})$, and it cannot enter $\mathbb E[A-A^\star]$ linearly, because $\nabla A(\vtheta^\star)=\bm 0$. So for the in-sample objective no Laplace-type form such as (L) is needed, because the score and the posterior use the same misfit $A$. The coefficient $\zeta$ gives the direction of the effect near $\tau=1$ only. The selected temperature depends on the whole curve $\Phi$, which depends on the prior, and for a prior whose gradient at $\vtheta^\star$ is large the term of order $c^{-2}$ can dominate up to large $c$. For an affine map, $\zeta<0$ exactly when the reduced chi-square of the best fit, $A^\star/\sigma_w^2$, exceeds one. For a nonlinear ODE model the residual-weighted second-order sensitivities enter $\bm H$ (Proposition~\ref{prop:ode-infill}), so that $\operatorname{tr}(\tilde{\bm G}\bm H^{-1})$ can be larger or smaller than $P/2$, and the reduced chi-square does not decide the sign in either direction. The sign should then be read from $\zeta$, computed from the first- and second-order sensitivities at the fit, with $P$ replaced by the numerical rank of $\bm H$ when $\bm H$ is nearly singular. The closest log-score result is the expansion of the pointwise Bayes training loss by \citet[Theorem~1]{watanabeEquationsStatesStatistical2010}, under which, to leading order, lowering the likelihood power below one lowers the expected in-sample loss exactly when $\operatorname{tr}(\bm I_{\mathrm W}\bm J_{\mathrm W}^{-1})$ exceeds the number of parameters $d_{\mathrm W}$, in the notation of Remark~\ref{rem:watanabe}. Theorem~\ref{thm:insample-sign} is its counterpart for the joint energy score of one trajectory, and for nonlinear maps the two conditions differ.

\subsection{An affine solution map with a flat prior}
\begin{proposition}[Affine solution map with a flat prior]\label{prop:insample-affine}
Let $\bm g_N(\vtheta)=\bm a_N+\bm G_N\vtheta$ with $\bm G_N\in\mathbb R^{N\times P}$ of rank $P$, $\Theta=\mathbb R^P$ and a flat prior. Let $\widehat A_N=\min_{\vtheta}A_N(\vtheta)$, and let $\chi_N=\widehat A_N/\sigma_w^2$ be the reduced chi-square of the best fit. For $\chi\ge0$ and $c\in(0,\infty]$ let
\[
\phi_P(\chi,c)=\mathbb E\sqrt{\chi+1+X/c}-2^{-1/2}\,\mathbb E\sqrt{1+X/c},\qquad X\sim\chi^2_P .
\]
\begin{enumerate}
\item[(i)] For every $N$, every $\vy$ and every $c>0$, $|\Psi_N(c)-\sigma_w\phi_P(\chi_N,c)|\le k_0\sigma_w/N$.
\item[(ii)] If $\chi>1$, there is a unique $c^\star(\chi,P)\in(0,\infty)$ such that $c\mapsto\phi_P(\chi,c)$ is strictly decreasing on $(0,c^\star]$ and strictly increasing on $[c^\star,\infty)$. If $\chi\le1$, it is strictly decreasing on $(0,\infty)$, so $\phi_P(\chi,c)>\phi_P(\chi,\infty)$ for every finite $c$.
\item[(iii)] For every $\chi>1$, $c^\star(\chi,P)(\chi-1)/P\to1$ as $P\to\infty$.
\item[(iv)] If $\chi_N\to\chi$, then $N\tau^\ast_N\to c^\star(\chi,P)$ and $\mathcal G_N\to1-\phi_P(\chi,c^\star)/\phi_P(\chi,\infty)$ when $\chi>1$, while $N\tau^\ast_N\to\infty$ and $\mathcal G_N\to0$ when $\chi\le1$.
\item[(v)] For any model and prior with $Z(t)=\int\pi(\vtheta)p(\vy\mid\vtheta)^t\,d\vtheta\in(0,\infty)$ for $t\in(0,2]$, the in-sample joint log score $-\log q_\tau(\vy)$ of the tempered predictive density $q_\tau$ is nonincreasing in $\tau\in(0,1]$. In the affine model, $-\log q_{c/N}(\vy)=\frac N2\log(2\pi\sigma_w^2)+\frac N2\chi_N+\frac P2\log(1+N/c)$, so selection by the in-sample joint log score returns $\tau=1$ whatever the data.
\item[(vi)] For the noise-free ensemble predictive $Q^0_{c/N}$, the law of $\bm g_N(\vtheta)$ with $\vtheta\sim\pi_{c,N}$, one has exactly $\operatorname{ES}(Q^0_{c/N},\vy)/\sqrt N=\mathbb E\sqrt{\widehat A_N+\sigma_w^2X/c}-(\sigma_w^2/2c)^{1/2}\,\mathbb E\sqrt X$. If $\widehat A_N>0$, its unique minimizer is $c^0=\varrho_PP\sigma_w^2/\widehat A_N$, where $\varrho_P$ depends on $P$ only and $\varrho_P\to1$ as $P\to\infty$. In the units $T=\sigma_w^2/\tau$ of \citet{frederiksenBayesianEnsembleApproach2004}, the minimizer is $T^0=2C_0/(\varrho_PP)$, where $C_0=\frac12\|\vy-\bm g_N(\widehat\vtheta_N)\|^2$ is the cost at the best fit.
\end{enumerate}
\end{proposition}

\begin{proof}
(i) With a flat prior and $\tau=c/N$, the tempered posterior is $N_P(\widehat\vtheta_N,(\sigma_w^2/c)\bm S_N^{-1})$, with $\bm S_N=\bm G_N^\top\bm G_N/N$. The residual $\vy-\bm g_N(\widehat\vtheta_N)$ is orthogonal to the columns of $\bm G_N$, so $A_N(\vtheta)=\widehat A_N+\|\bm v\|^2$ and $D_N(\vtheta,\vtheta')=\|\bm v-\bm v'\|^2$, where $\bm v=\bm S_N^{1/2}(\vtheta-\widehat\vtheta_N)\sim N_P(\bm 0,(\sigma_w^2/c)\mI_P)$ and $\bm v'$ is an independent copy. Hence $\|\bm v\|^2$ has the law of $(\sigma_w^2/c)X$ and $\|\bm v-\bm v'\|^2$ that of $(2\sigma_w^2/c)X$, with $X\sim\chi^2_P$, and $F_N(\pi_{c,N})=\sigma_w\phi_P(\chi_N,c)$ exactly. Lemma~\ref{lem:hd-reduction} gives (i).

(ii) Put $a=\chi+1$, $s=1/c$ and $h(z)=(a+z)^{-1/2}-2^{-1/2}(1+z)^{-1/2}$. Differentiating under the expectation, which the bound $X/(2\sqrt a)$ on the $s$-derivative of $\sqrt{a+sX}$ allows, gives $\partial\phi_P/\partial s=\frac12\psi(s)$ with $\psi(s)=\mathbb E[Xh(sX)]$. If $\chi\le1$, then $a\le2$ and $h(z)>0$ for every $z>0$, because $(a+z)^{-1/2}>2^{-1/2}(1+z)^{-1/2}$ is equivalent to $z>a-2$. So $\psi>0$, and $\phi_P$ is strictly decreasing in $c$. If $\chi>1$, then $h<0$ on $[0,z_0)$ and $h>0$ on $(z_0,\infty)$, with $z_0=\chi-1$. Substituting $z=sx$, $\psi(s)=s^{-2}\int zh(z)p_P(z/s)\,dz$, where $p_P$ is the $\chi^2_P$ density. For $s_2>s_1$, $p_P(z/s_2)/p_P(z/s_1)=C'e^{\gamma'z}$ with $C'>0$ and $\gamma'=(1/s_1-1/s_2)/2>0$. Since $zh(z)(e^{\gamma'z}-e^{\gamma'z_0})>0$ for $z\neq z_0$, $\int zh(z)p_P(z/s_2)\,dz>C'e^{\gamma'z_0}\int zh(z)p_P(z/s_1)\,dz$, so $\psi(s_1)\ge0$ implies $\psi(s_2)>0$. Thus $\psi$ changes sign at most once, from negative to positive. Finally $\psi(0+)=Ph(0)=P(a^{-1/2}-2^{-1/2})<0$, and $s^{1/2}\psi(s)\to(1-2^{-1/2})\mathbb EX^{1/2}>0$ as $s\to\infty$, by dominated convergence with $|Xs^{1/2}h(sX)|\le2X^{1/2}$. Dominated convergence, with $|Xh(sX)|\le X\sup|h|$, also makes $\psi$ continuous, so $\psi$ has exactly one zero $s^\star$, and $c^\star=1/s^\star$.

(iii) Let $t=Ps$ and $\psi_P(t)=\psi(t/P)/P=\mathbb E[(X/P)h(tX/P)]$. Since $h$ is bounded and Lipschitz on $[0,\infty)$ and $\mathbb E|X/P-1|\le(2/P)^{1/2}$, $|\psi_P(t)-h(t)|\le\{\sup|h|+t\operatorname{Lip}(h)\}(2/P)^{1/2}\to0$ uniformly on bounded sets of $t$. As $h(z_0-\varepsilon)<0<h(z_0+\varepsilon)$ for small $\varepsilon>0$, for large $P$ the unique zero of $\psi_P$ lies in $(z_0-\varepsilon,z_0+\varepsilon)$. So $P/c^\star=Ps^\star\to z_0=\chi-1$.

(iv) By (i), $\sup_{0<c\le N}|\Psi_N(c)-\sigma_w\phi_P(\chi_N,c)|\le k_0\sigma_w/N$. Also $|\partial\phi_P/\partial\chi|\le\frac12$, so $\sup_c|\phi_P(\chi_N,c)-\phi_P(\chi,c)|\to0$, and $\phi_P(\chi,\cdot)$ is continuous on $(0,\infty]$ with $\phi_P(\chi,c)\ge(1-2^{-1/2})\mathbb E(X/c)^{1/2}\to\infty$ as $c\to0$. The argmin and gain arguments of the proof of Theorem~\ref{thm:insample-limit} then apply on the compactified interval, with the unique minimizer $c^\star(\chi,P)$ when $\chi>1$ and the minimizer $\infty$ when $\chi\le1$, by (ii).

(v) $q_\tau(\vy)=\int p(\vy\mid\vtheta)\pi_\tau(\vtheta\mid\vy)\,d\vtheta=Z(\tau+1)/Z(\tau)$. By H\"older's inequality $\log Z$ is convex on $(0,2]$, so $\tau\mapsto\log Z(\tau+1)-\log Z(\tau)$ is nondecreasing. In the affine model with a flat prior, $q_{c/N}$ is the density of $N_N\{\bm g_N(\widehat\vtheta_N),\sigma_w^2\mI_N+(\sigma_w^2N/c)\bm\Pi\}$, where $\bm\Pi$ is the orthogonal projection on the columns of $\bm G_N$. The residual lies in the kernel of $\bm\Pi$, and the log-determinant is $N\log\sigma_w^2+P\log(1+N/c)$, which gives the display.

(vi) Without noise, $\|\bm g_N(\vtheta)-\vy\|=\{NA_N(\vtheta)\}^{1/2}$ and $\|\bm g_N(\vtheta)-\bm g_N(\vtheta')\|=\{ND_N(\vtheta,\vtheta')\}^{1/2}$, so the Gaussian computation of (i) gives the display exactly. With $s=\sigma_w^2/(c\widehat A_N)$ the score equals $\widehat A_N^{1/2}\{\mathbb E(1+sX)^{1/2}-(s/2)^{1/2}\mathbb EX^{1/2}\}$. Its $s$-derivative has the sign of $\mathbb E[X(1/s+X)^{-1/2}]-\mathbb EX^{1/2}/\sqrt2$, and $\mathbb E[X(1/s+X)^{-1/2}]$ increases strictly in $s$ from $0$ to $\mathbb EX^{1/2}$, so the minimizer $s^0_P$ is unique and depends on $P$ only. Then $c^0=\sigma_w^2/(s^0_P\widehat A_N)$, $\varrho_P=1/(Ps^0_P)\to1$ as in (iii), because, with $t=Ps$, $\mathbb E[(X/P)(1/t+X/P)^{-1/2}]\to(1/t+1)^{-1/2}$ and $\mathbb EX^{1/2}/\sqrt P\to1$, and $T^0=\sigma_w^2N/c^0=2C_0/(\varrho_PP)$.
\end{proof}

\noindent For $P=2$ and $\chi$ between $1.1$ and $10$, $c^\star(\chi,P)$ is between about $1.1$ and $1.9$ times $P/(\chi-1)$, and the limiting gain in (iv) is $0.03\%$ at $\chi=1.1$, $1.5\%$ at $\chi=2$ and $10.5\%$ at $\chi=10$ (numerical). In (vi), $|\varrho_P-1|\le0.042$ for $P$ from $1$ to $100$ (numerical), so the natural temperature $T_0=2C_0/P$ of \citet{frederiksenBayesianEnsembleApproach2004} is within about $4\%$ of the minimizer $T^0$.

\begin{remark}[Joint and pointwise in-sample scores]\label{rem:joint-pointwise}
Part (v) of Proposition~\ref{prop:insample-affine} is the thermodynamic-integration identity of \citet{frielImprovingPowerPosterior2014}, read as a statement about scores: $q_\tau(\vy)=Z(\tau+1)/Z(\tau)$, and $\log Z$ is convex. By the equality case of H\"older's inequality, the monotonicity is strict unless $p(\vy\mid\cdot)$ is $\pi$-almost everywhere constant where it is positive. Part (v) concerns the log score of the whole data vector. It does not mean that Algorithm~1 selects tempering because it uses the energy score, since pointwise in-sample scores also select temperatures of order $1/N$. In the affine model with equal leverages, $\bm\Pi_{ii}=P/N$, the $i$th marginal of $Q_\tau$ is $N\{\bm g_N(\widehat\vtheta_N)_i,\sigma_w^2(1+P/(N\tau))\}$, and the sum of the marginal in-sample log scores is $\frac N2\log(2\pi\sigma_w^2v)+N\chi_N/(2v)$ with $v=1+P/(N\tau)$. It is therefore minimized over $(0,1]$ at $\tau=P/\{N(\chi_N-1)\}$ when $\chi_N>1+P/N$, and at $\tau=1$ otherwise. This is the matching rule of \citet{pernotParameterUncertaintyInflation2017} with the noise variance added, and by Proposition~\ref{prop:insample-affine}(iii) it is the large-$P$ limit of $c^\star(\chi,P)$. For regular models, the expansion of \citet[Theorem~1]{watanabeEquationsStatesStatistical2010} shows the same in expectation for the pointwise Bayes training loss. The contrast is therefore between joint scores. The joint log score never selects tempering. In the affine model with a flat prior, the joint energy score selects it for all large $N$ when $\chi_N$ converges to some $\chi>1$ (Proposition~\ref{prop:insample-affine}(iv)). What is specific to the energy score is the exact optimum $c^\star(\chi,P)$ for small $P$ and the nonlinear sign condition of Theorem~\ref{thm:insample-sign}. In the same Gaussian linear model, a selector based on a posterior predictive check cannot identify the temperature \citep[Theorem~1]{leWhenCanPosterior2026}.
\end{remark}

\subsection{Scoring a new trajectory}
\begin{theorem}[Scoring a new trajectory]\label{thm:newtraj}
Assume \textup{(T1)} to \textup{(T3)}. Let $\vy'\in\mathbb R^N$ be a second trajectory on the same design, scored by the predictive $Q_{c/N}$ fitted to $\vy$. Let $A'_N(\vtheta)=\|\vy'-\bm g_N(\vtheta)\|^2/N$, and assume $\sup_\Theta|A'_N-A'|\to0$ for a continuous $A'$. Then
\[
\sup_{0\le c\le N}\Bigl|\frac{\operatorname{ES}(Q_{c/N},\vy')}{\sqrt N}-\Phi'(c)\Bigr|\to0,\qquad\Phi'(c)=\int\sqrt{A'+\sigma_w^2}\,d\pi_c-\frac12\iint\sqrt{D+2\sigma_w^2}\,d(\pi_c\otimes\pi_c),
\]
with $\Phi'(\infty)=\sqrt{A'(\vtheta^\star)+\sigma_w^2}-\sigma_w/\sqrt2$. If $A'=A$, then $\Phi'=\Phi$, the in-sample choice $\widehat c_N$ of Theorem~\ref{thm:insample-limit} satisfies
\[
\frac{\operatorname{ES}(Q_{\widehat c_N/N},\vy')-\inf_{0<c\le N}\operatorname{ES}(Q_{c/N},\vy')}{\sqrt N}\to0,
\]
and the relative gain over $\tau=1$ on $\vy'$ tends to $\{\Phi(\infty)-\Phi^\star\}/\Phi(\infty)$. The condition $A'=A$ holds almost surely in two cases:
\begin{enumerate}
\item[\textup{(R1)}] $\vy'$ has the same latent path as $\vy$ and independent noise, under the conditions of Proposition~\ref{prop:ode-infill};
\item[\textup{(R2)}] $\vy$ and $\vy'$ are independent panels of $n_u\to\infty$ independent units with identically distributed continuous latent paths $\bm X_u$ on a common design, with $\mathbb E\sup_t\|\bm X_u(t)\|^2<\infty$.
\end{enumerate}
If instead the latent path $\bm X$ is stochastic, $\bm X'$ is an independent copy of it, and $\vtheta^\star(\bm X)$ minimizes $A(\cdot\,;\bm X)$, then $\mathbb E\,A(\vtheta^\star(\bm X);\bm X)\le\mathbb E\,A(\vtheta^\star(\bm X);\bm X')$.
\end{theorem}

\begin{proof}
\emph{Convergence.} Lemma~\ref{lem:hd-reduction} applies with $\vy'$ in place of $\vy$, because the predictive is the same mixture. So $|\operatorname{ES}(Q_{c/N},\vy')/\sqrt N-F'_N(\pi_{c,N})|\le k_0\sigma_w/N$, where $F'_N$ uses $A'_N$ in its first integral. Steps 2 to 6 of the proof of Theorem~\ref{thm:insample-limit} then apply verbatim, with $A'_N$ and $A'$ in the first integral and $A_N$ and $A$ in the posterior weights. Step 3 concerns only the weights, and Steps 5 and 6 need only that $A'$ is continuous.

\emph{Oracle property.} If $A'=A$, the in-sample and new-trajectory curves both converge uniformly on $[0,N]$ to $\Phi$. By Theorem~\ref{thm:insample-limit}(i), $\Phi(\widehat c_N)\to\Phi^\star$, so $\operatorname{ES}(Q_{\widehat c_N/N},\vy')/\sqrt N=\Phi(\widehat c_N)+o(1)=\Phi^\star+o(1)$, while $\inf_{(0,N]}\operatorname{ES}(Q_{c/N},\vy')/\sqrt N\to\Phi^\star$ by the argument of Theorem~\ref{thm:insample-limit}. The gain statement is Theorem~\ref{thm:insample-limit}(iii) for the new curve.

\emph{\textup{(R1)}.} $A'_N-A_N=N^{-1}\sum_j(e_j'^2-e_j^2)+2N^{-1}\sum_j(e'_j-e_j)\{X_j-\bm g_N(\vtheta)_j\}$, where $X_j$ is the latent path at the $j$th stacked coordinate. This tends to zero uniformly in $\vtheta$, almost surely, by the noise-term argument in the proof of Lemma~\ref{lem:ode-regularity}(ii). \emph{\textup{(R2)}.} $A_N(\vtheta)$ is an average over units of a function $a(\vtheta;\bm X_u,\bm e_u)$ that is continuous in $\vtheta$, and $\sup_{\vtheta}a\le C(1+\sup_t\|\bm X_u(t)\|^2+\|\bm e_u\|^2)$. The uniform strong law of large numbers on the compact $\Theta$ gives $A_N\to\mathbb E\,a(\cdot;\bm X,\bm e)$ uniformly, almost surely, and the same holds for $\vy'$.

\emph{Optimism.} With $\bar A(\vtheta)=\mathbb E\,A(\vtheta;\bm X)$, independence of $\bm X'$ and $\bm X$ and Fubini's theorem give $\mathbb E\,A(\vtheta^\star(\bm X);\bm X)=\mathbb E\min_{\vtheta}A(\vtheta;\bm X)\le\min_{\vtheta}\bar A(\vtheta)\le\mathbb E\bar A(\vtheta^\star(\bm X))=\mathbb E\,A(\vtheta^\star(\bm X);\bm X')$.
\end{proof}

\noindent The in-sample choice is therefore asymptotically oracle, at the scale $\sqrt N$ of the score, for a new trajectory that reproduces the misfit. An example is a deterministic discrepancy, such as the omitted time-varying input of the FitzHugh--Nagumo experiment of Section~4.1, when the new trajectory has the same input function and the same initial state. A forecast of later time points, as in the malaria study of Section~4.2, lies outside the theorem. For a stochastic latent path observed densely on a fixed horizon, as in the Lotka--Volterra experiment of Section~4.1, the limit $A$ depends on the realized path, a new path gives in general $A'\neq A$, and the in-sample choice need not be oracle for the new path. The Lotka--Volterra gains of Section~4.1 and Appendix~\ref{app:lv-estimated-sigma} are therefore in-sample statements.

\subsection{ODE models observed densely on a fixed horizon}
\begin{proposition}[ODE models observed densely on a fixed horizon]\label{prop:ode-infill}
Take the setting of Lemma~\ref{lem:ode-regularity} in Appendix~\ref{app:nonlinear-fixed}, with $\Theta$ compact, $q=m$, $\bm g(t,\vtheta)=h\{\vx(t;\vtheta)\}$ and two continuous derivatives in place of three. Let the fitted trajectory stack the $N=nm$ scalar observations of $\vy_{n,i}=\bm X(t_{n,i})+\bm e_{n,i}$, $i=1,\dots,n$, of the continuous latent path $\bm X$, with errors independent of $\bm X$ and design measures converging weakly to $\nu$. Then, almost surely, \textup{(T2)} holds with
\[
A(\vtheta)=\sigma_e^2+\frac1m\int\|\bm X(t)-\bm g(t,\vtheta)\|^2\,\nu(dt),\qquad D(\vtheta,\vtheta')=\frac1m\int\|\bm g(t,\vtheta)-\bm g(t,\vtheta')\|^2\,\nu(dt),
\]
and $A$ and $D$ are twice continuously differentiable. At an interior minimizer $\vtheta^\star$ of $A$, \textup{(E3)} holds with $\tilde{\bm G}=m^{-1}\int\bm J^\top\bm J\,d\nu$, where $\bm J(t)=\partial_{\vtheta}\bm g(t,\vtheta^\star)$ comes from the first-order sensitivity equations, and \textup{(E2)} holds with
\[
\bm H=\nabla^2A(\vtheta^\star)=2\tilde{\bm G}-\frac2m\int\sum_{k=1}^m\{X_k(t)-g_k(t,\vtheta^\star)\}\,\nabla^2_{\vtheta}g_k(t,\vtheta^\star)\,\nu(dt)
\]
whenever this matrix is positive definite. On a growing horizon \textup{(T2)} can fail: for $x(t;\theta)=\cos(\theta t)$, $\Theta=[1,2]$ and $t_i=i$, $D_N(\theta,\theta')\to1$ for every $\theta\neq\theta'$, while $D_N(\theta,\theta)=0$.
\end{proposition}

\begin{proof}
The proof of Lemma~\ref{lem:ode-regularity}(i) and (ii), with two derivatives, gives the regularity of $\bm g$ and, almost surely, the uniform convergence of $A_N$, which here is $m^{-1}$ times the misfit of that lemma. The same argument without noise gives the uniform convergence of $D_N$. Differentiating under the integral gives $\bm H$, and (E2) follows by Taylor's theorem when $\bm H\succ\bm 0$. For (E3), $\bm g(t,\vtheta)-\bm g(t,\vtheta')=\bar{\bm J}(t;\vtheta,\vtheta')(\vtheta-\vtheta')$ with $\bar{\bm J}=\int_0^1\bm J(t;\vtheta'+u(\vtheta-\vtheta'))\,du$, so $D(\vtheta,\vtheta')$ is a quadratic form in $\vtheta-\vtheta'$ whose matrix is continuous and equals $\tilde{\bm G}$ at $(\vtheta^\star,\vtheta^\star)$. For the counterexample, $x(t;\theta)=\cos(\theta t)$ is the first component of the solution of $\dot x_1=x_2$, $\dot x_2=-\theta^2x_1$, $x(0)=(1,0)$. For $\theta\neq\theta'$, $(\cos\theta t-\cos\theta't)^2=1+\frac12\cos2\theta t+\frac12\cos2\theta't-\cos(\theta-\theta')t-\cos(\theta+\theta')t$, and averages of $\cos(\omega i)$ over $i\le n$ tend to zero for $\omega\notin2\pi\mathbb Z$, which covers $2\theta$, $2\theta'$ and $\theta\pm\theta'$. So $D_N(\theta,\theta')\to1$ while $D_N(\theta,\theta)=0$, and the $D_N$ have no continuous uniform limit.
\end{proof}

\noindent Proposition~\ref{prop:ode-infill} gives (T2) and the forms of $\tilde{\bm G}$ and $\bm H$ that enter $\zeta$, from the sensitivity equations that an ODE solver already provides. Uniqueness of $\vtheta^\star$ in (T3), its interiority in (E1) and the positive definiteness of $\bm H$ remain assumptions of local identifiability. They fail, for instance, for $\dot x=-\theta_1\theta_2x$, where $A$ depends on $\theta_1\theta_2$ only.

\subsection{The adaptive ladder}
\begin{remark}[The adaptive ladder at the scale $1/N$]\label{rem:ladder}
At this scale the adaptive ladder of Algorithm~1 is expected to be coarse. With threshold $E=J/2$, many particles and \textup{(T1)} to \textup{(T3)}, \textup{(E1)} and \textup{(E2)}, a sketch that exchanges the limits $J\to\infty$ and $N\to\infty$ puts the rung after a large $c$ at about $(2+\sqrt2)c$ for $P=2$ and $(4+2\sqrt3)c$ for $P=1$, because $c(A-A^\star)/(2\sigma_w^2)$ under $\pi_c$ tends in law to $\chi^2_P/2$. Theorem~\ref{thm:insample-limit}(vi) then gives the gain of the best rung rather than that of $c^\star$, and reweighting the particles of the nearest rung scores further temperatures between rungs at no further Markov chain Monte Carlo cost.
\end{remark}


\begin{figure}[htbp]
    \centering
    \includegraphics[width=0.96\linewidth]{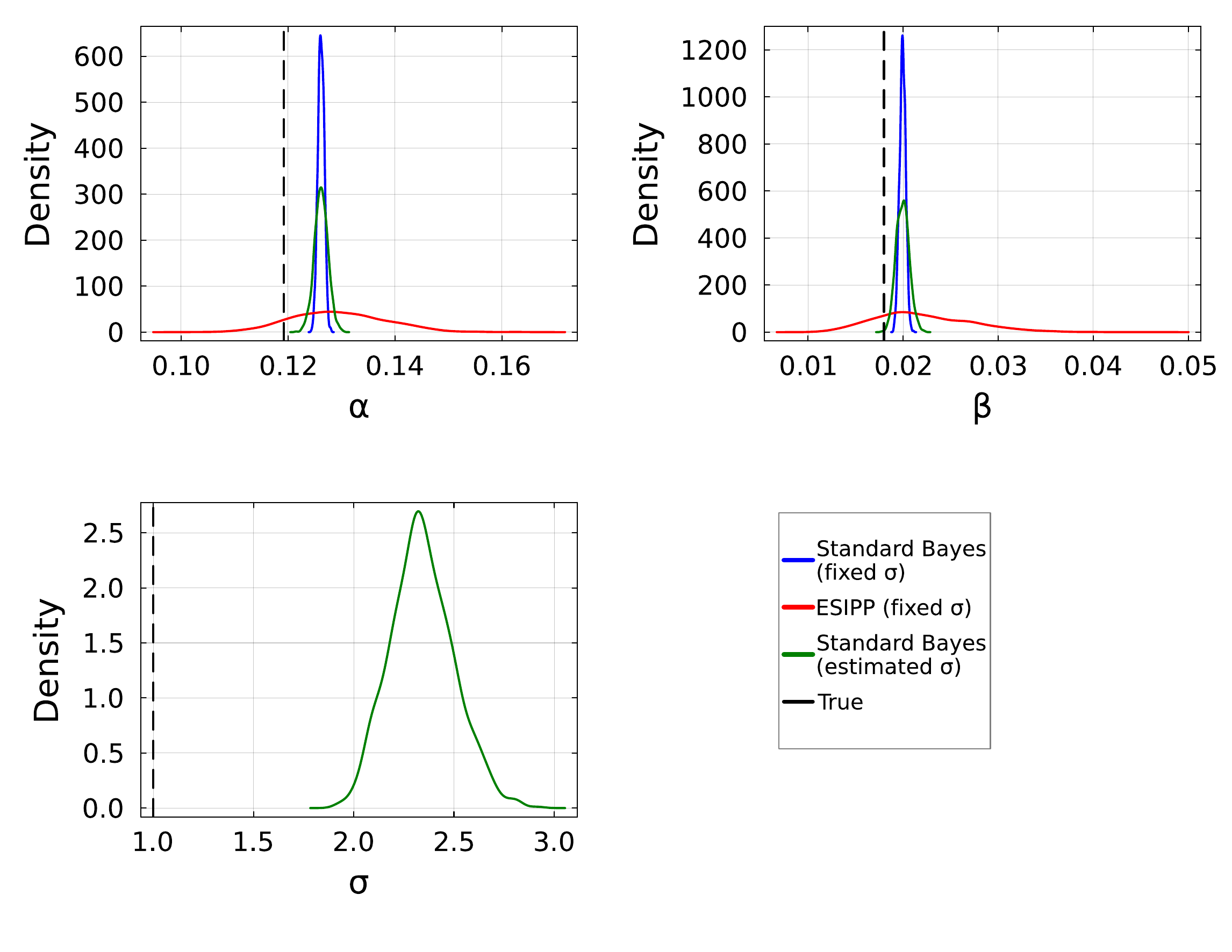}
   \caption{Marginal posteriors of $\alpha$, $\beta$, and $\sigma$ for the Lotka--Volterra model. Dashed lines indicate the data-generating parameter values.}
    \label{fig:lv-post}
\end{figure}

\begin{figure}[htbp]
    \centering
    \includegraphics[width=0.96\textwidth]{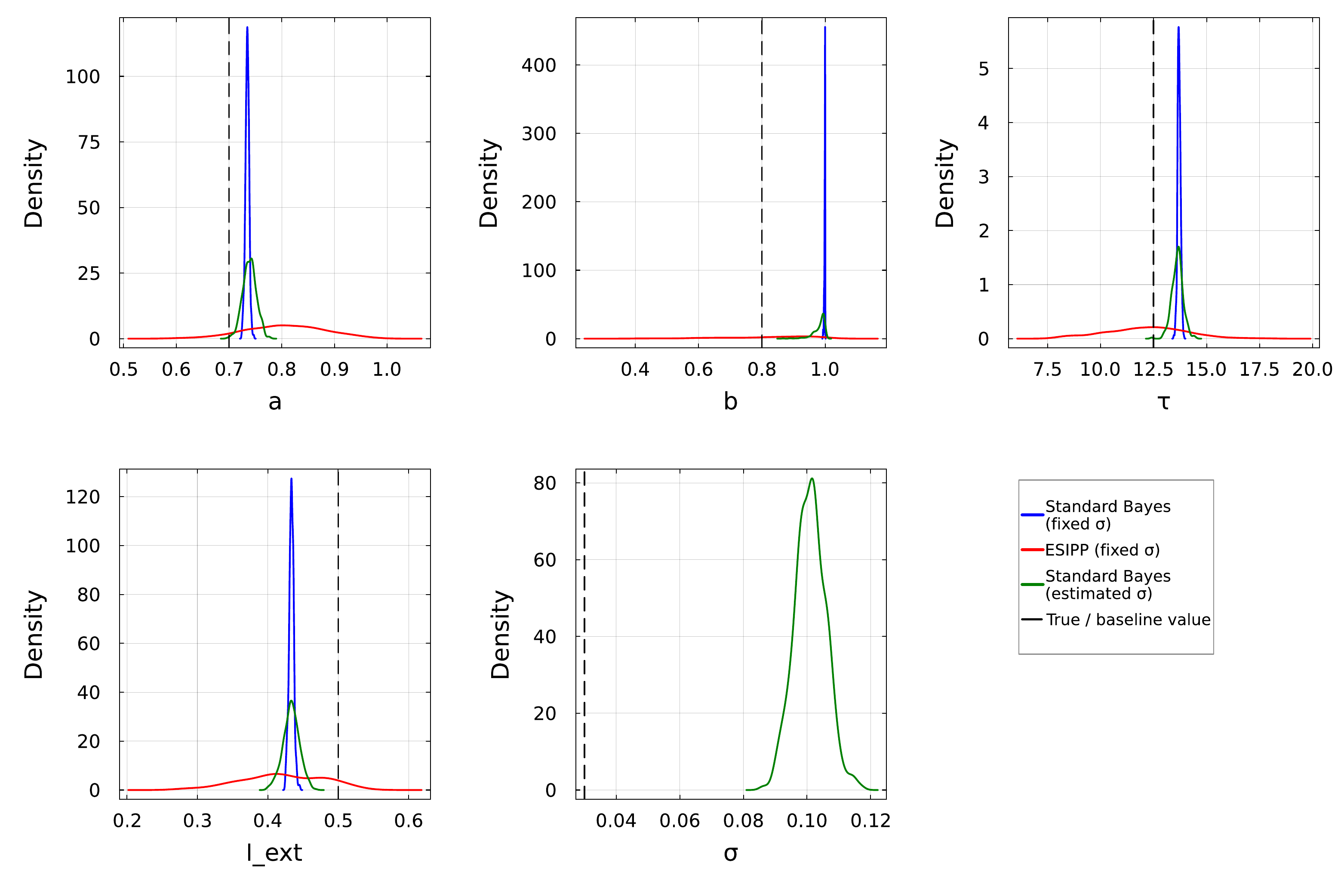}
    \caption{Marginal posterior distributions of $a$, $b$, $\tau$, and $I_{\mathrm{ext}}$ under standard Bayes and ESIPP for the FitzHugh--Nagumo model. The dashed vertical lines indicate the parameter values used in the data generating mechanism. For $I_{\mathrm{ext}}$, the dashed line represents the baseline value $I_0=0.5$, since the true external input varies over time.}
    \label{fig:fhn_post}
\end{figure}

\begin{figure}[htbp]
    \centering
    \includegraphics[width=0.68\textwidth]{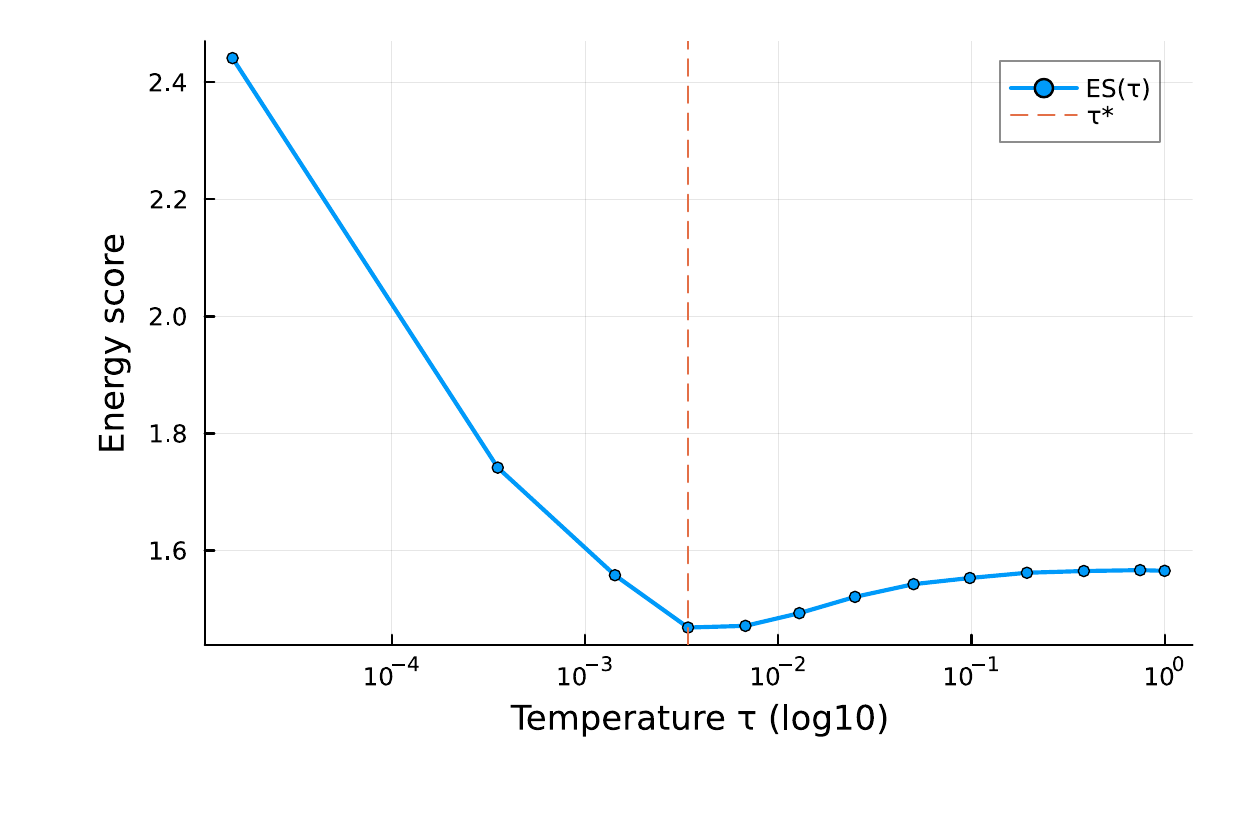}
    \caption{Energy score evaluated along the temperature path for the FitzHugh--Nagumo model. }
    \label{fig:fhn_es}
\end{figure}

\begin{figure}[htbp]
    \centering
    \includegraphics[width=0.72\textwidth]{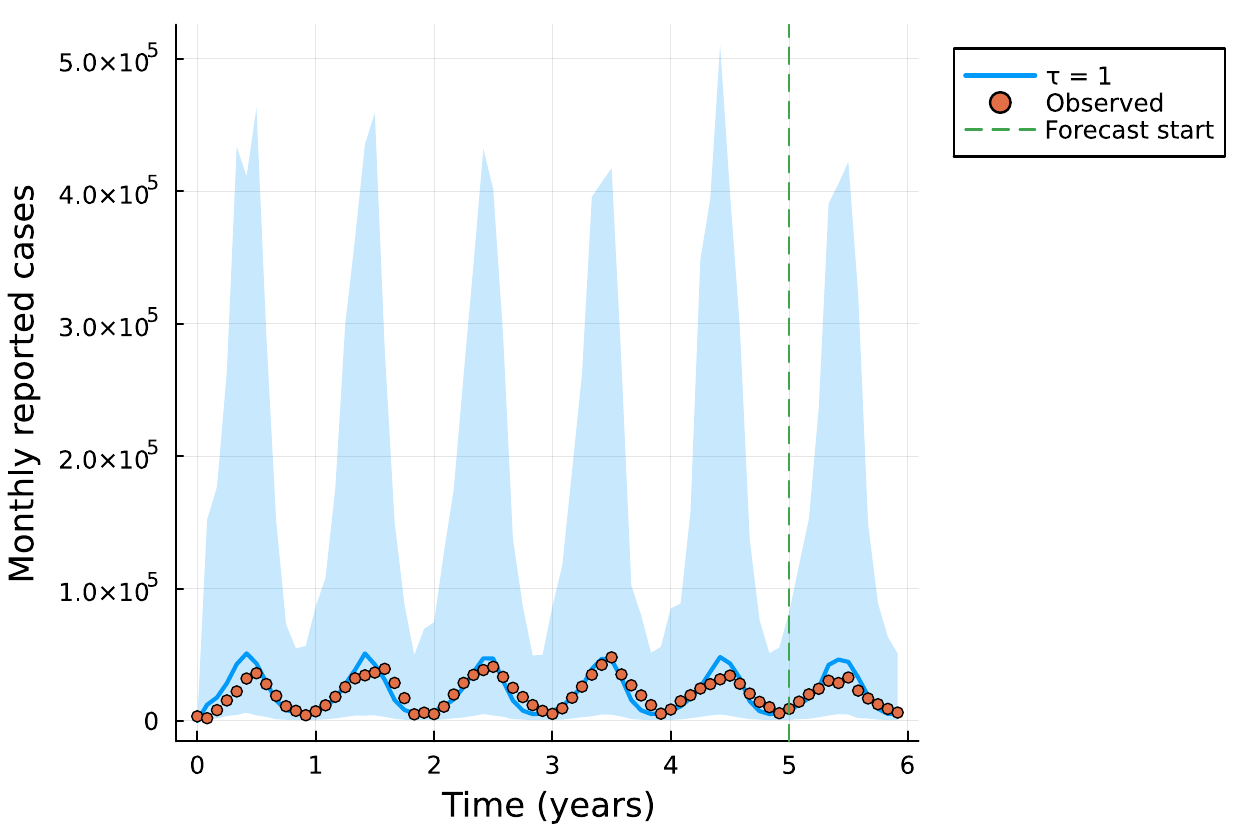}
    \caption{Posterior predictive distribution under the standard posterior ($\tau=1$), with $\sigma_{\log}$ estimated jointly with the mechanistic parameters. The shaded region shows the 95\% posterior predictive interval. The model is fitted to the first five years of observations and evaluated on the following year.}
    \label{fig:malaria-est-sigma-ppd}
\end{figure}

\begin{figure}[htbp]
    \centering
    \includegraphics[width=0.9\textwidth]{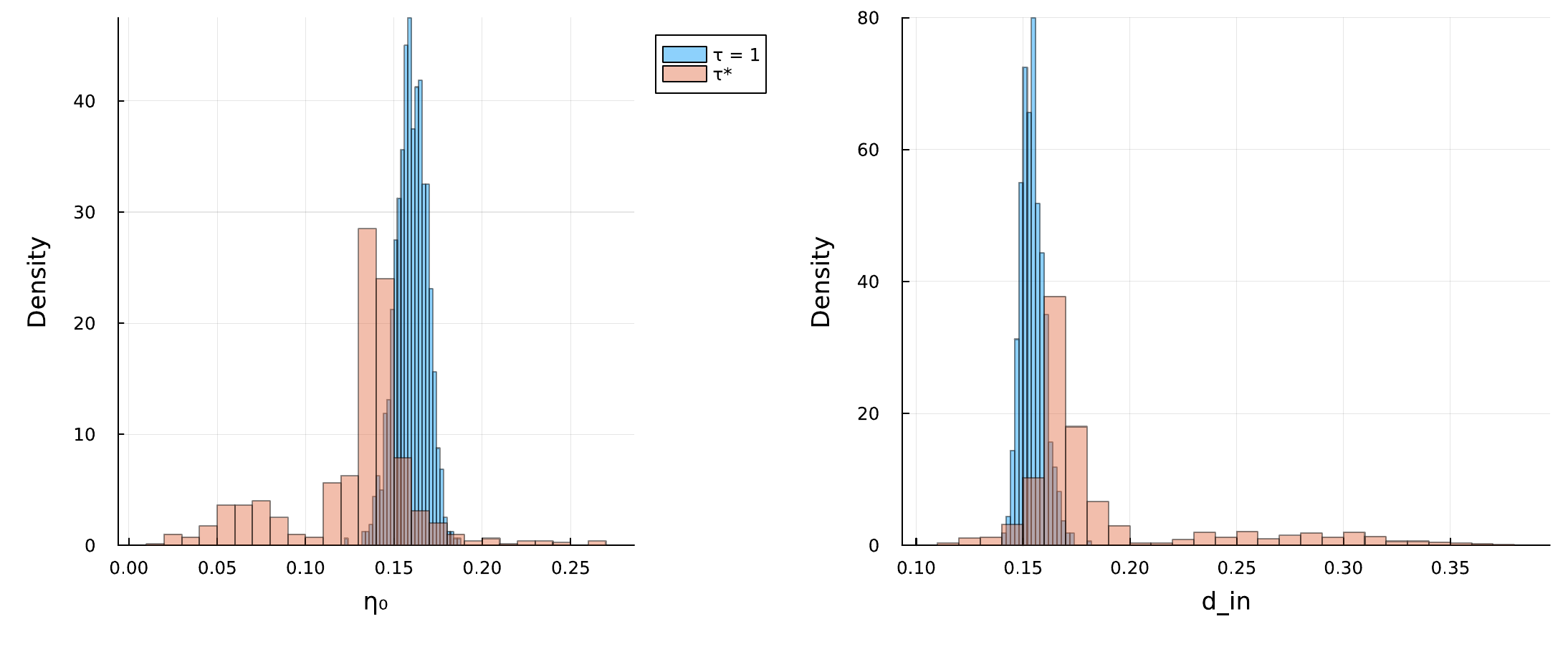}
    \caption{Posterior distributions of the estimated malaria model parameters under the standard posterior ($\tau=1$) and the ESIPP ($\tau=\tau^*$), with $\sigma_{\log}$ fixed.}
    \label{fig:malaria_posteriors}
\end{figure}

\label{lastpage}
\end{document}